\documentclass[11pt,a4paper]{article}
\usepackage[hmargin=28mm,top=28mm,bottom=30mm]{geometry}
\usepackage[T1]{fontenc}
\usepackage{lmodern,microtype}
\usepackage{amsmath,amssymb,amsthm,mathtools}
\usepackage{booktabs,array,multirow,graphicx,enumitem,placeins}
\usepackage{algorithm,algpseudocode}
\usepackage{pgfplots}
\pgfplotsset{compat=1.18}
\usetikzlibrary{arrows.meta,positioning,calc}
\usepgfplotslibrary{groupplots}
\definecolor{mainblue}{RGB}{36,78,121}
\definecolor{cJoint}{HTML}{E07A5F}     
\definecolor{cStop}{HTML}{2A9D8F}      
\definecolor{cLayer}{HTML}{E9B44C}     
\definecolor{cEma}{HTML}{9C89B8}       
\definecolor{cFull}{HTML}{7FA7C9}      
\definecolor{cInk}{HTML}{264653}       
\definecolor{cGrid}{HTML}{E6EBEF}
\definecolor{cBand}{HTML}{EAF5F3}      
\colorlet{cOurs}{cStop!80!black}       
\colorlet{cWeak}{cJoint!90!black}       

\pgfplotsset{
  paper/.style={
    width=6.4cm, height=4.9cm,
    axis lines*=left,
    axis line style={draw=cInk!55, line width=0.5pt},
    tick style={draw=cInk!55, line width=0.4pt},
    tick label style={font=\scriptsize, text=cInk},
    label style={font=\small, text=cInk},
    title style={font=\small\bfseries, text=cInk, yshift=-2pt},
    grid=major, major grid style={draw=cGrid, line width=0.45pt},
    legend style={font=\scriptsize, draw=none, fill=white, fill opacity=0.88,
                  text opacity=1, row sep=-1pt, inner sep=2pt},
    legend cell align=left,
    every axis plot/.append style={line width=1.15pt},
    error bars/error bar style={line width=0.7pt},
    error bars/error mark options={rotate=90, mark size=2pt, line width=0.7pt},
  },
  sJoint/.style={color=cJoint, mark=*, mark size=2.0pt, mark options={fill=white, line width=0.9pt}},
  sStop/.style={color=cStop, mark=*, mark size=2.0pt, mark options={fill=cStop}},
  sLayer/.style={color=cLayer!90!black, mark=square*, mark size=1.8pt, mark options={fill=cLayer}},
  sGuide/.style={color=cInk!45, dashed, line width=0.7pt, mark=none},
}

\definecolor{linkblue}{HTML}{203F70}
\usepackage[colorlinks,allcolors=linkblue]{hyperref}
\usepackage[capitalize,noabbrev]{cleveref}
\newtheorem{theorem}{Theorem}[section]
\newtheorem{lemma}[theorem]{Lemma}
\newtheorem{proposition}[theorem]{Proposition}
\newtheorem{corollary}[theorem]{Corollary}
\theoremstyle{definition}
\newtheorem{definition}[theorem]{Definition}
\newtheorem{assumption}{Assumption}

\newtheorem{example}[theorem]{Example}
\theoremstyle{remark}
\newtheorem{remark}[theorem]{Remark}
\crefname{assumption}{Assumption}{Assumptions}
\crefname{algorithm}{Algorithm}{Algorithms}
\setlist[enumerate]{leftmargin=2.2em,itemsep=2pt}
\numberwithin{equation}{section}
\allowdisplaybreaks[2]
\newcommand{\E}{\mathbb{E}}
\newcommand{\Q}{\mathbb{Q}}
\newcommand{\R}{\mathbb{R}}
\newcommand{\F}{\mathbb{F}}
\newcommand{\cF}{\mathcal{F}}
\newcommand{\cG}{\mathcal{G}}
\newcommand{\cL}{\mathcal{L}}
\newcommand{\dd}{\,\mathrm{d}}
\newcommand{\1}{\mathbf{1}}
\newcommand{\hY}{\widehat Y}
\newcommand{\hZ}{\widehat Z}
\newcommand{\bZ}{\overline Z}
\newcommand{\Ipl}{I^{\mathrm f}}
\newcommand{\hf}{h_{\mathrm f}}
\newcommand{\emon}{\varepsilon_{\mathrm{mon}}}
\newcommand{\etr}{\varepsilon_{\mathrm{tr}}}
\newcommand{\enet}{\varepsilon_{\mathrm{net}}}
\newcommand{\eex}{\varepsilon_{\mathrm{ex}}}
\newcommand{\Lstar}{\cL^{*}_{M}}
\newcommand{\abs}[1]{\lvert #1\rvert}
\newcommand{\norm}[1]{\lVert #1\rVert}
\DeclareMathOperator{\LogSig}{LogSig}
\DeclareMathOperator{\Sig}{Sig}
\DeclareMathOperator{\sg}{sg}
\newcommand{\pct}{\,\%}
\newcommand{\cond}[1]{\mathbb E_{#1}}
\newcommand{\inc}{\Delta\mathcal M}
\newcommand{\ce}{\bar e}

\newcommand{\PaperTitle}{Stop-Gradient Compound BSDEs for Path-Dependent Optimal Stopping: Interface Bias and Error Analysis}
\hypersetup{pdftitle={\PaperTitle},pdfauthor={Junqi Yin}}
\title{\vspace{-1.5cm}\LARGE\bfseries Stop-Gradient Compound BSDEs for\\
Path-Dependent Optimal Stopping:\\[2pt]
Interface Bias and Error Analysis}
\author{Junqi Yin\\[3pt]\small National University of Singapore\\\small\texttt{e1349164@u.nus.edu}}
\date{\small December 2026}
\begin{document}
\maketitle
\begin{abstract}
In a compound backward stochastic differential equation (BSDE), the starting value of each interval after the first also enters the terminal target of the preceding interval. When the interval residuals are minimized simultaneously, differentiating through this continuation target adds a term involving the preceding residual to the stationarity equation, which can bias the initial value.

We derive an exact propagation formula for how local errors accumulate across an arbitrary number of interfaces. Holding the continuation targets fixed during differentiation (a stop-gradient update) recovers the conditional recursion at stationarity whenever the starting values can be varied independently in all bounded observable directions. A posteriori bounds then control the value process, the martingale integrand, and the primal--dual gap in optimal stopping directly by the full residual loss. For path-dependent problems, we characterize the information retained by truncated log-signatures and establish an overall error bound accounting for time discretization, path monitoring, information truncation, and neural approximation. On a four-date Bermudan put, stop-gradient training reduces the relative initial-value error from $3.53\pct$ to $0.084\pct$ despite a larger test residual sum.
\end{abstract}
\setcounter{tocdepth}{1}
\begingroup
\small
\renewcommand{\contentsname}{Contents}
\makeatletter
\renewcommand*\l@section{\@dottedtocline{1}{0em}{1.7em}}
\makeatother
\tableofcontents
\endgroup
\clearpage
\section{Introduction}\label{sec:intro}
In a compound backward stochastic differential equation (BSDE), a sequence of consecutive time intervals is coupled at intermediate dates through nonlinear interface maps. At each interior interface, the starting value $x$ of the next interval plays two roles: it initializes the martingale representation on the current interval, and it enters the terminal target against which the preceding interval is fitted. In the simultaneous scheme of Huang and Oosterlee \cite{huang2026}, all interval residuals are evaluated on a single forward simulation and minimized jointly. If gradients flow through the continuation target (joint differentiation), an error on the preceding interval can pull the stationary estimate of $x$ away from the conditional expectation prescribed by dynamic programming even when the current regression is exact. A stop-gradient update instead holds the continuation target fixed during differentiation and refreshes it on the next forward pass, so both rules evaluate identical forward residuals yet satisfy different first-order conditions.

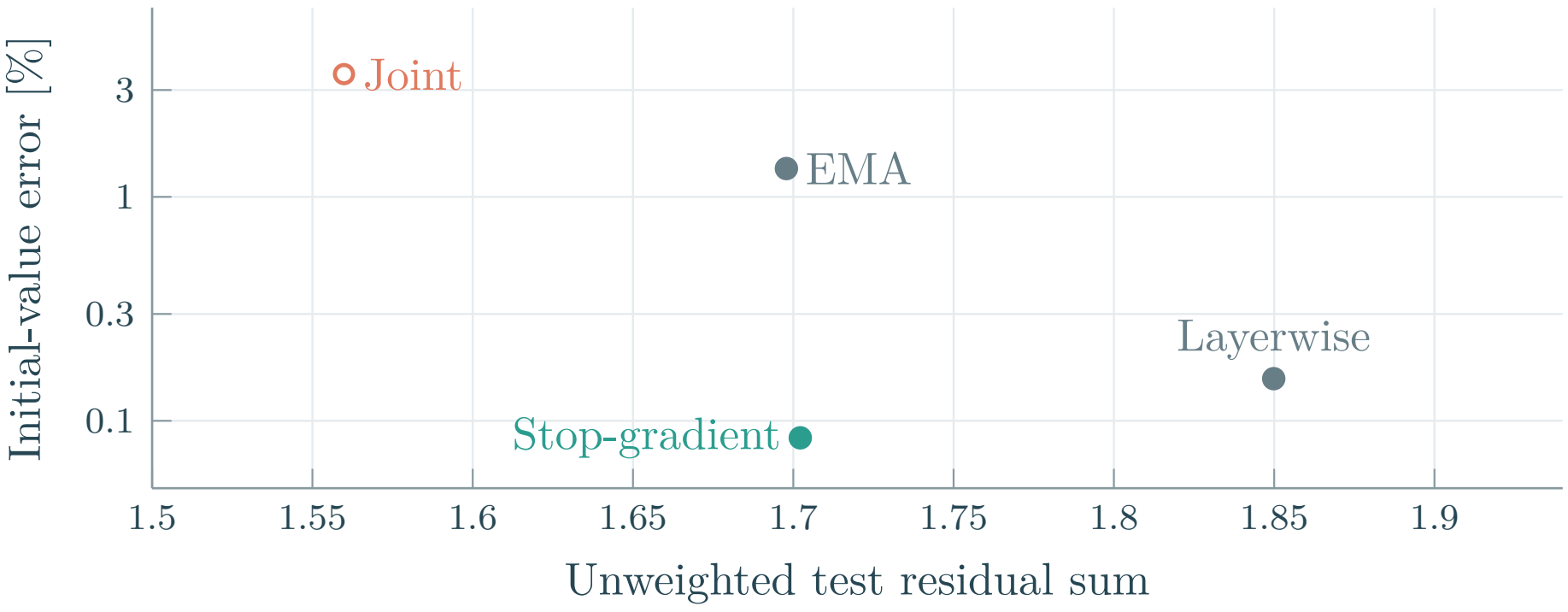
\begin{figure}[!htbp]
\centering
\begin{tikzpicture}
\begin{axis}[paper,width=12.5cm,height=5.3cm,xmin=1.50,xmax=1.94,ymin=.05,ymax=7,ymode=log,
ytick={.1,.3,1,3},yticklabels={0.1,0.3,1,3},
xlabel={Unweighted test residual sum},ylabel={Initial-value error [\%]}]
\addplot[sJoint,only marks] coordinates {(1.55985,3.53282)} node[right,font=\small]{Joint};
\addplot[sStop,only marks] coordinates {(1.70218,.0839392)} node[left,font=\small]{Stop-gradient};
\addplot[only marks,mark=*,color=cInk!70] coordinates {(1.69785,1.33776)} node[right,font=\small]{EMA};
\addplot[only marks,mark=*,color=cInk!70] coordinates {(1.84986,.154237)} node[above,font=\small]{Layerwise};
\end{axis}
\end{tikzpicture}
\caption{Test residual versus relative initial-value error for a Bermudan put with $K=4$ and strike $\kappa=100$.}
\label{fig:residual}
\end{figure}

The effect is already visible on a four-date Bermudan put (\cref{fig:residual}): joint differentiation achieves a smaller test residual sum than stop-gradient training ($1.560$ versus $1.702$), yet its relative initial-value error is $3.53\pct$ compared with $0.084\pct$. The mechanism is elementary. On a single interval with available starting information $\cG$ and residual $e(x)=x-\vartheta$ (where $\vartheta$ collects the terminal target minus the martingale increment), minimizing $\E|e(x)|^2$ over $x\in L^2(\cG)$ recovers the $L^2$-projection $x^*=\E[\vartheta\mid\cG]$. Once $x$ also enters the preceding interval's residual $e_{\mathrm{prev}}(x)$, however, the unweighted joint objective becomes
\[
 \E|e_{\mathrm{prev}}(x)|^2+\E|e(x)|^2,
\]
which need not be minimized at $x^*$: shifting $x$ away from $x^*$ can raise the current loss while producing a larger drop in $\E|e_{\mathrm{prev}}(x)|^2$. A smaller total residual can therefore coexist with a biased initial value.

Path-dependent rewards introduce a second, independent source of error. Two trajectories ending at the same state can carry different running averages and hence different stopping rewards, so an architecture conditioned only on the current state misses information required by the dynamic programming recursion. By encoding successive time-augmented path segments through their truncated log-signatures, we separate what survives path compression from how the solver is trained.

\paragraph{Main results.}
Our analysis covers three aspects of the method.

\begin{enumerate}[label=(\roman*)]

\item \emph{Interface bias and dynamic programming consistency.}
Whenever the interface maps are almost surely differentiable at the stationary starting values, joint differentiation adds the preceding residual weighted by the interface derivative to every stationarity equation after the first (\cref{thm:stationary}). An exact propagation identity traces how local conditional residuals accumulate at time zero across an arbitrary number of intervals (\cref{thm:propagation}): while linear identity interfaces cancel in mean, nonlinear stopping interfaces admit stationary biases of either sign (\cref{app:bias}). Detaching continuation targets eliminates the coupling term, restoring the exact conditional recursion under arbitrary bounded observable variations of the starting values. For a finite-dimensional value head with private parameters, stop-gradient stationarity instead sets the projection of the conditional residual onto the local tangent space to zero (\cref{prop:projection}).

\item \emph{Horizon-unrestricted stability and optimal stopping bounds.}
Whereas conditional residuals govern starting-value errors (\cref{cor:conditional}), the full mean-square residual loss controls both the value process and the martingale integrand without any smallness restriction on the time horizon (\cref{thm:aposteriori}). Combined with monitoring and step-discretization estimates (\cref{thm:discretisation}), the same fitted continuation values and martingale integrand define an admissible stopping policy and a dual martingale whose primal--dual gap is bounded directly by the full residual loss (\cref{thm:primaldual}).

\item \emph{Path representation and overall error decomposition.}
Level-two log-signatures of time-augmented path segments recover monitored arithmetic running averages with zero truncation loss regardless of the number of fine monitoring steps per learning interval; more generally, \cref{lem:information} characterizes when truncated log-signatures capture the full monitored history. For a fixed learning grid and truncation level, \cref{thm:attainable} bounds the optimal residual loss from above and below, showing that a strictly positive residual floor can persist even at exact starting values, and combines these bounds with \cref{sec:analysis} into an overall error estimate across time discretization, path monitoring, log-signature truncation, and neural excess loss.

\end{enumerate}

Numerical experiments in \cref{sec:experiments} test these predictions across Bermudan, Amerasian, multi-asset, and simulated rough Bergomi stopping problems.

\paragraph{Related work.}
Deep BSDE solvers approximate stochastic integrands on a single forward pass \cite{han2018,han2020convergence}, whereas backward dynamic programming schemes fit conditional expectations stage by stage \cite{hure2020,bayraktar2024}. The compound BSDE formulation \cite{huang2026} avoids nested backward regressions by updating all intervals simultaneously, with a posteriori bounds for general nonlinear drivers under a small-horizon condition; here we focus on the linear-driver setting relevant to discounted stopping, where horizon-unrestricted stability holds and the finite chain of interfaces yields an exact closed-form propagation of the semi-gradient versus full-gradient discrepancy familiar from reinforcement learning \cite{baird1995,sutton2018,mnih2015}.

For path-dependent problems \cite{peng2016}, signature features \cite{lyons1998,cuchiero2025} have been paired with forward and backward BSDE solvers \cite{feng2023,sun2025,bayraktar2024} as well as primal--dual optimal stopping methods \cite{bayer2025primal,bayer2025rough,bayer2026stopping}, while neural rough differential equations (Neural RDEs) \cite{kidger2020,morrill2021,fang2026} update causal hidden states across path segments. Because the compound BSDE integrand directly supplies an adapted dual martingale \cite{davis1994,rogers2002,haugh2004} alongside the learned continuation values, a single trained network produces both endpoints for direct comparison against regression policies, learned stopping rules, and primal--dual benchmarks \cite{longstaff2001,becker2019,andersen2004}.

\section{Compound BSDEs and numerical formulation}\label{sec:setting}
\subsection{Nonlinear interfaces}
Let $0=T_0<T_1<\cdots<T_K=T$ and let $\F$ be the usual augmentation of the natural filtration of a $d$-dimensional Brownian motion $W$ on $(\Omega,\cF,\Q)$. Expectations are taken under $\Q$. Write $\|\cdot\|_2$ for the probability $L^2$ norm. At each $T_j$ let $g_j(y)$ be a random interface map. For $j<K$ it couples consecutive intervals. We assume joint $\cF_{T_j}\otimes\mathcal B(\R)$ measurability, $g_j(0)\in L^2$, and
\[
 |g_j(y)-g_j(y')|\le |y-y'|\quad\text{for all }y,y'\in\R\text{ outside a common null set.}
\]
The last map is $g_K(y)=\Phi_K$ where $\Phi_K$ is the terminal reward. Set $Y_{K+1,T_K}=0$ for the continuation beyond $T$. For example, $g_j(y)=g_j(S_{[0,T_j]},y)$ may depend on the trajectory of an adapted continuous state process $S$ up to $T_j$, with the path argument suppressed when the underlying trajectory is fixed. \Cref{tab:notation} summarizes the notation used throughout the paper. Consider
\begin{equation}\label{eq:cbsde}
 Y_{j,t}=g_j(Y_{j+1,T_j})-\int_t^{T_j}
 \bigl(rY_{j,s}\dd s+Z_{j,s}^{\top}\dd W_s\bigr),
 \qquad T_{j-1}\le t\le T_j .
\end{equation}
For constant $r\ge0$, replacing $g_j(y)$ by $e^{-rT_j}g_j(e^{rT_j}y)$ yields the discounted equation (\cref{lem:discount}), in which the value process is a square-integrable martingale on each interval and $Y_{j,T_{j-1}}=\E[g_j(Y_{j+1,T_j})\mid\cF_{T_{j-1}}]$. We work in these coordinates with $r=0$ unless stated otherwise.

\subsection{Available information and optimal stopping}
Because a numerical solver on path space typically observes only discrete samples or a compressed history rather than all of $\cF_{T_j}$, let $(\cG_j)_{j=0}^K$ be a subfiltration with $\cG_j\subseteq\cF_{T_j}$ and $\cG_0$ trivial. The exact backward recursion restricted to this information defines the reference starting values
\begin{equation}
v_{K+1}^*=0,\qquad v_j^*=\E\left[g_j(v_{j+1}^*)\mid\cG_{j-1}\right],\quad j=K,\ldots,1.
\label{eq:reference}
\end{equation}
When $\cG_j=\cF_{T_j}$ for all $j$, this recovers the compound BSDE values $v_j^*=Y_{j,T_{j-1}}$; in general, $(v_j^*)_{j=1}^K$ is the benchmark against which consistency is measured.

For a square-integrable adapted reward sequence $(\Phi_j)$, we take the maximum interface $g_j(y)=\max\{\Phi_j,y\}$ for $j<K$. If $\Phi_j$ is $\cG_j$-measurable for every $j$, then
\[
 v_1^*=V_0^{\cG}:=\sup_{\tau\in\mathcal T(\cG)}\E\Phi_\tau ,
\]
where $\mathcal T(\cG)$ denotes $\cG$-stopping times with values in $\{T_1,\ldots,T_K\}$ and $\Phi_{\tau}=\sum_j\Phi_j\1_{\{\tau=T_j\}}$. An optimal stopping time is
\[
\tau^*=\min\{T_j:\Phi_j\geq v_{j+1}^*,\ j<K\}\wedge T_K,
\]
with $\min\varnothing=+\infty$ here and below; we write $V_0$ for the full-information optimal stopping value.

\subsection{Forward discretization}\label{sec:grids}
For path-dependent interfaces, monitoring the state and updating the stochastic integral need not occur at the same frequency. Let $t_n=n\hf$ with $\hf=T/N_{\rm f}$ be the monitoring grid and $u_i=ih$ with $h=T/N$ the learning grid $\pi=\{u_0,\ldots,u_N\}$. We require $m=h/\hf$ to be an integer and write $u_{i(j)}=T_j$ for each interface. Assume $S^{\mathrm f}_0=s_0$ is deterministic and $S^{\mathrm f}_{t_n}\in L^2(\cF_{t_n};\R^d)$. Its linear interpolation $\Ipl S^{\mathrm f}$ need only be observed at grid dates. In particular, $(\Ipl S^{\mathrm f})|_{[0,t_n]}$ is $\cF_{t_n}$-measurable, although the interpolation need not be adapted between nodes. For Borel path functionals, define the monitored rewards and interfaces by
\[
\Phi^{\mathrm f}_j=\Phi_j\left(\Ipl S^{\mathrm f}|_{[0,T_j]}\right),\quad g^{\mathrm f}_j(y)=g_j\left(\Ipl S^{\mathrm f}|_{[0,T_j]},y\right).
\]

Given approximate starting values $\hY_{j,T_{j-1}}=v_j\in L^2(\cG_{j-1})$ (with $v_1=y_0\in\R$ trainable) and predictable step integrands $\hZ_{u_i}\in L^2(\cF_{u_i};\R^d)$, the discounted forward scheme evolves by
\begin{equation}\label{eq:scheme}
\hY_{1,0}=y_0,\quad \hY_{j,u_{i+1}}=\hY_{j,u_i}+\hZ_{u_i}^\top\Delta W_i,\quad u_i\in[T_{j-1},T_j),
\end{equation}
where $\Delta W_i=W_{u_{i+1}}-W_{u_i}$. Between grid points, we set $\hY_{j,t}=\hY_{j,T_{j-1}}+\int_{T_{j-1}}^t\hZ_s^\top\dd W_s$ with the predictable step version $\sum_i\hZ_{u_i}\1_{(u_i,u_{i+1}]}(s)$ in the integral. Here $\hZ_{u_i}$ denotes the coefficient chosen at $u_i$. Thus the change over the interval is
\[
 \inc_j=\sum_{i=i(j-1)}^{i(j)-1}\hZ_{u_i}^\top\Delta W_i,\qquad
 \E[\inc_j\mid\cF_{T_{j-1}}]=0 .
\]

\subsection{Parameterized approximation}\label{sec:parameterization}
Let $\theta$ collect the parameters of a causal encoder, its interval output maps (heads), and $y_0$. At each learning time $u_i$, let $X_{u_i}\in\R^{1+d}$ denote the normalized time-augmented state vector constructed from $(u_i,S^{\mathrm f}_{u_i})$, and let $H_i^\theta$ be the hidden state of a causal encoder mapping the path observed up to $u_i$. Concatenate these features into $\xi_i=(H_i^\theta,X_{u_i})$. Each interval has its own value and integrand heads, except that $v_1=y_0$:
\begin{equation}\label{eq:heads}
 v_j=\psi_j^Y(\xi_{i(j-1)})\quad(j\ge2),\qquad
 \hZ_{u_i}=\psi_j^Z(\xi_i)\quad(i(j-1)\le i<i(j)).
\end{equation}
The encoder and observations must produce $\cG_{j-1}$-measurable inputs at $T_{j-1}$. A concrete realization based on log-signatures and Neural RDEs is described in \cref{sec:info}.

For the analysis we allow arbitrary $v_j\in L^2(\cG_{j-1})$ and $\inc_j\in L^2(\cF_{T_j})$ with $\E[\inc_j\mid\cF_{T_{j-1}}]=0$, including increments outside the step scheme. In the abstract recursion $g_j$ denotes the interface in use, in particular $g_j^{\mathrm f}$ for monitored data. With $v_{K+1}=0$ define
\begin{equation}\label{eq:abstractloss}
 e_j=v_j+\inc_j-g_j(v_{j+1}),\qquad
 \cL_\omega=\sum_{j=1}^K\omega_j\E e_j^2,\quad \omega_j>0 .
\end{equation}

We write $\cL$ for the unweighted sum ($\omega_j=1$) and $\cL(\theta)$ for its parameterized value. Taking conditional expectations given $\cG_{j-1}$ removes the martingale increment ($\E[\inc_j\mid\cG_{j-1}]=0$) and defines the \emph{conditional residual}
\begin{equation}\label{eq:conditional}
 \ce_j
 :=\E\left[e_j\mid\cG_{j-1}\right]
 =v_j-\E\left[g_j(v_{j+1})\mid\cG_{j-1}\right].
\end{equation}
By \eqref{eq:reference}, the starting values satisfy the dynamic programming recursion if and only if $\ce_j=0$ for all $j=1,\ldots,K$; unlike $e_j$, $\ce_j$ does not depend on the martingale increments once $v$ is fixed. Throughout the paper we abbreviate $\cond{j}[\cdot]:=\E[\cdot\mid\cG_j]$.

\subsection{Joint and stop-gradient training}\label{sec:training}
The stop-gradient operator $\sg[x]$ evaluates to $x$ on the forward pass and has zero derivative during backpropagation. Applied only to the continuation target, it gives
\begin{equation}\label{eq:sg-residual}
 e_j^{\sg}=v_j+\inc_j-g_j(\sg[v_{j+1}]).
\end{equation}
Separating the target argument $v^-$ (on the same sample path as $v$) clarifies the difference between the two updates: define
\[
 F(v,\inc;v^-)=\frac12\sum_{j=1}^K\omega_j\E\left|v_j+\inc_j-g_j(v^-_{j+1})\right|^2.
\]
Joint differentiation identifies $v^-$ with $v$ before differentiating, whereas stop-gradient training holds $v^-$ fixed during differentiation and sets $v^-=v$ afterwards, yielding a semi-gradient update \cite{sutton2018}.

\paragraph{Two-interval illustration.}
Holding the increments fixed and perturbing $v_2$ by $\epsilon w$ for bounded $\cG_1$-measurable $w$, the first variation of half the joint loss (when $g_1$ is almost surely differentiable at $v_2$) is
\[
 \omega_2\E[e_2w]-\omega_1\E[e_1g'_1(v_2)w],
\]
where the second term comes from $v_2$ entering the target of interval~$1$. Detaching that target drops the second term, so stationarity over all such $w$ recovers $v_2=\E[\Phi_2\mid\cG_1]$.

\begin{figure}[!htbp]
\centering
\resizebox{\textwidth}{!}{
\begin{tikzpicture}[
  font=\footnotesize,
  >={Stealth[length=2mm]},
  plab/.style={font=\small\bfseries, text=cInk, anchor=west, inner sep=0pt},
  rowlab/.style={font=\scriptsize, text=cInk, anchor=east, inner sep=2pt},
  note/.style={font=\scriptsize, text=cInk!65},
  ebox/.style={draw=cInk!60, fill=cStop!10, rounded corners=2pt, align=center,
               inner sep=3pt, minimum height=6.5mm, text width=2.7cm, font=\scriptsize},
  ar/.style={->, draw=cInk!65, line width=0.6pt},
  hd/.style={->, draw=cStop!80!black, line width=0.8pt},
  lay/.style={draw=cInk!80, line width=1pt},
  dotn/.style={circle, fill=cInk, inner sep=1.3pt},
  rbox/.style={draw=cInk!55, fill=white, rounded corners=2pt, align=center,
               inner sep=3pt, font=\scriptsize},
  lbox/.style={draw=cInk!70, fill=cStop!10, rounded corners=2pt, align=center,
               inner sep=4pt, font=\scriptsize},
  grad/.style={->, draw=cJoint!85!black, line width=0.8pt, dash pattern=on 3pt off 1.5pt},
  gstop/.style={draw=cJoint!85!black, line width=0.8pt, dash pattern=on 3pt off 1.5pt,
                -{Bar[width=3mm,line width=1.4pt]}},
]

\begin{scope}[shift={(0,0)}, x=0.31cm]
  \node[plab] at (-8.3,2.75) {(a) Time grids};
  \fill[cStop!12] (4,-0.12) rectangle (8,1.05);
  \draw[->, cInk!70] (-0.5,0) -- (33,0);
  \foreach \n in {0,...,32}{\draw[cInk!45] (\n,-0.07) -- (\n,0.07);}
  \node[rowlab] at (-0.6,0) {fine grid $t_n$};
  \draw[->, cInk!70] (-0.5,0.9) -- (33,0.9);
  \foreach \n in {0,4,...,32}{\draw[thick, cStop!80!black] (\n,0.77) -- (\n,1.03);}
  \foreach \n/\l in {0/0,4/1,8/2,12/3,16/4,20/5,24/6,28/7,32/8}{
    \node[font=\tiny, anchor=north, inner sep=1.5pt] at (\n,0.76) {$u_{\l}$};}
  \node[rowlab] at (-0.6,0.9) {learning grid $u_i$};
  \draw[->, cInk!70] (-0.5,1.8) -- (33,1.8);
  \foreach \n in {0,12,20,32}{\fill[cInk] (\n,1.8) circle (1.8pt);}
  \foreach \n/\l in {0/{T_0=0},12/{T_1},20/{T_2},32/{T_3=T}}{
    \node[font=\tiny, anchor=south, inner sep=2pt] at (\n,1.84) {$\l$};}
  \node[rowlab] at (-0.6,1.8) {exercise dates $T_j$};
  \foreach \n in {0,4,...,32}{\draw[densely dashed, cInk!20] (\n,0.08) -- (\n,0.76);}
  \foreach \n in {0,12,20,32}{\draw[densely dashed, cInk!20] (\n,1.04) -- (\n,1.76);}
  \draw[->, cStop!80!black, thick] (6,-0.45) -- (6,0.7);
  \node[note, anchor=west, text=cStop!70!black] at (6.3,-0.38)
    {$\ell_1=\LogSig^M(X)_{u_1,u_2}$, \quad $\Delta W_1=W_{u_2}-W_{u_1}$};
\end{scope}

\begin{scope}[shift={(0,-1.6)}]
  \node[plab] at (-2.57,0.75) {(b) Shared encoder and interval heads};
  \node[ebox] (E1) at (-0.6,-0.55) {fine-grid path $\Ipl S^{\mathrm f}$};
  \node[ebox] (E2) at (-0.6,-1.45) {local log-signatures $\ell_i$};
  \node[ebox] (E3) at (-0.6,-2.35) {shared Neural\\ RDE};
  \node[ebox] (E4) at (-0.6,-3.25) {hidden states $H_i^\theta$};
  \draw[ar] (E1) -- (E2); \draw[ar] (E2) -- (E3); \draw[ar] (E3) -- (E4);
  \draw[cStop!80!black, line width=0.8pt] (1.55,-0.85) -- (1.55,-3.25);
  \draw[hd] (E4.east) -- (1.55,-3.25);
  \node[note, anchor=north, align=center] at (1.55,-3.4) {head input\\ $\xi_i=(H_i^\theta,X_{u_i})$};
  \foreach \y/\lab/\hl/\ta/\tb/\val in {%
     -0.85/{interval 1}/{y_0,\ \psi^Z_1}/{T_0}/{T_1}/{\hY_{1,T_1}},
     -1.85/{interval 2}/{\psi^Y_2,\ \psi^Z_2}/{T_1}/{T_2}/{\hY_{2,T_2}},
     -3.25/{interval $K$}/{\psi^Y_K,\ \psi^Z_K}/{T_{K-1}}/{T_K}/{\hY_{K,T}}}{
    \draw[hd] (1.55,\y) -- (3.6,\y);
    \node[font=\scriptsize, anchor=south, inner sep=1.5pt] at (2.55,\y) {$\hl$};
    \draw[lay] (3.65,\y) -- (9.2,\y);
    \foreach \x in {3.65,4.45,...,9.2}{\draw[cInk!50] (\x,\y-0.07) -- (\x,\y+0.07);}
    \node[dotn] at (3.65,\y) {}; \node[dotn] at (9.2,\y) {};
    \node[note, anchor=south west, inner sep=2pt] at (3.7,\y+0.03) {\lab};
    \node[font=\tiny, anchor=north, inner sep=2pt] at (3.65,\y-0.08) {$\ta$};
    \node[font=\tiny, anchor=north, inner sep=2pt] at (9.2,\y-0.08) {$\tb$};
    \node[font=\scriptsize, anchor=west, inner sep=3pt] at (9.3,\y) {$\val$};}
  \node at (6.4,-2.5) {$\vdots$};
  \draw[->, cInk!65, line width=0.8pt] (3.65,-0.2) -- (9.2,-0.2);
  \node[font=\scriptsize, anchor=south, inner sep=1.5pt] at (6.42,-0.2)
    {forward recursion \eqref{eq:scheme}: $\hY_{j,u_{i+1}}=\hY_{j,u_i}+\hZ_{u_i}^\top\Delta W_i$};
\end{scope}

\begin{scope}[shift={(0,-6.5)}]
  \node[plab] at (-2.57,0.25) {(c) Stop-gradient training loss (Bermudan)};
  \draw[lay, ->] (-1.2,-0.3) -- (2.6,-0.3);
  \draw[lay, ->] (2.6,-1.0) -- (6.4,-1.0);
  \draw[lay, ->] (6.4,-1.7) -- (10.2,-1.7);
  \foreach \p in {(-1.2,-0.3),(2.6,-0.3),(2.6,-1.0),(6.4,-1.0),(6.4,-1.7),(10.2,-1.7)}{\node[dotn] at \p {};}
  \node[font=\scriptsize, anchor=east] at (-1.25,-0.3) {$y_0$};
  \node[font=\scriptsize, anchor=south east, inner sep=1pt] at (3.55,-0.45) {$\hY_{1,T_1}$};
  \node[font=\scriptsize, anchor=south east, inner sep=1pt] at (6.35,-0.95) {$\hY_{2,T_2}$};
  \node[font=\scriptsize, anchor=south, inner sep=2pt] at (10.2,-1.65) {$\hY_{K,T}$};
  \node[font=\scriptsize, anchor=north east, inner sep=1pt] at (2.55,-1.05) {$\hY_{2,T_1}$};
  \node[font=\scriptsize, anchor=north east, inner sep=1pt] at (6.35,-1.75) {$\hY_{3,T_2}$};
  \node[rbox] (e1) at (2.6,-2.75) {$e^{\sg}_1=\hY_{1,T_1}-\max\{\Phi^{\mathrm f}_1,\sg[\hY_{2,T_1}]\}$};
  \node[rbox] (e2) at (7.4,-2.75) {$e^{\sg}_2=\hY_{2,T_2}-\max\{\Phi^{\mathrm f}_2,\sg[\hY_{3,T_2}]\}$};
  \node[rbox] (eK) at (11.6,-2.75) {$e_K=\hY_{K,T}-\Phi^{\mathrm f}_K$};
  \coordinate (g1) at ($(e1.north)+(-1.6,0)$);
  \coordinate (g1top) at (0,-0.36);
  \draw[grad] (g1) -- (g1 |- g1top);
  \node[font=\tiny, text=cJoint!85!black, anchor=east, align=right] at ($(g1)+(-0.1,1.0)$) {gradient\\ reaches interval 1};
  \draw[ar] (2.6,-1.06) -- ($(e1.north)+(0,0)$);
  \draw[gstop] ($(e1.north)+(0.35,0)$) -- ++(0,0.75);
  \node[font=\tiny, text=cJoint!85!black, anchor=west, align=left] at ($(e1.north)+(0.45,0.45)$) {gradient\\ blocked};
  \draw[ar] (6.4,-1.06) -- (6.4,-2.45);
  \draw[ar] (10.2,-1.76) -- ($(eK.north)+(-1.4,0)$);
  \node[lbox] (L) at (5.0,-4.0) {$\cL^{\sg}_\omega(\theta)=\sum_{j=1}^K\omega_j\E\abs{e^{\sg}_j}^2$. One Adam step updates $y_0$, $\psi^Y_j$, $\psi^Z_j$ and the encoder};
  \draw[ar] (e1.south) -- (e1.south |- L.north);
  \draw[ar] (e2.south) -- (e2.south |- L.north);
  \draw[ar] (eK.south) |- (L.east);
\end{scope}
\end{tikzpicture}}
\caption{Overview of the method: (a) time grids, (b) shared encoder and interval heads, (c) stop-gradient training loss.}
\label{fig:framework}
\end{figure}
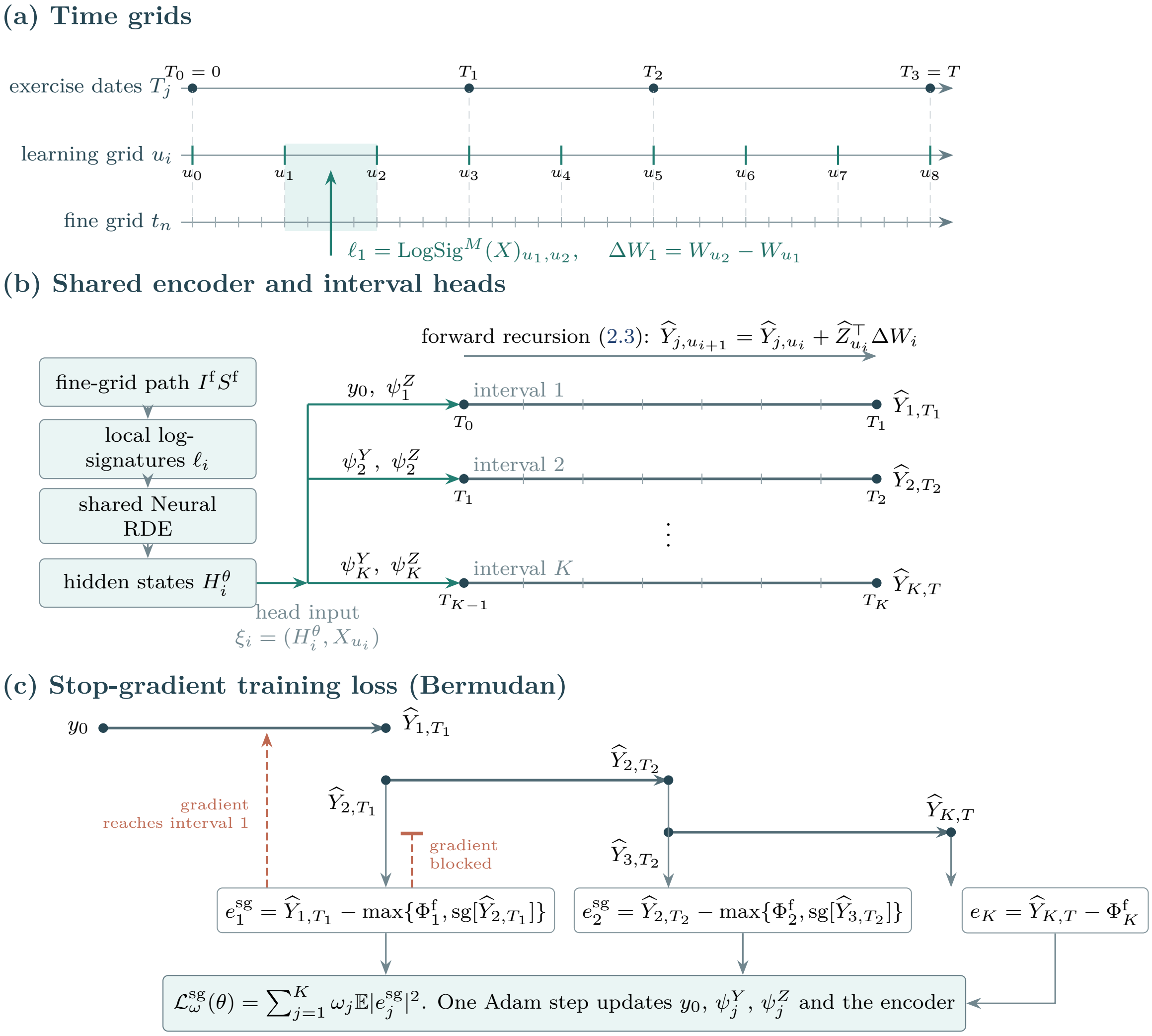

\Cref{fig:framework} illustrates the information flow. \Cref{alg:train} updates all intervals from a single batch as in compound BSDE training \cite{huang2026}. Joint training uses $e_j$ in place of $e_j^{\sg}$.

\begin{algorithm}[!htbp]
\caption{Stop-gradient training in discounted coordinates}\label{alg:train}
\begin{algorithmic}[1]
\Require Nested grids, interface dates, weights, batch size $B$, number of updates
\For{each training update}
  \State Simulate $B$ paths and compute the monitored rewards.
  \State Encode the completed segments sequentially to form $(\xi_i)_{i=0}^{N-1}$.
  \For{$j=1,\ldots,K$}
    \State Evaluate $v_j$ and the step integrands by \eqref{eq:heads}, using $v_1=y_0$.
    \State Run \eqref{eq:scheme} and set $\inc_j=\hY_{j,T_j}-v_j$.
  \EndFor
  \State Form $\frac1B\sum_{b=1}^B\sum_{j=1}^K\omega_j|e_j^{\sg,(b)}|^2$ using \eqref{eq:sg-residual}.
  \State Update $\theta$ with one optimizer step.
\EndFor
\end{algorithmic}
\end{algorithm}

\begin{table}[!htbp]
\centering\small
\caption{Principal notation for the recursion and error estimates.}
\label{tab:notation}
\begin{tabular}{@{}ll@{}}
\toprule
Symbol & Meaning\\\midrule
$T_j,\ u_i,\ t_n$ & Interface, learning and monitoring times\\
$h,\ \hf,\ m$ & Learning step, monitoring step and ratio $m=h/\hf$\\
$\cF_t,\ \cG_j$ & Full information at $t$ and available information at $T_j$\\
$v_j,\ v_j^*$ & Approximate and reference values at $T_{j-1}$, with $v_1=y_0$\\
$\inc_j$ & Martingale increment on interval $j$\\
$e_j,\ \ce_j$ & Endpoint residual and its conditional mean given $\cG_{j-1}$\\
$(Y,Z),\ (Y^{\mathrm f},Z^{\mathrm f})$ & Original and monitored solutions\\
$(\hY,\hZ)$ & Numerical value process and martingale integrand\\
$\cL_\omega,\ \cL$ & Weighted and unweighted population residual losses\\
$\emon,\ \varepsilon^\pi(Z)$ & Squared path monitoring and best step approximation errors\\
$\cG^M_{u_i}$ & Information in the completed level-$M$ log-signatures at $u_i$\\
$\Lstar$ & Infimum of the residual loss for the given grids and level $M$\\
$\etr(M),\ \enet(\theta)$ & Information truncation error and excess residual loss\\
$L_0,\ U_0$ & Primal lower and dual upper bounds\\
\bottomrule
\end{tabular}
\end{table}
\FloatBarrier

\section{Interface bias and dynamic programming consistency}\label{sec:stationary}
\subsection{Stationary equations}
Because the dynamic programming recursion \eqref{eq:reference} involves only the starting values $v_j$, we first derive the first-order conditions with respect to $v$ with the martingale increments held fixed.
\begin{definition}[Value-stationarity]
For each $j=1,\ldots,K$ and $w\in L^\infty(\cG_{j-1})$,
consider the perturbation
\[
 v_k^\epsilon=
 \begin{cases}
 v_j+\epsilon w, & k=j,\\
 v_k, & k\neq j.
 \end{cases}
\]
A pair $(v,\inc)$ is called \emph{value-stationary}
under the joint update if
\[
 \left.\frac{\dd}{\dd\epsilon}
 F(v^\epsilon,\inc;v^\epsilon)
 \right|_{\epsilon=0}=0,
\]
and under the stop-gradient update if
\[
 \left.\frac{\dd}{\dd\epsilon}
 F(v^\epsilon,\inc;v)
 \right|_{\epsilon=0}=0,
\]
for every $j$ and every such $w$.
\end{definition}
Throughout this section, $g_j'(y)$ denotes the derivative of $g_j$ with respect to its scalar argument $y$ with the sample path held fixed.
\begin{theorem}[Interface residual identity]\label{thm:stationary}
Let the interfaces be jointly measurable as in \cref{sec:setting}, with $g_j(0)\in L^2$ and Lipschitz constant at most one in the value argument. For the square-integrable values and increments of \eqref{eq:abstractloss}, both rules give $\ce_1=0$ at value-stationarity.
\begin{enumerate}[label=(\roman*)]
\item At a stop-gradient value-stationary point, $\ce_j=0$ for every $j$, hence $v_j=v_j^*$.
\item For joint differentiation suppose the derivative $g'_{j-1}(v_j)$ exists almost surely for each $j\ge2$. At joint value-stationarity,
\begin{equation}\label{eq:interfacebias}
 \ce_j=\frac{\omega_{j-1}}{\omega_j}
 \cond{j-1}[e_{j-1}g'_{j-1}(v_j)],\qquad 2\le j\le K.
\end{equation}
\end{enumerate}
In each case the stated conditions on $(\ce_j)_{j=1}^K$, including $\ce_1=0$, also suffice for value-stationarity.
\end{theorem}
\begin{proof}
With the targets fixed, only $e_j$ changes, by $\epsilon w$. Thus
\begin{align*}
 \left.\frac{\dd}{\dd\epsilon}F(v^\epsilon,\inc;v)\right|_{\epsilon=0}
 &=\omega_j\E[e_jw]=\omega_j\E[\ce_jw].
\end{align*}
Taking $w=\operatorname{sgn}(\ce_j)$ proves necessity of $\ce_j=0$, and the converse follows by substitution. Equation \eqref{eq:conditional} then reduces to \eqref{eq:reference}. For $j=1$ both rules coincide, so $\ce_1=\E e_1=0$ at either stationary point.

For $j\ge2$ the joint update also changes $e_{j-1}$ to $e_{j-1}^\epsilon=v_{j-1}+\inc_{j-1}-g_{j-1}(v_j+\epsilon w)$. For $0<|\epsilon|\le1$,
\begin{align*}
 \frac{e_{j-1}^\epsilon-e_{j-1}}{\epsilon}&\longrightarrow -g'_{j-1}(v_j)w\quad\text{a.s.},\\
 \left|\frac{(e_{j-1}^\epsilon)^2-e_{j-1}^2}{\epsilon}\right|
 &\le (2|e_{j-1}|+|w|)|w|\in L^1.
\end{align*}
By dominated convergence and $w\in L^\infty(\cG_{j-1})$,
\begin{align*}
 \left.\frac{\dd}{\dd\epsilon}F(v^\epsilon,\inc;v^\epsilon)\right|_{\epsilon=0}
 &=\omega_j\E[e_jw]-\omega_{j-1}\E[e_{j-1}g'_{j-1}(v_j)w]\\
 &=\E\!\left[w\left(\omega_j\ce_j-\omega_{j-1}\cond{j-1}[e_{j-1}g'_{j-1}(v_j)]\right)\right].
\end{align*}
Testing with the sign of the $\cG_{j-1}$-measurable factor multiplying $w$ proves the equivalence with \eqref{eq:interfacebias}.
\end{proof}

\subsection{Exact propagation through the interfaces}\label{sec:propagation}
The derivative in \eqref{eq:interfacebias} tells us how the preceding residual enters a single stationary equation. A different quantity determines how much of that local error reaches time zero. Write $\delta_j=v_j-v_j^*$ for $1\le j\le K$. For $j<K$ let
\begin{equation}\label{eq:secant}
 a_j=\begin{cases}
 \displaystyle\frac{g_j(v_{j+1})-g_j(v_{j+1}^*)}{\delta_{j+1}},
    &\delta_{j+1}\ne0,\\[5pt]
 0,&\delta_{j+1}=0 .
 \end{cases}
 \qquad \bar a_j=\cond{j}[a_j].
\end{equation}
Thus $g_j(v_{j+1})-g_j(v_{j+1}^*)=a_j\delta_{j+1}$ with $|a_j|\le 1$ by nonexpansiveness of $g_j$. Since $a_j$ need not be $\cG_j$-measurable when the interface depends on unobserved information, its conditional expectation $\bar a_j=\cond{j}[a_j]$ (which still satisfies $|\bar a_j|\le 1$) acts as the propagation factor across interface~$j$.

\begin{theorem}[Exact propagation of conditional residuals]\label{thm:propagation}
Under the integrability and nonexpansiveness assumptions of \cref{thm:stationary}, put
$P_{i,j}=\prod_{\ell=i}^{j-1}\bar a_\ell$ for $1\le i\le j\le K$, with $P_{i,i}=1$.
For arbitrary admissible outputs,
\begin{equation}\label{eq:propagate}
 v_i-v_i^*=\cond{i-1}\left[\sum_{j=i}^K P_{i,j}\ce_j\right],
 \qquad y_0-v_1^*=\sum_{j=1}^K\E[P_{1,j}\ce_j].
\end{equation}
If the outputs are jointly value-stationary and the derivatives in \cref{thm:stationary}(ii) exist, then
\begin{equation}\label{eq:jointbias}
 y_0-v_1^*=\sum_{j=2}^K\frac{\omega_{j-1}}{\omega_j}
 \E\!\left[P_{1,j}\,e_{j-1}\,g'_{j-1}(v_j)\right].
\end{equation}
\end{theorem}
\begin{proof}
Since $g_K$ is constant in $y$, $\delta_K=\ce_K$. Suppose \eqref{eq:propagate} holds at $i+1$. Using $\delta_{i+1}\in L^2(\cG_i)$ and $\bar a_i\in L^\infty(\cG_i)$, we find
\begin{align*}
 \delta_i
 &=\ce_i+\cond{i-1}[a_i\delta_{i+1}]
 =\ce_i+\cond{i-1}[\bar a_i\delta_{i+1}]\\
 &=\ce_i+\cond{i-1}\!\left[\bar a_i\cond{i}\!\left[\sum_{j=i+1}^K P_{i+1,j}\ce_j\right]\right]\\
 &=\cond{i-1}\!\left[\sum_{j=i}^K P_{i,j}\ce_j\right].
\end{align*}
At $i=1$, $\cG_0$ is trivial. At joint value-stationarity, $\ce_1=0$ and, by \eqref{eq:interfacebias} and $P_{1,j}\in L^\infty(\cG_{j-1})$,
\begin{align*}
 y_0-v_1^*
 &=\sum_{j=2}^K\frac{\omega_{j-1}}{\omega_j}
 \E\!\left[P_{1,j}\cond{j-1}[e_{j-1}g'_{j-1}(v_j)]\right]\\
 &=\sum_{j=2}^K\frac{\omega_{j-1}}{\omega_j}
 \E[P_{1,j}e_{j-1}g'_{j-1}(v_j)].\qedhere
\end{align*}
\end{proof}

For example, with $K=3$ and observable interfaces ($\bar a_j=a_j$), \eqref{eq:propagate} reduces to $y_0-v_1^*=\E[\ce_1]+\E[a_1\ce_2]+\E[a_1a_2\ce_3]$, weighting each later conditional residual by the product of earlier secant slopes.

\subsection{Bias in optimal stopping}
\begin{corollary}[Observable stopping rewards]\label[corollary]{cor:stopping}
For the maximum interface with observable rewards, every value-stationary point of the stop-gradient rule has initial value $V_0^{\cG}$. At a joint value-stationary point with $\Q(v_j=\Phi_{j-1})=0$ for $j\ge2$,
\[
 |y_0-V_0^{\cG}|\le
 \sum_{j=2}^K\frac{\omega_{j-1}}{\omega_j}
 \E\left[|e_{j-1}|\1_{\{v_j>\Phi_{j-1}\}}\right].
\]
\end{corollary}
\begin{proof}
Observability implies $v_1^*=V_0^{\cG}$, so \cref{thm:stationary}(i) proves the stop-gradient assertion. For the joint rule, monotonicity and nonexpansiveness imply $0\le a_j\le1$, including $a_j=0$ on $\{\delta_{j+1}=0\}$. Since ties have probability zero, $g'_{j-1}(v_j)=\1_{\{v_j>\Phi_{j-1}\}}$. By \eqref{eq:jointbias},
\begin{align*}
 |y_0-V_0^{\cG}|
 &\le\sum_{j=2}^K\frac{\omega_{j-1}}{\omega_j}
 \E[P_{1,j}|e_{j-1}|\1_{\{v_j>\Phi_{j-1}\}}]\\
 &\le\sum_{j=2}^K\frac{\omega_{j-1}}{\omega_j}
 \E[|e_{j-1}|\1_{\{v_j>\Phi_{j-1}\}}].\qedhere
\end{align*}
\end{proof}

\begin{remark}[Sign of the interface bias]
\Cref{prop:twolayer} decomposes the two-interval bias for the maximum interface. The constructions in \cref{ex:downward} show that the bias in \eqref{eq:jointbias} can have either sign at joint value-stationarity.
\end{remark}
\subsection{Approximate consistency}
\begin{corollary}[Conditional residual stability]\label[corollary]{cor:conditional}
For any admissible values and increments and $q\in\{1,2\}$,
\[
 \|v_j-v_j^*\|_q\le\sum_{k=j}^K\|\ce_k\|_q,\qquad
 |y_0-v_1^*|^2\le K\sum_{j=1}^K\|\ce_j\|_2^2 .
\]
For observable stopping rewards,
\[
 |y_0-V_0|\le V_0-V_0^{\cG}+\sum_j\|\ce_j\|_1 .
\]
\end{corollary}
\begin{proof}
By \eqref{eq:propagate}, conditional contraction and $|P_{j,k}|\le1$,
\begin{align*}
 \|\delta_j\|_q
 &\le\sum_{k=j}^K\|P_{j,k}\ce_k\|_q\le\sum_{k=j}^K\|\ce_k\|_q,\\
 |y_0-v_1^*|^2
 &\le\left(\sum_k\|\ce_k\|_2\right)^2\le K\sum_k\|\ce_k\|_2^2 .
\end{align*}
For observable rewards, $\mathcal T(\cG)\subseteq\mathcal T(\F)$ implies $v_1^*=V_0^{\cG}\le V_0$. Hence
\[
 |y_0-V_0|\le|\delta_1|+V_0-V_0^{\cG}
 \le\sum_k\|\ce_k\|_1+V_0-V_0^{\cG}.\qedhere
\]
\end{proof}
This bound separates the information loss $V_0-V_0^{\cG}$, determined solely by $\cG$, from the conditional residuals measuring departure from dynamic programming.

\subsection{From function-space to parameter stationarity}
\label{sec:finite-parameterizations}
\Cref{thm:stationary} assumes that each $v_j$ can be perturbed in every bounded $\cG_{j-1}$-measurable direction. In a finite-dimensional network, perturbations are instead confined to the tangent space of the parameterization (for instance, $\operatorname{span}\{1,\phi\}$ when $v_j=\alpha_0+\alpha_1\phi$ with $\phi\in L^2(\cG_{j-1})$).

Formally, suppose each starting value $v_j=v_j(\alpha_j)$ is governed by a private parameter block $\alpha_j\in\R^{p_j}$ (with $\alpha_1=y_0$) whose variation leaves all other starting values and martingale increments unchanged, and that $v_j:\R^{p_j}\to L^2(\cG_{j-1})$ is Fr\'echet differentiable at $\alpha_j$ with derivative $\Lambda_j:=D_{\alpha_j}v_j:\R^{p_j}\to L^2(\cG_{j-1})$. First-order perturbations then span the finite-dimensional \emph{tangent space} $\mathcal T_j:=\{\Lambda_j u:u\in\R^{p_j}\}\subseteq L^2(\cG_{j-1})$, and the orthogonal projection $\Pi_j$ onto $\mathcal T_j$ decomposes $\ce_j=\Pi_j\ce_j+(I-\Pi_j)\ce_j$.
\begin{proposition}[Stationarity under finite-dimensional parameterization]\label[proposition]{prop:projection}
Let $d_j\in\R^{p_j}$ denote the gradient of the stop-gradient objective with respect to the value-head
parameters $\alpha_j$, defined by
\[
 d_j:=\left. \nabla_{\alpha_j}F(v,\inc;v^-)\right|_{v^-=v}.
\]
Then the following statements hold.
\begin{enumerate}[label=(\roman*)]
\item The parameter gradient satisfies $d_j=\omega_j\Lambda_j^*\ce_j$, where $\Lambda_j^*$ denotes the adjoint of $\Lambda_j$. In particular, $d_j=0$ if and only if $\Pi_j\ce_j=0$.
\item If $\Lambda_j\neq0$ and $s_j$ denotes its smallest
positive singular value, then
\[
 \|\Pi_j\ce_j\|_2
 \leq\frac{\|d_j\|}{\omega_j s_j}.
\]
If $\Lambda_j=0$, then $\Pi_j\ce_j=0$.
\end{enumerate}
\end{proposition}
\begin{proof}
For a private block $\alpha_j$, only $v_j$ varies when the targets are frozen. Since $\Lambda_j u\in L^2(\cG_{j-1})$, for every $u\in\R^{p_j}$,
\begin{align*}
 \langle d_j,u\rangle
 &=\omega_j\E[e_j\Lambda_j u]
 =\omega_j\E[\ce_j\Lambda_j u]
 =\omega_j\langle\Lambda_j^*\ce_j,u\rangle,\\
 d_j=0&\iff \ce_j\in\ker\Lambda_j^*=\mathcal T_j^\perp
 \iff \Pi_j\ce_j=0.
\end{align*}
If $\Lambda_j=0$, then $\Pi_j=0$. Otherwise the left singular vectors $\zeta_k$ for the positive singular values $s_{j,k}$ form an orthonormal basis of $\mathcal T_j$. Hence
\begin{align*}
 \omega_j^{-2}\|d_j\|^2
 &=\|\Lambda_j^*\ce_j\|^2
 =\sum_k s_{j,k}^2|\langle\zeta_k,\ce_j\rangle|^2\\
 &\ge s_j^2\sum_k|\langle\zeta_k,\ce_j\rangle|^2
 =s_j^2\|\Pi_j\ce_j\|_2^2.\qedhere
\end{align*}
\end{proof}
Thus, a vanishing parameter gradient leaves the
component of the conditional residual orthogonal
to the tangent space uncontrolled.

\section{Stability and error analysis}\label{sec:analysis}
Conditional residuals control the starting values alone and cannot detect errors in the martingale integrand. Controlling the full pair $(Y,Z)$, time discretization, and the primal--dual stopping gap requires the full residual loss \eqref{eq:abstractloss}.

\subsection{Path-space setting and well-posedness}
On the Brownian space of \cref{sec:setting}, let the forward state solve the stochastic differential equation (SDE)
\begin{equation}\label{eq:sde}
\dd S_t=b(t,S_t)\dd t+\sigma(t,S_t)\dd W_t,\quad S_0=s_0\in\R^d .
\end{equation}
We write $S_{[0,t]}$ for the path on $[0,t]$ and $\norm{x}_{\infty,t}=\sup_{s\le t}\abs{x_s}$ for the sup norm of a path $x$ on $[0,t]$.

\begin{assumption}\label{ass:sde}
The deterministic coefficients $b:[0,T]\times\R^d\to\R^d$ and $\sigma:[0,T]\times\R^d\to\R^{d\times d}$ satisfy
\[
 |b(t,x)-b(s,x')|+|\sigma(t,x)-\sigma(s,x')|
 \le L\bigl(|x-x'|+|t-s|^{1/2}\bigr)
\]
for all $s,t,x,x'$, with the Hilbert--Schmidt norm for matrices.
\end{assumption}

We take $s_0$ deterministic. From now on the random interfaces in \eqref{eq:cbsde} have the form $g_j(S_{[0,T_j]},y)$ with $g_K(x,y)=\Phi_K(x)$.
\begin{assumption}\label{ass:link}
There exists a constant $L_g\ge0$ such that for all $j=1,\dots,K$, all continuous paths $x,x'$, and all $y,y'\in\R$,
\[
\abs{g_j(x,y)-g_j(x',y')}\le\max\bigl\{L_g\norm{x-x'}_{\infty,T_j},\ \abs{y-y'}\bigr\}.
\]
\end{assumption}

The maximum interface satisfies \cref{ass:link} for uniformly Lipschitz rewards, including those based on an arithmetic running average. The maximum in \cref{ass:link} keeps the path Lipschitz bound uniform in $K$. Throughout the estimates $C$ may depend on $d,s_0,T,b,\sigma,L_g$ but is independent of the grids, $K$ and the approximation parameters.
\begin{theorem}[Well-posedness]\label{thm:wellposed}
Let \cref{ass:sde,ass:link} hold.
\begin{enumerate}[label=(\roman*)]
\item The compound BSDE \eqref{eq:cbsde} has a unique square-integrable solution $(Y_j,Z_j)_{j=1}^K$.
\item Identifying a history $x$ with its constant extension $x_{\cdot\wedge t}$ on $[0,T]$, there exist Borel functionals $U_j$ such that $Y_{j,t}=U_j(t,S_{[0,t]})$ on $[T_{j-1},T_j]$, defined by $U_K(t,x)=\E[\Phi_K(S^{t,x}_{[0,T]})]$ and, for $j<K$, by
\[
U_j(t,x)=\E\left[g_j\left(S^{t,x}_{[0,T_j]},\,U_{j+1}(T_j,S^{t,x}_{[0,T_j]})\right)\right],
\]
where $S^{t,x}$ equals $x$ on $[0,t]$ and follows \eqref{eq:sde} afterwards.
\item There exists a constant $C$ depending only on $T$ and the Lipschitz constants of $b,\sigma$ such that $\abs{U_j(t,x)-U_j(t,x')}\le CL_g\norm{x-x'}_{\infty,t}$ for all $j$ and $K$.
\item For maximum interfaces with square-integrable adapted rewards, $(Y_{k,T_k})_{k\le K}$ is the Snell envelope of $(\Phi_k)_{k\le K}$ and $Y_{1,0}=V_0$. The rule $\tau^*=\min\{T_k:k<K,\ \Phi_k\ge Y_{k+1,T_k}\}\wedge T_K$ is optimal, and
\begin{equation}\label{eq:dual-identity}
\max_{1\le k\le K}\left(\Phi_k-\int_0^{T_k}Z_s^\top\dd W_s\right)=V_0\quad\text{a.s.},
\end{equation}
where $Z=Z_j$ on $[T_{j-1},T_j)$.
\end{enumerate}
\end{theorem}

Backward induction and Brownian martingale representation yield the interval solutions, conditioning on the observed path gives the functionals $U_j$, and Gronwall's inequality together with the maximum in \cref{ass:link} keeps the path Lipschitz constant uniform in $K$; concatenating the interval martingales in the Snell recursion proves \eqref{eq:dual-identity} (see \cref{app:wellposed} for details).

\subsection{A posteriori stability}\label{sec:aposteriori}

Because \cref{sec:grids} separates path monitoring on the fine grid from integrand approximation on the learning grid, we introduce the \emph{monitored solution} $(Y^{\mathrm f},Z^{\mathrm f})$ of the compound BSDE with interfaces $g_j^{\mathrm f}$ and initial value $V_0^{\mathrm f}=Y_{1,0}^{\mathrm f}$. Splitting $Y-\hY=(Y-Y^{\mathrm f})+(Y^{\mathrm f}-\hY)$ and $Z-\hZ=(Z-Z^{\mathrm f})+(Z^{\mathrm f}-\hZ)$ separates path monitoring error from numerical approximation error, the latter controlled directly by $\cL(\theta)$.

\begin{theorem}[A posteriori estimate]\label{thm:aposteriori}
Assume $g_j^{\mathrm f}$ satisfies the measurability and nonexpansiveness conditions of \cref{sec:setting} with $g_j^{\mathrm f}(0)\in L^2$. Use \eqref{eq:scheme} and its stochastic integral interpolation, with $\cL(\theta)$ evaluated using the same $g_j^{\mathrm f}$ and $\hZ$. Let $y_0\in\R$, $v_j=\hY_{j,T_{j-1}}$ ($j\ge2$), and $\hZ_{u_i}$ be any square-integrable outputs adapted to $\F$, with $\theta$ denoting the chosen approximation, whether parameterized or unrestricted. Then
\begin{equation}\label{eq:aposteriori}
\max_j\sup_{t}\E\abs{Y^{\mathrm f}_{j,t}-\hY_{j,t}}^2+\sum_{j=1}^K\E\int_{T_{j-1}}^{T_j}\abs{Z^{\mathrm f}_{j,t}-\hZ_t}^2\dd t\le2K\,\cL(\theta).
\end{equation}
Each of the two terms is bounded by $K\cL(\theta)$, and $\abs{y_0-V^{\mathrm f}_0}\le\sum_j\norm{e_j}_2$. Conversely, $\cL(\theta)\le4\sum_j\E\abs{Y^{\mathrm f}_{j,T_j}-\hY_{j,T_j}}^2$.
\end{theorem}

\begin{proof}

Let $\delta Y_{j,t}=Y^{\mathrm f}_{j,t}-\hY_{j,t}$ and $\delta Z_{j,t}=Z^{\mathrm f}_{j,t}-\hZ_t$. Both value processes are martingales on interval $j$, so $\delta Y_{j,t}=\delta Y_{j,T_{j-1}}+\int_{T_{j-1}}^t\delta Z_{j,s}^\top\dd W_s$, and by It\^o's isometry
\[
\E\abs{\delta Y_{j,t}}^2=\E\abs{\delta Y_{j,T_{j-1}}}^2+\E\int_{T_{j-1}}^t\abs{\delta Z_{j,s}}^2\dd s .
\]
Hence $\sup_t\E\abs{\delta Y_{j,t}}^2=\E\abs{\delta Y_{j,T_j}}^2$ and $\E\int_{T_{j-1}}^{T_j}\abs{\delta Z_{j,t}}^2\dd t=\norm{\delta Y_{j,T_j}}_2^2-\norm{\delta Y_{j,T_{j-1}}}_2^2$. At the terminal time $T$, $\delta Y_{K,T}=-e_K$. By nonexpansiveness, for $j<K$,
\begin{align*}
 \delta Y_{j,T_j}
 &=g^{\mathrm f}_j(Y^{\mathrm f}_{j+1,T_j})-g^{\mathrm f}_j(\hY_{j+1,T_j})-e_j,\\
 \norm{\delta Y_{j,T_j}}_2
 &\le\norm{\delta Y_{j+1,T_j}}_2+\norm{e_j}_2
 \le\norm{\delta Y_{j+1,T_{j+1}}}_2+\norm{e_j}_2.
\end{align*}
Iterating and applying Cauchy--Schwarz,
\[
 \max_j\sup_t\E\abs{\delta Y_{j,t}}^2
 \le\left(\sum_k\norm{e_k}_2\right)^2\le K\cL(\theta).
\]
Summing the isometries over intervals, we find
\begin{align*}
\abs{y_0-V^{\mathrm f}_0}^2+\sum_{j=1}^K\E\int_{T_{j-1}}^{T_j}\abs{\delta Z_{j,t}}^2\dd t
&=\norm{e_K}_2^2+\sum_{j=1}^{K-1}\left(\norm{\delta Y_{j,T_j}}_2^2-\norm{\delta Y_{j+1,T_j}}_2^2\right)\\
&\le\sum_{j=1}^K\norm{e_j}_2^2+2\sum_{j=1}^{K-1}\norm{e_j}_2\norm{\delta Y_{j+1,T_j}}_2\\
&\le\left(\sum_{j=1}^K\norm{e_j}_2\right)^2\le K\cL(\theta).
\end{align*}
Conversely, $\norm{e_j}_2\le\norm{\delta Y_{j,T_j}}_2+\norm{\delta Y_{j+1,T_{j+1}}}_2$ for $j<K$, so
\begin{align*}
 \cL(\theta)&\le\norm{\delta Y_{K,T}}_2^2+
 2\sum_{j<K}\bigl(\norm{\delta Y_{j,T_j}}_2^2+\norm{\delta Y_{j+1,T_{j+1}}}_2^2\bigr)\\
 &\le4\sum_j\norm{\delta Y_{j,T_j}}_2^2.\qedhere
\end{align*}
\end{proof}

The estimate holds for any admissible approximation, regardless of the training method or whether stationarity has been reached. The loss can be estimated from simulated paths without access to the exact solution.

\begin{remark}
The a posteriori estimate in \cite[Assumption~3 and Thm.~3.4]{huang2026} for general drivers requires a smallness condition involving the time horizon and the Lipschitz constant of the driver. For the linear driver considered here, discounting eliminates the drift term and reduces the BSDE on each interval to a martingale representation. Consequently, the estimate holds for arbitrary time horizons without such a restriction.
\end{remark}

\subsection{Discretization}\label{sec:disc}

Two discretization errors remain to be quantified. The fine grid determines the accuracy of the monitored state path, which we measure by $\emon:=\E\norm{S-\Ipl S^{\mathrm f}}_{\infty,T}^2$. The learning grid restricts the integrand to predictable step processes. On $[u_i,u_{i+1})$, the optimal coefficient in $L^2(\cF_{u_i};\R^d)$ is
\[
 \bZ_{u_i}=\frac1h\E\left[\int_{u_i}^{u_{i+1}}Z_t\dd t\,\middle|\,\cF_{u_i}\right].
\]
Indeed, $\E[\int_{u_i}^{u_{i+1}}(Z_t-\bZ_{u_i})\dd t\mid\cF_{u_i}]=0$. Expanding the square for any $A\in L^2(\cF_{u_i};\R^d)$ therefore gives the projection identity
\begin{equation}\label{eq:proj-best}
 \E\int_{u_i}^{u_{i+1}}|Z_t-A|^2\dd t
 =\E\int_{u_i}^{u_{i+1}}|Z_t-\bZ_{u_i}|^2\dd t
 +h\,\E|A-\bZ_{u_i}|^2.
\end{equation}
With $\bZ_t=\bZ_{u_i}$ on each cell, the minimal squared approximation error is
\[
 \varepsilon^\pi(Z):=\E\int_0^T |Z_t-\bZ_t|^2\dd t.
\]

\begin{theorem}[Discretization]\label{thm:discretisation}
Suppose \cref{ass:sde,ass:link} hold and the fine-grid states satisfy \cref{sec:grids}.
\begin{enumerate}[label=(\alph*)]
\item $\max_j\sup_{t}\E\abs{Y_{j,t}-Y^{\mathrm f}_{j,t}}^2\le L_g^2\emon$ and $\sum_{j=1}^K\E\int_{T_{j-1}}^{T_j}\abs{Z_{j,t}-Z^{\mathrm f}_{j,t}}^2\dd t\le KL_g^2\emon$.
\item The learning-grid error satisfies $\varepsilon^\pi(Z)\le CKh$. For the monitoring rate, assume in addition that either $S^{\mathrm f}_{t_n}=S_{t_n}$ almost surely at every node or
\[
 S^{\mathrm f}_{t_{n+1}}=S^{\mathrm f}_{t_n}
 +b(t_n,S^{\mathrm f}_{t_n})\hf
 +\sigma(t_n,S^{\mathrm f}_{t_n})(W_{t_{n+1}}-W_{t_n})
\]
with the same $W$ as in \eqref{eq:sde}. Then $\emon\le C\hf\log(2T/\hf)$.
\end{enumerate}
\end{theorem}

In brief, backward induction under \cref{ass:link} and It\^o's isometry give~(a), while~(b) compares both interpolants against the continuous Euler scheme and adapts the $L^2$-regularity estimate of \cite[Thm.~3.1]{zhang2004} via smooth approximations using the $K$-uniform Lipschitz bound of \cref{thm:wellposed}(iii); the full proof is deferred to \cref{app:discretisation}.

The monitoring bound on the value in part~(a) is uniform in $K$, whereas the aggregate integrand estimates sum $O(h)$ and $O(\emon)$ contributions across the $K$ intervals (so $CKh=O(KT/N)$ depends directly on the number of learning steps $N/K$ per interval).

\begin{corollary}[Error relative to the original solution]\label[corollary]{cor:continuous}
Under the assumptions of \cref{thm:aposteriori} and \cref{thm:discretisation}(a),
\[
 \max_j\sup_t\E\abs{Y_{j,t}-\hY_{j,t}}^2
 +\sum_{j=1}^K\E\int_{T_{j-1}}^{T_j}\abs{Z_{j,t}-\hZ_t}^2\dd t
 \le 4K\cL(\theta)+2(K+1)L_g^2\emon .
\]
\end{corollary}
\begin{proof}
Insert the monitored solution between the original and numerical solutions.
Apply $\abs{a+b}^2\le2\abs a^2+2\abs b^2$ to each component and use
\eqref{eq:aposteriori} and \cref{thm:discretisation}(a).
\end{proof}

\subsection{Primal--dual certificate}\label{sec:certificate}

Specializing to optimal stopping with nonnegative rewards, the same fitted pair $(\hY,\hZ)$ directly yields lower and upper bounds on $V_0^{\mathrm f}$ whose gap is controlled by $\cL(\theta)$.

At each decision date $T_k$, replacing the exact continuation value by $\hY_{k+1,T_k}$ (with an optional nonnegative stopping margin $\eex$) defines the admissible stopping rule
\[
\hat\tau
=\min\bigl\{
T_k:k<K,\ \Phi^{\mathrm f}_k>0,\ 
\Phi^{\mathrm f}_k\ge
\hY_{k+1,T_k}+\eex
\bigr\}\wedge T_K,
\]
where excluding zero-reward early stopping preserves optimality. Its expected reward gives the lower bound $L_0=\E\,\Phi^{\mathrm f}_{\hat\tau}\le V_0^{\mathrm f}$. On the dual side, $\widehat M_t=\int_0^t\hZ_s^\top\dd W_s$ is a square-integrable martingale, so optional sampling yields $\E\Phi^{\mathrm f}_\tau=\E[\Phi^{\mathrm f}_\tau-\widehat M_\tau]\le\E\max_{1\le k\le K}(\Phi^{\mathrm f}_k-\widehat M_{T_k})$ for every admissible $\tau$, and hence
\begin{equation}\label{eq:bounds}
V_0^{\mathrm f}\le U_0
:=\E\max_{1\le k\le K}
\bigl(\Phi^{\mathrm f}_k-\widehat M_{T_k}\bigr).
\end{equation}

\begin{theorem}[Primal--dual bounds and residual estimate]
\label{thm:primaldual}
Suppose that the interfaces are of the form $g_k^{\mathrm f}(y)=\max\{\Phi_k^{\mathrm f},y\}$ for $k<K$, with $g_K^{\mathrm f}=\Phi_K^{\mathrm f}$ and $0\le\Phi_k^{\mathrm f}\in L^2(\cF_{T_k})$. For any square-integrable adapted starting values and predictable square-integrable step integrands, the following estimates hold.

\begin{enumerate}[label=(\alph*)]

\item \emph{Validity of the bounds.}
\[
L_0\le V^{\mathrm f}_0\le U_0.
\]

\item \emph{Dual approximation error.}
\[
U_0-V^{\mathrm f}_0
\le
\left(
\E\int_0^T\abs{Z^{\mathrm f}_t-\hZ_t}^2\dd t
\right)^{1/2}
\le\sqrt{K\cL(\theta)}.
\]

\item \emph{Loss of the stopping strategy.}
\[
V^{\mathrm f}_0-L_0
\le\sum_{k=1}^{K-1}
\E\abs{\hY_{k+1,T_k}-Y^{\mathrm f}_{k+1,T_k}}
+(K-1)\eex.
\]

\item \emph{Residual estimate for the primal--dual gap.}
\begin{equation}\label{eq:duality-gap}
U_0-L_0
\le\sum_{j=1}^K\E\abs{e_j}+(K-1)\eex
\le\sqrt{K\cL(\theta)}+(K-1)\eex.
\end{equation}

\end{enumerate}
\end{theorem}

Parts~(a)--(c) follow from optional sampling, the dual identity \eqref{eq:dual-identity} applied to the error martingale with integrand $Z^{\mathrm f}-\hZ$, and a pathwise accounting of premature or delayed stopping. For~(d), the interface identity
\[
 \hY_{k,T_k}-\hY_{k+1,T_k}
 =(\Phi_k^{\mathrm f}-\hY_{k+1,T_k})^++e_k,\qquad k<K,
\]
compares both endpoints directly against $y_0$: summing along the path bounds $U_0-y_0$ by $\sum_j\E e_j^-$, while backward induction along $\hat\tau$ bounds $y_0-L_0$ by $\sum_j\E e_j^++(K-1)\eex$, avoiding accumulation of continuation-value errors (\cref{app:primaldual}).

\begin{remark}
The bounds in \cref{thm:primaldual} hold at the population level for the monitored value $V_0^{\mathrm f}$. Under \cref{ass:sde,ass:link}, by \cref{thm:discretisation}(a) they extend to the original optimal stopping value
$V_0$ as
\[
L_0-L_g\sqrt{\emon}
\le V_0\le
U_0+L_g\sqrt{\emon}.
\]
In numerical implementations, $L_0$ and $U_0$ are estimated using independent test paths, and the resulting Monte Carlo sampling uncertainty must be accounted for separately.
\end{remark}

\section{Log-signature approximation on path space}\label{sec:info}

We now instantiate the subfiltration $(\cG_j)_{j=0}^K$ of \cref{sec:setting,sec:stationary} using truncated log-signatures of successive learning segments, setting $\cG_j=\cG^M_{T_j}$ where $\cG^M_{u_i}$ is generated by the level-$M$ log-signatures completed by time $u_i$.

\subsection{Log-signatures of time-augmented segments}

On the learning grid $0=u_0<u_1<\cdots<u_N=T$ of \cref{sec:grids}, each segment $[u_i,u_{i+1}]$ spans $m$ fine monitoring steps. Augmenting the normalized state with time defines $X_t=\left(\frac{t}{T},\,D^{-1}(\Ipl S^{\mathrm f}_t-\mu)\right)\in\R^{1+d}$, where $\mu\in\R^d$ and the invertible diagonal matrix $D$ are frozen from independent pilot paths (conditioned on throughout). The level-$M$ signature of $X$ on $[s,t]$ collects the iterated integrals
\[
\Sig^{M}(X)_{s,t}=\left(1,\ \int_{s<\alpha<t}\dd X_{\alpha},\ \int_{s<\alpha<\beta<t}\dd X_{\alpha}\otimes\dd X_{\beta},\ \dots\right)
\]
up to order $M$. Chen's identity $\Sig^M(X)_{0,t}=\Sig^M(X)_{0,s}\otimes\Sig^M(X)_{s,t}$ determines the global signature from the segment signatures \cite{lyons1998}. Taking the tensor logarithm $\LogSig^M=\log_\otimes\Sig^M$ removes algebraic redundancies (shuffle relations) and packs the same information into $q_M$ minimal coordinates. The encoder receives only the local log-signatures
\begin{equation}\label{eq:local-logsig}
\ell_i=\LogSig^M(X)_{u_i,u_{i+1}}\in\R^{q_M},\quad i=0,\dots,N-1 .
\end{equation}

Level one gives increments. At level two, tensor exponentiation of the log-signature recovers the coordinate with state letter $a$ followed by time letter $0$:
\[
 \mathbf S_i^{a0}=\frac1T\int_{u_i}^{u_{i+1}}(X_s^a-X_{u_i}^a)\dd s .
\]
Together with the left endpoint, this gives the exact integral of a linearly interpolated state over the segment.

\subsection{Information recovery and truncation}

At each learning time $u_i$, compare the fine-grid history $\cG^\pi_{u_i}:=\sigma(S^{\mathrm f}_{t_n}:t_n\le u_i)$ with the encoder filtration $\cG^M_{u_i}:=\sigma(\ell_0,\ldots,\ell_{i-1})$. Since each $\ell_k$ is a measurable function of the fine-grid observations on $[u_k,u_{k+1}]$, we have $\cG^M_{u_i}\subseteq\cG^\pi_{u_i}\subseteq\cF_{u_i}$, and we ask when $\cG^M_{u_i}$ retains enough information to recover the monitored solution.

\begin{assumption}[fine-grid Markov]\label{ass:obs}
$S^{\mathrm f}_{t_{n+1}}=\Psi_n(S^{\mathrm f}_{t_n},W_{t_{n+1}}-W_{t_n})$ for Borel maps $\Psi_n$, with $S^{\mathrm f}_0=s_0$ deterministic. Each $g_j^{\mathrm f}(y)$ is a deterministic Borel function of $((S^{\mathrm f}_{t_n})_{t_n\le T_j},y)$, nonexpansive in $y$, with $g_j^{\mathrm f}(0)\in L^2$ and $g_K^{\mathrm f}(y)=\Phi_K^{\mathrm f}$.
\end{assumption}

Write $\bZ^{\mathrm f}_{u_i}=h^{-1}\E[\int_{u_i}^{u_{i+1}}Z_t^{\mathrm f}\dd t\mid\cF_{u_i}]$ for the step projection of the monitored integrand. The truncation error measures the information about the interval values and martingale integrands lost by conditioning on the encoder filtration $\cG^M$ instead of the fine-grid filtration:
\[
\etr(M)=\sum_{j=2}^K\E\bigl\lvert Y^{\mathrm f}_{j,T_{j-1}}-\E[Y^{\mathrm f}_{j,T_{j-1}}\mid\cG^{M}_{T_{j-1}}]\bigr\rvert^2+h\sum_i\E\bigl\lvert\bZ^{\mathrm f}_{u_i}-\E[\bZ^{\mathrm f}_{u_i}\mid\cG^{M}_{u_i}]\bigr\rvert^2 .
\]

\begin{lemma}[Information]\label[lemma]{lem:information}
Let \cref{ass:obs} hold.
\begin{enumerate}[label=(\roman*)]
\item $Y^{\mathrm f}_{j,u_i}$ and $\bZ^{\mathrm f}_{u_i}$ are $\cG^{\pi}_{u_i}$-measurable for $u_i\in[T_{j-1},T_j)$.
\item $\cG^{M}_{u_i}\subseteq\cG^{M+1}_{u_i}$, so $\etr(M)$ is nonincreasing in $M$.
\item If $M\ge m$, then $\cG^{M}_{u_i}=\cG^{\pi}_{u_i}$ for all $i$ and $\etr(M)=0$.
\item For maximum interfaces, if every $\Phi_j^{\mathrm f}$ depends on the current state only, then $\etr(M)=0$ for $M\ge1$. For the same interfaces, if every $\Phi_j^{\mathrm f}$ depends on the current state and $\int_0^{T_j}\Ipl S^{\mathrm f}_t\dd t$ only, as for arithmetic running-average rewards, then $\etr(M)=0$ for all $M\ge2$, regardless of $m$.
\end{enumerate}
\end{lemma}

Here~(i) and~(ii) follow from the fine-grid Markov property and projection monotonicity; for~(iii), the signature coordinates with $\nu=0,\dots,m-1$ time letters followed by one state letter form an invertible Vandermonde-type linear system in the $m$ fine increments, while~(iv) uses only the level-one increments and the level-two area integrals $\mathbf S_i^{a0}$ (\cref{app:information}).

\begin{corollary}[Recovery of the monitored value]\label[corollary]{cor:recovery}
Suppose the interfaces are maxima before $T$ and $\Phi_j^{\mathrm f}\in L^2(\cG^{M_0}_{T_j})$ for every $j$ at some level $M_0\ge1$. For each $M\ge M_0$, the stop-gradient estimate at value-stationarity equals $V_0^{\cG^M}$. These values satisfy
\[
 V_0^{\cG^M}\le V_0^{\cG^{M+1}}\le V_0^{\mathrm f},
 \qquad V_0^{\cG^M}=V_0^{\mathrm f}\quad\text{if }\etr(M)=0.
\]
\end{corollary}
\begin{proof}
By \cref{cor:stopping}, $y_0=V_0^{\cG^M}$ at stop-gradient value-stationarity. Since $\mathcal T(\cG^M)\subseteq\mathcal T(\cG^{M+1})\subseteq\mathcal T(\F)$, $V_0^{\cG^M}\le V_0^{\cG^{M+1}}\le V_0^{\mathrm f}$. If $\etr(M)=0$, then $Y_{j,T_{j-1}}^{\mathrm f}$ is $\cG^M_{T_{j-1}}$-measurable. Thus
\begin{align*}
 Y_{j,T_{j-1}}^{\mathrm f}
 &=\E[Y_{j,T_j}^{\mathrm f}\mid\cG^M_{T_{j-1}}]\\
 &=\begin{cases}
 \E[g_j^{\mathrm f}(Y_{j+1,T_j}^{\mathrm f})\mid\cG^M_{T_{j-1}}],&j<K,\\
 \E[\Phi_K^{\mathrm f}\mid\cG^M_{T_{K-1}}],&j=K .
 \end{cases}
\end{align*}
By uniqueness in \eqref{eq:reference}, $V_0^{\mathrm f}=Y_{1,0}^{\mathrm f}=v_1^*=V_0^{\cG^M}$.
\end{proof}
Full fine-grid path recovery at $M\ge m$ relies on inverting a Vandermonde system whose conditioning deteriorates as $m$ grows. In contrast, \cref{lem:information}(iv) shows that low truncation order ($M=2$) already suffices for arithmetic-average rewards independently of $m$.

\subsection{Neural RDE encoding of the log-signature sequence}\label{sec:method}

Because the raw sequence $(\ell_0,\ldots,\ell_{i-1})\in\R^{iq_M}$ grows in dimension with $i$, we summarize it in a fixed-dimensional hidden state $H_i^\theta\in\R^p$ updated recursively by
\begin{equation}\label{eq:hidden-update}
 H_{i+1}^\theta
 =R_\theta(H_i^\theta,\ell_i).
\end{equation}
The initial state $H_0^\theta$ is obtained from
a learned map of $X_0$. Following \cite{morrill2021}, we parameterize the update map $R_\theta$ using a Neural RDE. For each completed segment $[u_i,u_{i+1}]$, the corresponding log-signature $\ell_i$ determines the vector field of an ordinary differential equation on the hidden state space. Specifically, given $H_i^\theta$ and $\ell_i$, consider
\begin{equation}\label{eq:logode}
 \frac{\mathrm d\tilde H_i(s)}{\mathrm ds}
 =G_\theta(\tilde H_i(s))\,\ell_i,
 \qquad
 \tilde H_i(0)=H_i^\theta,
 \quad 0\le s\le1,
\end{equation}
where $G_\theta:\R^p\to\R^{p\times q_M}$ is a
neural network and $s$ is an auxiliary integration
variable. We approximate $\tilde H_i(1)$ using
a fixed number of Runge--Kutta steps to obtain
$H_{i+1}^\theta$.

The same encoder is shared across all intervals of the compound BSDE, and its hidden state is carried forward across the interfaces. At each learning time $u_i$, the hidden state is combined with the current observation to form $\xi_i=(H_i^\theta,X_{u_i})$. The interval-specific output maps in \eqref{eq:heads} then produce the starting values $v_j$ and the step integrands $\hZ_{u_i}$.

The order of the output evaluation and the hidden
state update is essential for adaptedness.
Since $\ell_i$ depends on the path over
$[u_i,u_{i+1}]$, it becomes available only at
$u_{i+1}$. Consequently, $\hZ_{u_i}$ must be evaluated from $H_i^\theta$ before applying \eqref{eq:hidden-update}, ensuring $\E[\hZ_{u_i}^{\top}\Delta W_i\mid\cF_{u_i}]=0$ whenever $\hZ_{u_i}$ is square-integrable.

\begin{lemma}[Non-anticipation]\label[lemma]{lem:nonanticipation}
Suppose the fine-grid states are adapted with deterministic initial state, $M\ge1$, and the encoder and heads are Borel maps with a fixed finite number of explicit Runge--Kutta steps. Fix $\theta$ and the normalization constants. For evaluation on independent paths, condition on the training and pilot data.
\begin{enumerate}[label=(\roman*)]
\item $H_i^\theta$ is $\cG^{M}_{u_i}$-measurable and $\cG^{M}_{u_i}\subseteq\cG^{\pi}_{u_i}\subseteq\cF_{u_i}$;
\item $\hZ_{u_i}$ is $\cG^{M}_{u_i}$-measurable and $v_j=\hY_{j,T_{j-1}}$ is $\cG^{M}_{T_{j-1}}$-measurable ($j\ge2$);
\item if $\E\abs{\hY_{j,T_{j-1}}}^2+h\sum_{u_i\in[T_{j-1},T_j)}\E\abs{\hZ_{u_i}}^2<\infty$, then $t\mapsto\hY_{j,t}$ is a square-integrable martingale on $[T_{j-1},T_j]$.
\end{enumerate}
\end{lemma}

\begin{proof}
For $k<i$, $\ell_k$ is a Borel function of observations through $u_i$, so $\cG^M_{u_i}\subseteq\cG^\pi_{u_i}\subseteq\cF_{u_i}$. Starting from deterministic $H_0^\theta$, induction in \eqref{eq:hidden-update} and recovery of the level-one increments imply
\begin{align*}
 \sigma(H_{i+1}^\theta)&\subseteq\sigma(H_i^\theta,\ell_i)\subseteq\cG^M_{u_{i+1}},\\
 X_{u_i}&=X_0+\sum_{k<i}\ell_k^{(1)},\qquad
 \sigma(\xi_i)\subseteq\cG^M_{u_i}.
\end{align*}
This proves (i), and the Borel heads in \eqref{eq:heads} preserve measurability as required in (ii).

By (ii), the step integrand is predictable and satisfies
\[
 \E\int_{T_{j-1}}^{T_j}\abs{\hZ_t}^2\dd t
 = h\sum_{T_{j-1}\le u_i<T_j}\E\abs{\hZ_{u_i}}^2<\infty .
\]
Its stochastic integral is a square-integrable martingale. Since $v_j\in L^2(\cF_{T_{j-1}})$, the same holds for $\hY_{j,t}=v_j+\int_{T_{j-1}}^t\hZ_s^\top\dd W_s$.
\end{proof}

Note that \cref{lem:nonanticipation} gives only the chain of inclusions
\[
 \sigma(H_i^\theta,X_{u_i})
 \subseteq\cG^M_{u_i}
 \subseteq\cG^\pi_{u_i}
 \subseteq\cF_{u_i}:
\]
even when $\etr(M)=0$, a finite-dimensional hidden state, limited head capacity, or incomplete optimization can lose information. These finite-capacity effects are captured by the excess residual loss below.

\subsection{Overall error estimate}
Even with unrestricted approximation capacity, two structural constraints limit how small $\cL(\theta)$ can be on a fixed learning grid and truncation level $M$: the integrand is piecewise constant on the learning grid, and all outputs must be $\cG^M$-measurable. Isolating these structural constraints defines the optimal residual loss
\begin{equation}\label{eq:optimal-loss}
 \Lstar:=\inf_{v,\hZ}\cL(v,\hZ),
\end{equation}
over $v_1=y_0\in\R$, $v_j\in L^2(\cG^M_{T_{j-1}})$ ($2\le j\le K$), and $\hZ_{u_i}\in L^2(\cG^M_{u_i};\R^d)$ ($0\le i<N$), where $\cL(v,\hZ)$ is the unweighted loss \eqref{eq:abstractloss} with increments from \eqref{eq:scheme}. By \cref{lem:nonanticipation}, any square-integrable network output is admissible, so its residual loss decomposes as
\begin{equation}\label{eq:loss-decomposition}
 \cL(\theta)
 =\underbrace{\Lstar}_{\text{Optimal residual loss}}
 +\underbrace{\enet(\theta)}_{\text{Excess residual loss}},\qquad \enet(\theta)\ge0,
\end{equation}
separating grid and information limits from finite-dimensional encoding, parameterization, and optimization error.

\begin{theorem}[Optimal residual loss and overall error estimate]
\label{thm:attainable}
Suppose that \cref{ass:sde,ass:link} hold and that
the state process is simulated on the nested grids
of \cref{sec:grids} using either exact geometric
Brownian sampling or the Euler scheme driven by the same Brownian increments as in \cref{thm:discretisation}(b).

\begin{enumerate}[label=(\alph*)]

\item \emph{Bounds on the optimal residual loss.}
For any truncation level $M\ge1$,
\begin{equation}\label{eq:optimal-loss-bounds}
 \frac1K\varepsilon^\pi(Z^{\mathrm f})
 \le\Lstar
 \le2\varepsilon^\pi(Z^{\mathrm f})+4\etr(M).
\end{equation}
If $\etr(M)=0$, the upper bound improves to
\[
 \Lstar\le\varepsilon^\pi(Z^{\mathrm f}).
\]
In addition, the best step approximation error for the monitored integrand satisfies
\[
 \varepsilon^\pi(Z^{\mathrm f})
 \le CK\left(h+\hf\log(2T/\hf)\right).
\]

\item \emph{Overall approximation error.}
For every neural approximation satisfying the
integrability conditions of \cref{lem:nonanticipation},
the error relative to the original compound BSDE
satisfies
\begin{equation}\label{eq:overall-error}
\begin{aligned}
&\max_j\sup_t
 \E\abs{Y_{j,t}-\hY_{j,t}}^2
 +\sum_{j=1}^K\E\int_{T_{j-1}}^{T_j}
 \abs{Z_{j,t}-\hZ_t}^2\dd t\\
&\quad\le CK\left[
 Kh+K\hf\log(2T/\hf)
 +\etr(M)+\enet(\theta)
 \right].
\end{aligned}
\end{equation}

\end{enumerate}
\end{theorem}

\begin{proof}

(a) To bound $\Lstar$ from above, set $y_0=V_0^{\mathrm f}$ and project the monitored starting values and optimal step integrands onto the available information,
\[
 v_j=\E[Y^{\mathrm f}_{j,T_{j-1}}\mid\cG^M_{T_{j-1}}]\quad (j\ge2),\qquad
 \hZ_{u_i}=\E[\bZ^{\mathrm f}_{u_i}\mid\cG^M_{u_i}].
\]
By conditional centering of the stochastic integrals, It\^o's isometry and \eqref{eq:proj-best},
\begin{align*}
 \sum_j\E|Y^{\mathrm f}_{j,T_j}-\hY_{j,T_j}|^2
 &=\sum_{j=2}^K\E|Y^{\mathrm f}_{j,T_{j-1}}-v_j|^2
 +\E\int_0^T|Z^{\mathrm f}_t-\hZ_t|^2\dd t\\
 &=\sum_{j=2}^K\E|Y^{\mathrm f}_{j,T_{j-1}}-v_j|^2
 +\varepsilon^\pi(Z^{\mathrm f})+h\sum_i\E|\bZ^{\mathrm f}_{u_i}-\hZ_{u_i}|^2\\
 &=\varepsilon^\pi(Z^{\mathrm f})+\etr(M).
\end{align*}
At the terminal time $T$, $e_K=\hY_{K,T}-Y^{\mathrm f}_{K,T}$. For $j<K$,
\[
 e_j=\hY_{j,T_j}-Y^{\mathrm f}_{j,T_j}
 +g^{\mathrm f}_j(Y^{\mathrm f}_{j+1,T_j})-g^{\mathrm f}_j(v_{j+1}).
\]
By the triangle inequality in $L^2(\Omega;\R^K)$ and nonexpansiveness,
\begin{align*}
 \sqrt{\Lstar}
 &\le\sqrt{\cL(v,\hZ)}
 \le\sqrt{\varepsilon^\pi(Z^{\mathrm f})+\etr(M)}
 +\left(\sum_{j=2}^K\E|Y^{\mathrm f}_{j,T_{j-1}}-v_j|^2\right)^{1/2}\\
 &\le\sqrt{\varepsilon^\pi(Z^{\mathrm f})+\etr(M)}+\sqrt{\etr(M)} .
\end{align*}
Squaring proves both upper bounds. For any admissible outputs, \eqref{eq:proj-best} and \cref{thm:aposteriori} imply
\[
 \varepsilon^\pi(Z^{\mathrm f})\le\E\int_0^T|Z^{\mathrm f}_t-\hZ_t|^2\dd t\le K\cL(v,\hZ).
\]
Taking the infimum proves the lower bound. Using $\bZ$ as a candidate for $Z^{\mathrm f}$ and applying \cref{thm:discretisation},
\begin{align*}
 \varepsilon^\pi(Z^{\mathrm f})
 &\le\E\int_0^T|Z^{\mathrm f}_t-\bZ_t|^2\dd t\\
 &\le 2\E\int_0^T|Z^{\mathrm f}_t-Z_t|^2\dd t+2\varepsilon^\pi(Z)\\
 &\le 2KL_g^2\emon+2\varepsilon^\pi(Z)
 \le CK(h+\hf\log(2T/\hf)).
\end{align*}

(b) By \cref{cor:continuous}, \eqref{eq:loss-decomposition} and part (a), the error in \eqref{eq:overall-error} is at most
\begin{align*}
 &4K(\Lstar+\enet(\theta))+2(K+1)L_g^2\emon\\
 &\quad\le 8K\varepsilon^\pi(Z^{\mathrm f})+16K\etr(M)+4K\enet(\theta)+2(K+1)L_g^2\emon\\
 &\quad\le CK\bigl[Kh+K\hf\log(2T/\hf)+\etr(M)+\enet(\theta)\bigr].\qedhere
\end{align*}
\end{proof}

When $\etr(M)=0$, part~(a) shows that, for fixed
$K$, the optimal residual loss is of the same
order as the best step approximation error of
the monitored integrand. By \cref{lem:information}(iv),
this applies at level $M=2$ for arithmetic-average
rewards.

For a fixed problem and fixed $K$, part~(b) implies mean-square
convergence as $h,\hf\to0$, provided that
$\etr(M)$ and $\enet(\theta)$ also tend to zero.

\begin{remark}[Residual loss and value consistency]
If $\varepsilon^\pi(Z^{\mathrm f})>0$, then
\eqref{eq:optimal-loss-bounds} implies that every
admissible approximation has strictly positive
residual loss. Nevertheless, the conditional
residuals may vanish simultaneously, in which
case $v_j=v_j^*$ for every $j$.
When $\etr(M)=0$ as well, $y_0=V_0^{\mathrm f}$. For example, take $K=N=T=1$, $S=W$ scalar, exact nodes and $\Phi_1=|W_1|$. Then $\etr(M)=0$. With $y_0=\E|W_1|$, symmetry implies for every $z\in\R$,
\[
 e_1=y_0+zW_1-|W_1|,\qquad
 \ce_1=0,\qquad \E e_1^2=1-2/\pi+z^2\ge1-2/\pi>0 .
\]
\end{remark}

\section{Numerical experiments}\label{sec:experiments}

We test the interface bias analysis of \cref{thm:stationary,thm:propagation} across identity and maximum interfaces, verify the discretization and truncation scaling of \cref{thm:attainable}, and evaluate the shared log-signature encoder together with single-pass primal--dual bounds in higher dimensions and under simulated rough volatility.

\subsection{Experimental setup and error metrics}\label{sec:exp-setup}

\paragraph{Test problems and simulation.}
\Cref{tab:problems} collects the test contracts. Splitting a European call across $K$ intervals introduces $K-1$ linear identity interfaces, providing a direct control against the nonlinear maximum interfaces of Bermudan and Amerasian puts. On the Amerasian put, the running arithmetic average supplies an explicit path statistic against which to benchmark learned encoders, while the single-interval geometric Asian call ($K=1$, locally Lipschitz on strictly positive paths) isolates learning-grid and monitoring-grid effects without interface coupling; basket and maximum payoffs test scaling in the state dimension $d$. Except in \cref{sec:exp-rough}, we simulate geometric Brownian motions with $S_0=100$, $r=5\pct$, and $\sigma=20\pct$ on default grids of $N=24$ learning steps and $N_{\mathrm f}=1008$ monitoring steps, using log-signature level $M=3$ ($M=2$ for $d\ge5$) and $2000$ Adam updates with batches of $512$ paths. Main comparisons average three training seeds, whereas the optimization-budget, grid, and monitoring-frequency scans use one seed; full architectural and optimization details appear in \cref{app:implementation}.

\begin{table}[htbp]
\centering\footnotesize
\caption{Test problems with $K$ BSDE intervals. For $K>1$, the European call uses identity interfaces and all stopping problems use maximum interfaces.}
\label{tab:problems}
\setlength{\tabcolsep}{4pt}
\begin{tabular}{@{}l l c c c l@{}}
\toprule
Problem & Reward (undiscounted) & $d$ & $K$ & $T$ & Reference\\
\midrule
European call & $(S_T-100)^+$ & 1 & 1--12 & 1 & closed form\\
Geometric Asian call & $\left(\exp(\tfrac1T\!\int_0^T\log S_t\dd t)-100\right)^+$ & 1 & 1 & 1 & closed form\\
Bermudan put & $(\kappa-S_{T_k})^+$, \ $\kappa\in\{90,100,110\}$ & 1 & 4--24 & 1 & binomial tree\\
Amerasian put & $\left(100-\tfrac1{T_k}\!\int_0^{T_k}S_t\dd t\right)^+$ & 1 & 4--12 & 1 & average tree\\
Bermudan basket put & $(100-\tfrac1d\sum_iS^i_{T_k})^+$, \ $\rho=0.3$ & 1--10 & 4 & 1 & --\\
Geometric basket call & $\left((\prod_iS^i_T)^{1/d}-100\right)^+$ & 1--10 & 1 & 1 & closed form\\
Bermudan max-call & $(\max_iS^i_{T_k}-100)^+$, \ $q=10\pct$, $\rho=0$ & 2, 5 & 9 & 3 & \cite{andersen2004}\\
Rough Bergomi put & $(\kappa-S_{T_k})^+$, \ $\kappa\in\{90,100,110\}$ & 1 & 4, 12 & 1 & --\\
\bottomrule
\end{tabular}
\end{table}

\paragraph{Training rules.}
Our default model is a neural rough differential equation driven by segment log-signatures (LogSig--NRDE), with a shared encoder across intervals and detached continuation targets as in \eqref{eq:sg-residual}. We compare it against joint differentiation through the targets, an exponential moving average (EMA) target rule using smoothed parameters, and backward layerwise training with later intervals frozen, allocated either $2000$ updates in total (split evenly across intervals) or $2000$ updates per interval (full budget); see \cref{fig:interface} for the corresponding gradient paths.

\paragraph{Error metrics.}
Because \cref{thm:propagation} ties initial-value bias to conditional residuals whereas \cref{thm:aposteriori} controls the joint value--integrand error by the full loss, we report initial-value accuracy, test residuals, and integrand error separately. For a reference value $V_0^{\rm ref}$, we track both the signed relative error $B_0=(y_0-V_0^{\rm ref})/V_0^{\rm ref}$ and its magnitude $E_0=|B_0|$. Writing $\Phi_j^{\rm raw}$ and $\hZ_{u_i}^{\rm raw}$ for the undiscounted monitored reward and network integrand (so $\Phi_j^{\mathrm f}=e^{-rT_j}\Phi_j^{\rm raw}$) and $e_{j,b}^{\rm raw}$ for the undiscounted Euler endpoint residual on path $b$, we evaluate the test residual sum
\[
 J(\mathcal B)=\frac1{|\mathcal B|}\sum_{b\in\mathcal B}
 \sum_{j=1}^K|e_{j,b}^{\rm raw}|^2,\qquad J=J(\mathcal B_{\rm test}),
\]
using current parameters on independent test paths even for the EMA model. With equal weights and current targets, the training batch objective is $J(\mathcal B_{\rm train})/K$; \cref{app:coordinates} relates these raw residuals to the discounted population loss $\cL(\theta)$. Whenever a reference integrand $Z^{\rm ref}$ is available, we also evaluate the discrete relative squared integrand error in undiscounted coordinates,
\[
 R_Z=\frac{\sum_i h\,\E_{\rm test}\left[\iota_i|\hZ^{\rm raw}_{u_i}-Z^{\rm ref}_{u_i}|^2\right]}
 {\sum_i h\,\E_{\rm test}\left[\iota_i|Z^{\rm ref}_{u_i}|^2\right]} ,
\]
with $\iota_i=\1_{\{u_i<\tau_{\rm ref}\}}$ for stopping problems and $\iota_i=1$ for a single terminal payoff, supplemented by paired squared hedging errors on common test paths (\cref{app:implementation}).

\subsection{Interface bias and stop-gradient}\label{sec:exp-interface}

With the architecture, forward recursion, and training budget fixed, joint and stop-gradient training differ only in whether gradients propagate through the continuation target. On the four-date Bermudan put with $\kappa=100$, detaching the target reduces $E_0$ from $3.53\pct$ to $0.084\pct$ and cuts $R_Z$ by a factor of $3.2$ at virtually identical runtime, while raising the test residual sum $J$ from $1.560$ to $1.702$ (\cref{tab:interface}). The two rules therefore rank in opposite orders by residual loss and initial-value accuracy, directly mirroring the tradeoff discussed in \cref{sec:intro}. Among the alternatives, EMA attains the lowest $R_Z$ and Amerasian error ($0.14\pct$) but leaves Bermudan errors at $0.72\pct\text{--}1.91\pct$, whereas budget-matched layerwise training keeps Bermudan errors below $0.18\pct$ at the cost of a substantially larger integrand error ($R_Z=2.33\times10^{-3}$), which matches stop-gradient accuracy only when given the full fourfold budget ($759$\,s versus $412$\,s).

\begin{table}[htbp]
\centering\footnotesize
\caption{Training rules with $K=4$ and $N=24$ (three-seed means). The first three errors concern Bermudan puts. The last three columns refer to the Bermudan put with $\kappa=100$. Bold entries mark the smallest error or residual in each column.}
\label{tab:interface}
\setlength{\tabcolsep}{4pt}
\begin{tabular}{@{}l cccc c c c@{}}
\toprule
& \multicolumn{4}{c}{Absolute relative error $E_0$ [\%]} & $J$ & $R_Z$ & Time\\
\cmidrule(lr){2-5}
Rule & $\kappa=90$ & $\kappa=100$ & $\kappa=110$ & Amerasian & & [$\times10^{-3}$] & [s]\\
\midrule
Joint & 5.99 & 3.533 & 1.36 & 5.65 & \textbf{1.560} & 1.36 & 405\\
Stop-gradient & \textbf{0.15} & \textbf{0.084} & 0.07 & 0.31 & 1.702 & 0.42 & 412\\
EMA target & 0.72 & 1.338 & 1.91 & \textbf{0.14} & 1.698 & \textbf{0.28} & 507\\
Layerwise & 0.17 & 0.154 & \textbf{0.03} & 0.89 & 1.850 & 2.33 & 188\\
Layerwise (full) & 0.20 & 0.185 & 0.05 & 0.35 & 1.718 & 0.56 & 759\\
\bottomrule
\end{tabular}
\end{table}

Inspecting the signed interval residuals confirms that the joint error originates from interior-interface coupling rather than a global shift. At stop-gradient value-stationarity, $\ce_j=0$ implies $\E e_j=0$, and the deterministic factor $\beta_{i(j)}$ in \cref{app:coordinates} preserves this zero-mean condition in raw coordinates. Averaged over three seeds on the $\kappa=100$ Bermudan put, the test-path means of $e_j^{\rm raw}$ are
\[
\begin{array}{lrrrr}
 & j=1 & j=2 & j=3 & j=4\\
\hline
\text{Joint} & 0.0040 & 0.0370 & 0.0730 & 0.1099\\
\text{Stop-gradient} & 0.0023 & -0.0047 & 0.0009 & 0.0002
\end{array}
\]
Stop-gradient keeps all four means within $0.005$ of zero, whereas joint training builds up a monotone drift across intervals, reaching $0.1099$ on the final interval even though its terminal reward is fixed---the exact signature of the coupling term in \eqref{eq:interfacebias} pulling $v_4$ to reduce $e_3$.

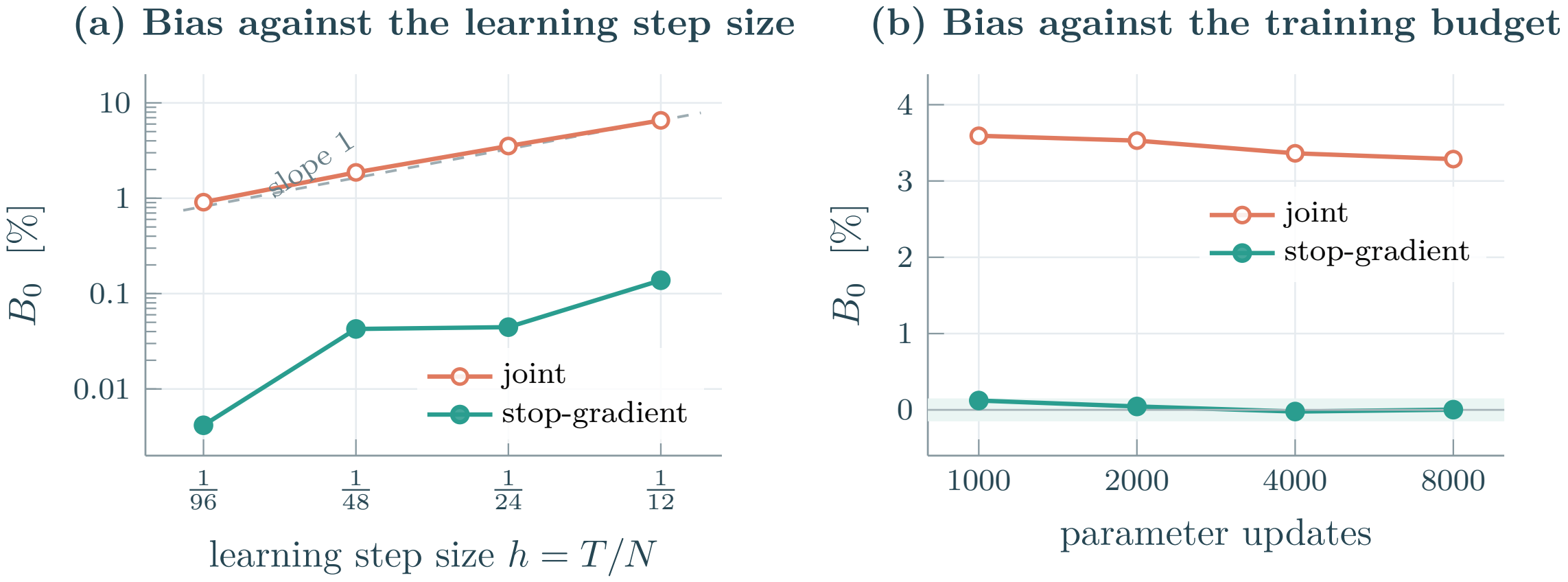
\begin{figure}[!htbp]
\centering
\resizebox{\textwidth}{!}{
\begin{tikzpicture}
\begin{groupplot}[group style={group size=2 by 1, horizontal sep=1.9cm},
                  paper, width=6.9cm, height=5.1cm]
\nextgroupplot[
  title={(a) Bias against the learning step size},
  xmode=log, ymode=log, log basis x=2,
  xlabel={learning step size $h=T/N$}, ylabel={$B_0$ \ [\%]},
  xmin=0.008, xmax=0.11, ymin=0.002, ymax=20,
  xtick={0.0104167,0.0208333,0.0416667,0.0833333},
  xticklabels={$\tfrac1{96}$,$\tfrac1{48}$,$\tfrac1{24}$,$\tfrac1{12}$},
  ytick={0.01,0.1,1,10}, yticklabels={$0.01$,$0.1$,$1$,$10$},
  legend pos=south east]
\addplot[sGuide, domain=0.0095:0.1] {78.69*x};
\addplot[sJoint] table[x=h, y=joint_bias] {data/a2_nscan.dat};
\addplot[sStop]  table[x=h, y=stopgrad_bias] {data/a2_nscan.dat};
\node[font=\scriptsize, text=cInk!70, rotate=33] at (axis cs:0.017,2.2) {slope $1$};
\legend{,joint, stop-gradient}

\nextgroupplot[
  title={(b) Bias against the training budget},
  xmode=log, log basis x=2,
  xlabel={parameter updates}, ylabel={$B_0$ \ [\%]},
  xmin=800, xmax=10000, ymin=-0.6, ymax=4.4,
  xtick={1000,2000,4000,8000}, xticklabels={$1000$,$2000$,$4000$,$8000$},
  ytick={0,1,2,3,4},
  legend style={at={(0.97,0.58)}, anchor=east}]
\addplot[draw=none, fill=cBand, forget plot] coordinates {(800,-0.15) (10000,-0.15) (10000,0.15) (800,0.15)} \closedcycle;
\addplot[sJoint] table[x=steps, y=joint_bias] {data/a2_steps.dat};
\addplot[sStop]  table[x=steps, y=stopgrad_bias] {data/a2_steps.dat};
\draw[cInk!40, line width=0.5pt] (axis cs:800,0) -- (axis cs:10000,0);
\legend{joint, stop-gradient}
\end{groupplot}
\end{tikzpicture}}
\caption{Initial-value bias of joint and stop-gradient training, Bermudan put ($\kappa=100$, $K=4$). (a) Against the learning step size. The dashed line has slope one. (b) Against the number of updates at $N=24$. The band marks $\pm0.15\pct$.}
\label{fig:bias}
\end{figure}

Consistent with a stationary interface bias driven by the irreducible step residual rather than under-optimization, the joint error responds sharply to grid refinement but barely moves under longer training (\cref{fig:bias}). At $N=24$, quadrupling the optimization budget from $2000$ to $8000$ updates nudges the joint bias only from $3.53\pct$ to $3.29\pct$, while stop-gradient stays within $\pm0.15\pct$ throughout. By contrast, doubling $N$ successively from $12$ to $96$ at a fixed budget drops the joint residual sum from $2.821$ to $0.456$ and roughly halves the joint bias at each step ($6.56\pct$, $3.53\pct$, $1.87\pct$, and $0.91\pct$), tracking the reduction in step-discretization residuals.

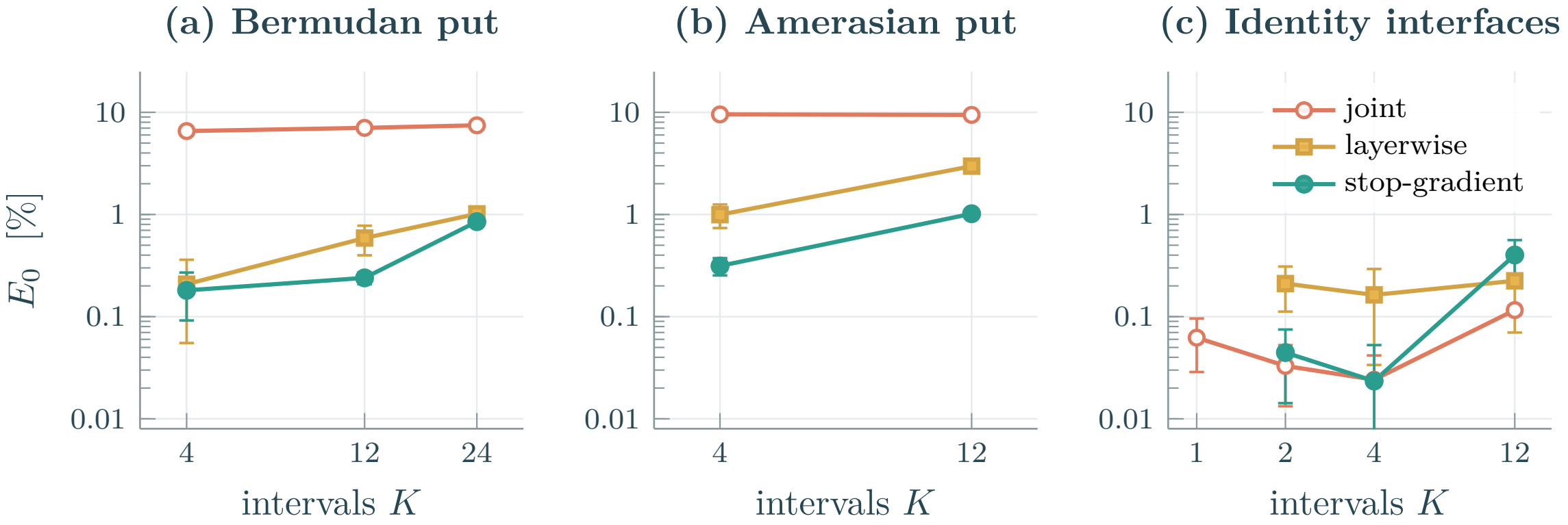
\begin{figure}[!htbp]
\centering
\resizebox{\textwidth}{!}{
\begin{tikzpicture}
\begin{groupplot}[group style={group size=3 by 1, horizontal sep=1.25cm},
                  paper, width=5.25cm, height=5.0cm,
                  xmode=log, ymode=log, ymin=0.008, ymax=25,
                  ytick={0.01,0.1,1,10}, yticklabels={$0.01$,$0.1$,$1$,$10$},
                  xlabel={intervals $K$}]
\nextgroupplot[title={(a) Bermudan put}, ylabel={$E_0$ \ [\%]},
               xmin=3, xmax=32, xtick={4,12,24}, xticklabels={$4$,$12$,$24$}]
\addplot[sJoint] plot[error bars/.cd, y dir=both, y explicit] table[x=K, y=joint, y error plus=joint_sd, y error minus=joint_lo] {data/cv_kscan_berm.dat};
\addplot[sLayer] plot[error bars/.cd, y dir=both, y explicit] table[x=K, y=layerwise, y error plus=layerwise_sd, y error minus=layerwise_lo] {data/cv_kscan_berm.dat};
\addplot[sStop]  plot[error bars/.cd, y dir=both, y explicit] table[x=K, y=stopgrad, y error plus=stopgrad_sd, y error minus=stopgrad_lo] {data/cv_kscan_berm.dat};

\nextgroupplot[title={(b) Amerasian put},
               xmin=3, xmax=16, xtick={4,12}, xticklabels={$4$,$12$}]
\addplot[sJoint] plot[error bars/.cd, y dir=both, y explicit] table[x=K, y=joint, y error plus=joint_sd, y error minus=joint_lo] {data/cv_kscan_amer.dat};
\addplot[sLayer] plot[error bars/.cd, y dir=both, y explicit] table[x=K, y=layerwise, y error plus=layerwise_sd, y error minus=layerwise_lo] {data/cv_kscan_amer.dat};
\addplot[sStop]  plot[error bars/.cd, y dir=both, y explicit] table[x=K, y=stopgrad, y error plus=stopgrad_sd, y error minus=stopgrad_lo] {data/cv_kscan_amer.dat};

\nextgroupplot[title={(c) Identity interfaces},
               xmin=0.8, xmax=16, xtick={1,2,4,12}, xticklabels={$1$,$2$,$4$,$12$},
               legend style={at={(0.97,0.97)}, anchor=north east}]
\addplot[sJoint] plot[error bars/.cd, y dir=both, y explicit] table[x=K, y=joint, y error plus=joint_sd, y error minus=joint_lo] {data/cv_identity.dat};
\addplot[sLayer] plot[error bars/.cd, y dir=both, y explicit] table[x=K, y=layerwise, y error plus=layerwise_sd, y error minus=layerwise_lo] {data/cv_identity.dat};
\addplot[sStop]  plot[error bars/.cd, y dir=both, y explicit] table[x=K, y=stopgrad, y error plus=stopgrad_sd, y error minus=stopgrad_lo] {data/cv_identity.dat};
\legend{joint, layerwise, stop-gradient}
\end{groupplot}
\end{tikzpicture}}
\caption{Relative initial-value error against the number of intervals, three learning steps per interval in (a,b) and $N=24$ in (c). Whiskers mark one standard deviation across three seeds.}
\label{fig:kscan}
\end{figure}

Comparing linear and nonlinear interfaces sharpens the mechanism (\cref{fig:kscan}). On the split European call ($g_j(y)=y$ for $j<K$), joint value-stationarity in \eqref{eq:interfacebias} forces
\[
 \omega_j\E e_j=\omega_{j-1}\E e_{j-1}=\cdots=\omega_1\E e_1=0,
 \qquad y_0-\E\Phi_K=\sum_{j=1}^K\E e_j=0 ,
\]
so mean bias cancels identically; accordingly, at $N=24$ both rules achieve $E_0\approx0.024\pct$ for $K=4$, and at $K=12$ errors remain small ($0.116\pct$ joint versus $0.401\pct$ stop-gradient, \cref{fig:kscan}c). On stopping problems, however, $g'_{j-1}(v_j)=\1_{\{v_j>\Phi_{j-1}\}}$ restricts the moment in \eqref{eq:interfacebias} to predicted continuation paths and breaks cancellation. With three learning steps per interval across $K=4\text{--}24$, joint errors remain elevated at $6.55\pct\text{--}9.54\pct$, whereas stop-gradient holds errors to $0.18\pct\text{--}0.85\pct$ on Bermudan puts and $0.31\pct\text{--}1.02\pct$ on Amerasian puts (\cref{fig:kscan}a,b).

\subsection{Residual loss and time discretization}\label{sec:exp-budget}

\begin{figure}[!htbp]
\centering
\resizebox{\textwidth}{!}{
\begin{tikzpicture}
\begin{groupplot}[group style={group size=2 by 2, horizontal sep=1.6cm, vertical sep=2.25cm},
                  paper, width=6.6cm, height=4.6cm]
\nextgroupplot[title={(a) Test residual sum}, xmode=log, ymode=log, log basis x=2,
  xlabel={$h$}, ylabel={$J$},
  xmin=0.008, xmax=0.11, ymin=0.2, ymax=4,
  xtick={0.0104167,0.0208333,0.0416667,0.0833333},
  xticklabels={$\tfrac1{96}$,$\tfrac1{48}$,$\tfrac1{24}$,$\tfrac1{12}$},
  ytick={0.25,0.5,1,2}, yticklabels={$0.25$,$0.5$,$1$,$2$}]
\addplot[sGuide, domain=0.0095:0.1] {31.09*x};
\addplot[sStop] table[x=h, y=J] {data/cv_asian_N.dat};
\node[font=\scriptsize, text=cInk!70, rotate=36] at (axis cs:0.0165,0.72) {slope $1$};

\nextgroupplot[title={(b) Integrand error}, xmode=log, ymode=log, log basis x=2,
  xlabel={$h$}, ylabel={$R_Z$},
  xmin=0.008, xmax=0.11, ymin=1e-4, ymax=1e-2,
  xtick={0.0104167,0.0208333,0.0416667,0.0833333},
  xticklabels={$\tfrac1{96}$,$\tfrac1{48}$,$\tfrac1{24}$,$\tfrac1{12}$}]
\addplot[sStop] table[x=h, y=z] {data/cv_asian_N.dat};

\nextgroupplot[title={(c) Scaled residual sum}, xmode=log,
  xlabel={intervals $K$}, ylabel={$K\,J$},
  xmin=3, xmax=32, ymin=0, ymax=24, xtick={4,12,24}, xticklabels={$4$,$12$,$24$},
  legend pos=south east]
\addplot[sJoint] table[x=K, y expr=\thisrow{K}*\thisrow{joint_J}] {data/cv_kscan_berm.dat};
\addplot[sStop]  table[x=K, y expr=\thisrow{K}*\thisrow{stopgrad_J}] {data/cv_kscan_berm.dat};
\legend{joint, stop-gradient}

\nextgroupplot[title={(d) Truncation and monitoring},
  xlabel={truncation level $M$}, ylabel={$J$},
  xmin=0.6, xmax=4.4, ymin=1.0, ymax=1.6, xtick={1,2,3,4},
  xticklabels={$1$,$2$,$3$,$4$},
  ytick={1.0,1.2,1.4,1.6}, legend pos=north east,
  extra x ticks={1,2,3,4},
  extra x tick labels={$240$,$504$,$1008$,$2016$},
  extra x tick style={xticklabel pos=upper, tick label style={font=\scriptsize, text=cEma!90!black}},
  title style={yshift=12pt}]
\addplot[sStop] table[x=M, y=J] {data/cv_asian_M.dat};
\addplot[color=cEma, mark=diamond*, mark size=2.6pt] table[x expr=\coordindex+1, y=J] {data/cv_asian_Nf.dat};
\legend{vary $M$ ($N_{\mathrm f}=1008$), vary $N_{\mathrm f}$ ($M=3$)}
\end{groupplot}
\end{tikzpicture}}
\caption{Test residual sum $J$ and relative squared integrand error $R_Z$. (a), (b) Geometric Asian call against the learning step size. The dashed line has slope one. (c) Bermudan put, three learning steps per interval. (d) Geometric Asian call against the truncation level $M$ (bottom axis, $N_{\mathrm f}=1008$) and the number of fine steps $N_{\mathrm f}$ (top axis, $M=3$).}
\label{fig:floor}
\end{figure}
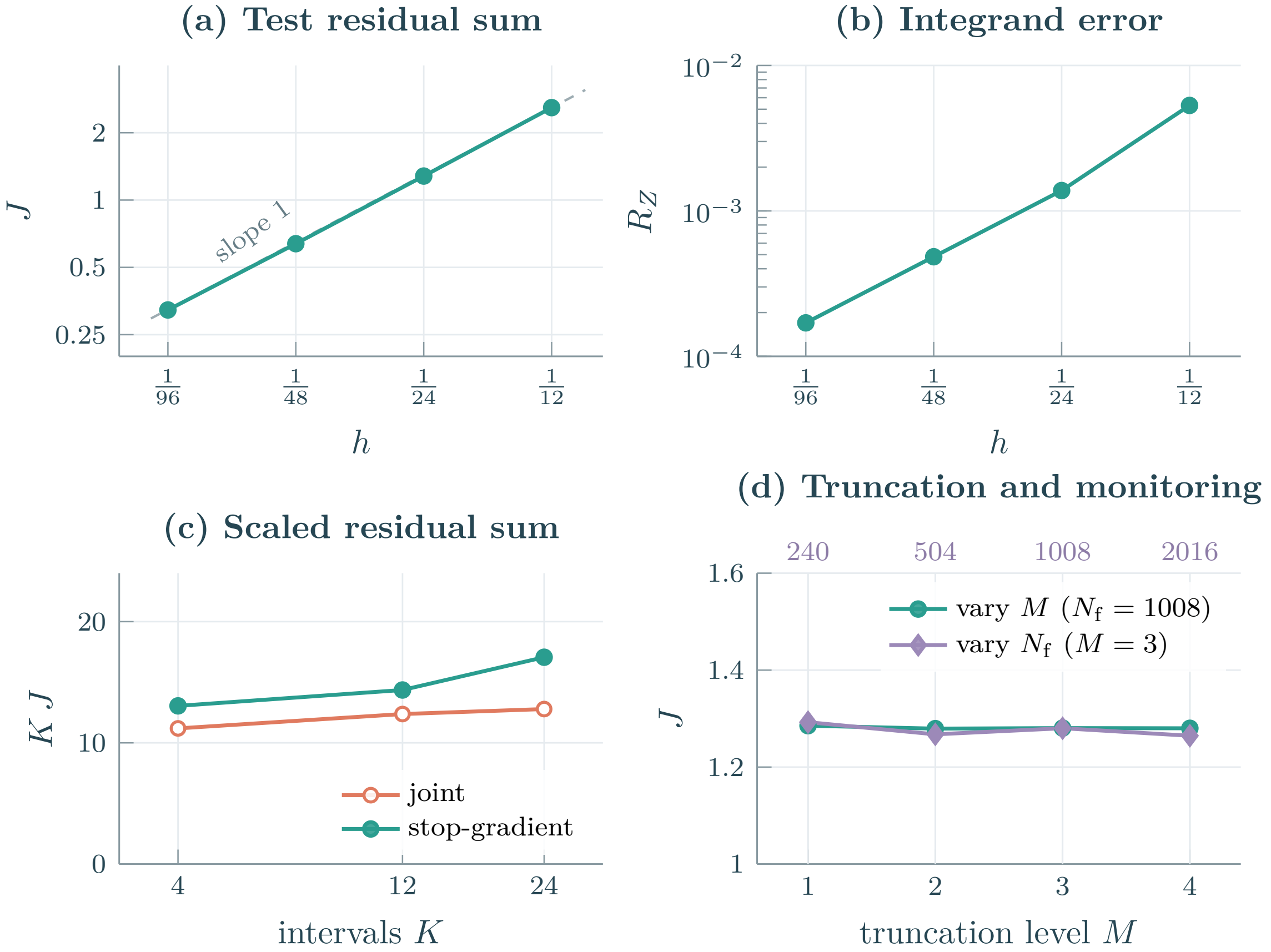

To test the scaling of $\Lstar$ in \cref{thm:attainable}, we vary the learning grid $N$, the monitoring grid $N_{\mathrm f}$, and the truncation order $M$ on the single-interval geometric Asian call, and vary $K$ on the Bermudan put (\cref{fig:floor}). On the geometric Asian call, refining $N$ from $12$ to $96$ lowers $J$ from $2.591$ to $0.322$ and $R_Z$ from $5.31\times10^{-3}$ to $1.70\times10^{-4}$ (\cref{fig:floor}a,b); across all four grids $NJ$ stays between $30.62$ and $31.09$, matching the $O(h)$ step-projection scaling of \cref{thm:attainable}(a). At fixed $N=24$, by contrast, $J$ stays near $1.28$ across both $M\in\{1,\dots,4\}$ (at $N_{\mathrm f}=1008$) and $N_{\mathrm f}\in\{240,\dots,2016\}$ (at $M=3$, \cref{fig:floor}d), showing that coarse-grid step projection dominates the empirical residual floor over the tested parameter ranges.

On the Bermudan put with three learning steps per interval ($N=3K$), the stop-gradient residual sums for $K=4,12,24$ are $3.262$, $1.197$, and $0.711$, respectively (\cref{fig:floor}c). The product $KJ$ rises only mildly---from $13.05$ to $14.36$ and $17.06$---indicating that $J$ decays nearly as $1/K$ as the per-interval step size shrinks proportionally to $1/K$, more benignly than the worst-case $K$-dependence in \cref{thm:attainable}.

\subsection{Path information and neural representation}\label{sec:exp-information}

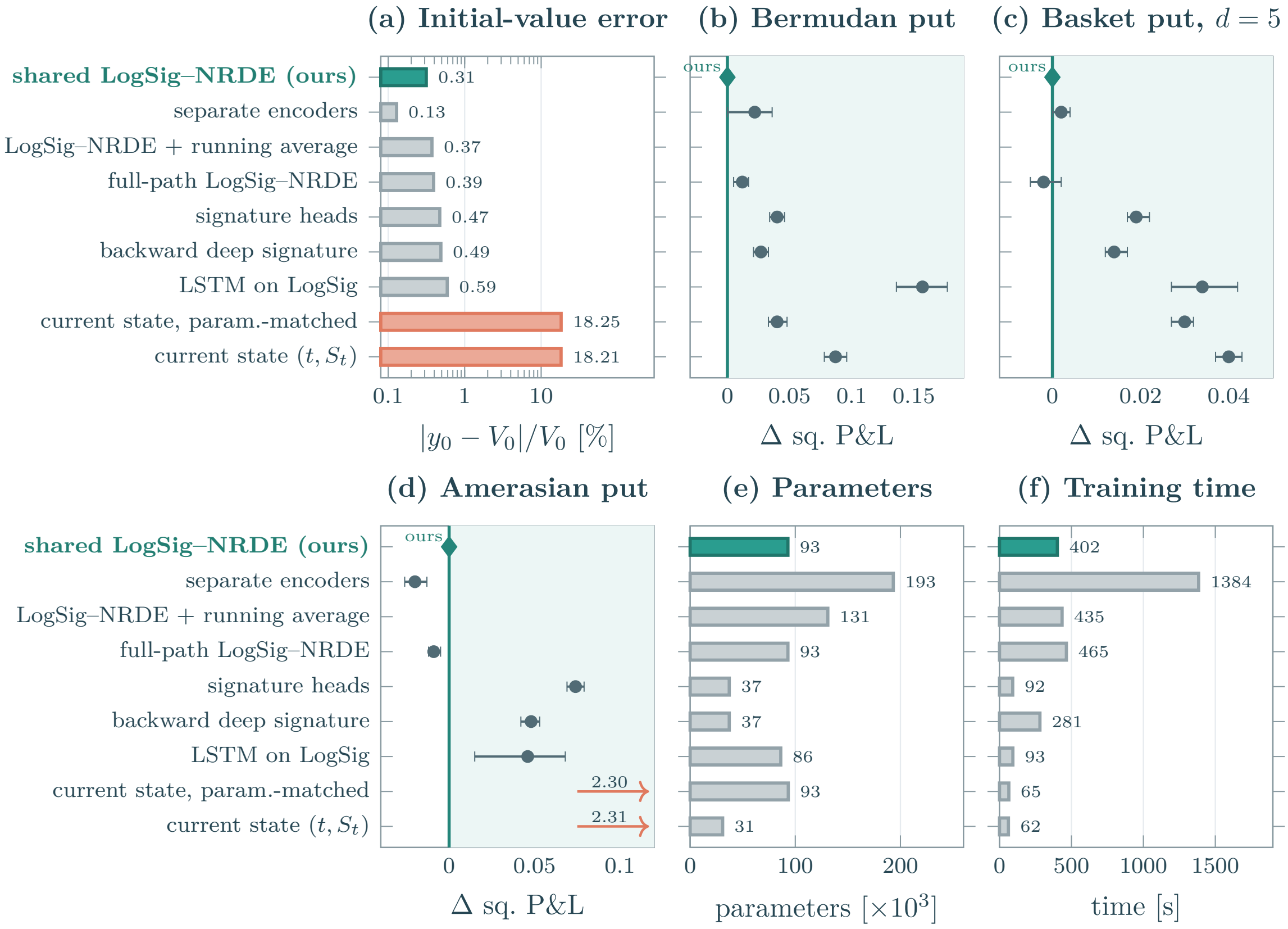
\begin{figure}[!htbp]
\centering
\resizebox{\textwidth}{!}{
\begin{tikzpicture}
\pgfplotsset{forest/.style={paper, ymin=-0.6, ymax=8.6, y dir=reverse, ytick={0,...,8},
    ymajorgrids=false, xmajorgrids=true, axis lines*=box,
    xticklabel style={/pgf/number format/fixed}, scaled x ticks=false, clip=false},
  ci/.style={only marks, mark=*, mark size=1.7pt, color=cInk!80, mark options={fill=cInk!80},
    error bars/x dir=both, error bars/x explicit,
    error bars/error bar style={line width=0.8pt, color=cInk!80},
    error bars/error mark options={rotate=90, mark size=1.8pt, color=cInk!80}},
}
\begin{groupplot}[group style={group size=3 by 2, horizontal sep=0.45cm, vertical sep=1.85cm,
    yticklabels at=edge left},
  forest, width=5.0cm, height=5.6cm, yticklabels={{\textbf{\textcolor{cStop!80!black}{shared LogSig--NRDE (ours)}}},{separate encoders},{LogSig--NRDE + running average},{full-path LogSig--NRDE},{signature heads},{backward deep signature},{LSTM on LogSig},{current state, param.-matched},{current state $(t,S_t)$}},
  yticklabel style={font=\scriptsize, text=cInk}]
\nextgroupplot[title={(a) Initial-value error}, xmode=log, xmin=0.08, xmax=300,
  xtick={0.1,1,10}, xticklabels={$0.1$,$1$,$10$}, xlabel={$|y_0-V_0|/V_0$ [\%]},
  xbar, bar width=6pt, bar shift=0pt, log origin=infty,
  nodes near coords, point meta=rawx, nodes near coords style={font=\tiny, text=cInk, anchor=west,
  xshift=0pt, /pgf/number format/.cd, fixed, precision=2}]
\addplot[fill=cStop, draw=cStop!75!black] coordinates {(0.3149,0)};
\addplot[fill=cInk!25, draw=cInk!50] coordinates {(0.1289,1) (0.3735,2) (0.3926,3) (0.4728,4) (0.4888,5) (0.5918,6)};
\addplot[fill=cJoint!65, draw=cJoint] coordinates {(18.252,7) (18.212,8)};
\nextgroupplot[title={(b) Bermudan put}, xmin=-0.03, xmax=0.19, xlabel={$\Delta$ sq.\ P\&L}]
\fill[cStop!9] (axis cs:0,\pgfkeysvalueof{/pgfplots/ymin}) rectangle (axis cs:\pgfkeysvalueof{/pgfplots/xmax},\pgfkeysvalueof{/pgfplots/ymax});
\draw[cStop!85!black, line width=1.1pt] (axis cs:0,\pgfkeysvalueof{/pgfplots/ymin}) -- (axis cs:0,\pgfkeysvalueof{/pgfplots/ymax});
\addplot[only marks, mark=diamond*, mark size=3pt, color=cStop!85!black] coordinates {(0,0)};
\addplot[ci] coordinates {(0.022,1) += (0.0140,0) -= (0.0220,0) (0.012,3) += (0.0050,0) -= (0.0070,0) (0.04,4) += (0.0060,0) -= (0.0060,0) (0.027,5) += (0.0060,0) -= (0.0060,0) (0.157,6) += (0.0200,0) -= (0.0210,0) (0.04,7) += (0.0080,0) -= (0.0070,0) (0.087,8) += (0.0090,0) -= (0.0090,0)};
\node[font=\tiny, text=cInk, anchor=north east, inner sep=2pt] at (axis cs:0,-0.55) {\textcolor{cStop!80!black}{ours}};
\nextgroupplot[title={(c) Basket put, $d=5$}, xmin=-0.012, xmax=0.05, xlabel={$\Delta$ sq.\ P\&L}]
\fill[cStop!9] (axis cs:0,\pgfkeysvalueof{/pgfplots/ymin}) rectangle (axis cs:\pgfkeysvalueof{/pgfplots/xmax},\pgfkeysvalueof{/pgfplots/ymax});
\draw[cStop!85!black, line width=1.1pt] (axis cs:0,\pgfkeysvalueof{/pgfplots/ymin}) -- (axis cs:0,\pgfkeysvalueof{/pgfplots/ymax});
\addplot[only marks, mark=diamond*, mark size=3pt, color=cStop!85!black] coordinates {(0,0)};
\addplot[ci] coordinates {(0.002,1) += (0.0020,0) -= (0.0020,0) (-0.002,3) += (0.0040,0) -= (0.0030,0) (0.019,4) += (0.0030,0) -= (0.0020,0) (0.014,5) += (0.0030,0) -= (0.0020,0) (0.034,6) += (0.0080,0) -= (0.0070,0) (0.03,7) += (0.0020,0) -= (0.0030,0) (0.04,8) += (0.0030,0) -= (0.0030,0)};
\node[font=\tiny, text=cInk, anchor=north east, inner sep=2pt] at (axis cs:0,-0.55) {\textcolor{cStop!80!black}{ours}};
\nextgroupplot[title={(d) Amerasian put}, xmin=-0.04, xmax=0.12, xlabel={$\Delta$ sq.\ P\&L}]
\fill[cStop!9] (axis cs:0,\pgfkeysvalueof{/pgfplots/ymin}) rectangle (axis cs:\pgfkeysvalueof{/pgfplots/xmax},\pgfkeysvalueof{/pgfplots/ymax});
\draw[cStop!85!black, line width=1.1pt] (axis cs:0,\pgfkeysvalueof{/pgfplots/ymin}) -- (axis cs:0,\pgfkeysvalueof{/pgfplots/ymax});
\addplot[only marks, mark=diamond*, mark size=3pt, color=cStop!85!black] coordinates {(0,0)};
\addplot[ci] coordinates {(-0.02,1) += (0.0070,0) -= (0.0060,0) (-0.009,3) += (0.0040,0) -= (0.0030,0) (0.074,4) += (0.0050,0) -= (0.0050,0) (0.048,5) += (0.0050,0) -= (0.0060,0) (0.046,6) += (0.0220,0) -= (0.0310,0)};
\draw[->, cJoint, line width=0.9pt] (axis cs:0.075,7) -- (axis cs:0.117,7) node[pos=0.45, above, font=\tiny, text=cInk, inner sep=1pt] {2.30};
\draw[->, cJoint, line width=0.9pt] (axis cs:0.075,8) -- (axis cs:0.117,8) node[pos=0.45, above, font=\tiny, text=cInk, inner sep=1pt] {2.31};
\node[font=\tiny, text=cInk, anchor=north east, inner sep=2pt] at (axis cs:0,-0.55) {\textcolor{cStop!80!black}{ours}};
\nextgroupplot[title={(e) Parameters}, xmin=0, xmax=260, xlabel={parameters [$\times10^{3}$]},
  xbar, bar width=6pt, bar shift=0pt, nodes near coords, point meta=rawx,
  nodes near coords style={font=\tiny, text=cInk, anchor=west, /pgf/number format/.cd, fixed, precision=0}]
\addplot[fill=cStop, draw=cStop!75!black] coordinates {(93.001,0)};
\addplot[fill=cInk!25, draw=cInk!50] coordinates {(193.225,1) (130.953,2) (93.001,3) (37.193,4) (37.194,5) (86.217,6) (93.347,7) (30.921,8)};
\nextgroupplot[title={(f) Training time}, xmin=0, xmax=1900, xticklabel style={/pgf/number format/1000 sep={}}, xlabel={time [s]},
  xbar, bar width=6pt, bar shift=0pt, nodes near coords, point meta=rawx,
  nodes near coords style={font=\tiny, text=cInk, anchor=west, /pgf/number format/.cd, fixed, precision=0, 1000 sep={}}]
\addplot[fill=cStop, draw=cStop!75!black] coordinates {(402,0)};
\addplot[fill=cInk!25, draw=cInk!50] coordinates {(1384,1) (435,2) (465,3) (92,4) (281,5) (93,6) (65,7) (62,8)};
\end{groupplot}
\end{tikzpicture}}
\caption{Path encoders ($K=4$). (a) Relative initial-value error on the Amerasian put, logarithmic scale. (b)--(d) Paired difference in mean squared hedging error ($\mathrm{HE}^2$) relative to shared LogSig--NRDE, with $95\pct$ interval. The shaded side favors LogSig--NRDE. (e), (f) Parameter count and training time on the Amerasian put.}
\label{fig:encoders}
\end{figure}

For the Amerasian put, \cref{lem:information}(iv) ensures $\etr(M)=0$ for all $M\ge2$, so \cref{cor:recovery} identifies the monitored value at stop-gradient value-stationarity. Empirically, supplying path information accounts for almost the entire gain over a Markovian baseline (\cref{fig:encoders}a): replacing a current-state network on $(t,S_t)$ by the shared LogSig--NRDE lowers $E_0$ from $18.21\pct$ to $0.31\pct$, whereas widening the current-state network to match parameter count leaves the error unchanged at $18.25\pct$. Feeding the running arithmetic average explicitly into the encoder yields $0.37\pct$, confirming that the segment log-signatures alone capture the relevant path statistic at fixed hidden dimension.

Compared with alternative path-dependent architectures on the Amerasian put, shared LogSig--NRDE ($0.31\pct$) outperforms a long short-term memory (LSTM) network over local log-signatures ($0.59\pct$), cumulative-signature heads ($0.47\pct$), and the backward deep signature scheme of \cite{bayraktar2024} ($0.49\pct$), while also yielding strictly lower mean squared hedging error than all three baselines across the Bermudan, five-asset basket, and Amerasian contracts (\cref{fig:encoders}b--d). Removing parameter sharing across intervals reduces the Amerasian initial-value error further to $0.13\pct$ (and slightly improves Amerasian hedging error), but more than doubles parameter count from $93$ to $193$ thousand and increases training time from $402$ to $1384$ seconds---savings of $52\pct$ and $71\pct$ in favor of the shared encoder (\cref{fig:encoders}e,f).

\subsection{Primal--dual bounds and dimensional scaling}\label{sec:exp-benchmarks}

Following \cref{thm:primaldual}, a single trained network supplies both endpoints of $[L_0,U_0]$: its continuation estimates define the stopping rule (with $\eex=0$) and its integrand defines the dual martingale, giving a self-contained interval width even when no reference price is known. \Cref{tab:certificates} reports $y_0$ alongside Monte Carlo estimates of $[L_0,U_0]$ across one- to five-asset contracts. Relative widths range from $0.8\pct$ (Amerasian put) to $5.2\pct$ (two-asset max-call at $S_0=90$), with $y_0$ sitting inside or within sampling noise of $[L_0,U_0]$ (for the five-asset basket put $L_0$ exceeds $y_0$ by $0.0066$, and on the two-asset max-calls $L_0$ exceeds the benchmarks of \cite{andersen2004} by $0.024\text{--}0.032$, within one Monte Carlo standard error).

\begin{table}[htbp]
\centering\footnotesize
\caption{Point estimates $y_0$ and Monte Carlo estimates of the primal--dual endpoints $[L_0,U_0]$ for the stop-gradient LogSig--NRDE model. Parentheses report standard errors. Relative width is $(U_0-L_0)/L_0$.}
\label{tab:certificates}
\setlength{\tabcolsep}{3pt}
\begin{tabular}{@{}l l c c c c c@{}}
\toprule
Problem & & Ref. & $y_0$ & $L_0$ & $U_0$ & width [\%]\\
\midrule
\multirow{3}{*}{Bermudan put, $K=4$} & $\kappa=90$  & 2.4117 & 2.4146 & 2.4104 {\scriptsize(0.005)} & 2.4945 {\scriptsize(0.005)} & 3.5\\
                                     & $\kappa=100$ & 5.9566 & 5.9616 & 5.9508 {\scriptsize(0.010)} & 6.0683 {\scriptsize(0.006)} & 2.0\\
                                     & $\kappa=110$ & 11.7243 & 11.7321 & 11.7124 {\scriptsize(0.015)} & 11.8696 {\scriptsize(0.006)} & 1.3\\
Amerasian put, $K=4$ & & 3.7611 & 3.7729 & 3.7620 {\scriptsize(0.008)} & 3.7917 {\scriptsize(0.005)} & 0.8\\
Basket put, $d=5$, $K=4$ & & -- & 3.4885 & 3.4951 {\scriptsize(0.010)} & 3.5689 {\scriptsize(0.004)} & 2.1\\
\midrule
\multirow{3}{*}{Max-call, $d=2$, $K=9$} & $S_0=90$  & 8.075 & 8.090 & 8.099 {\scriptsize(0.027)} & 8.519 {\scriptsize(0.014)} & 5.2\\
                                        & $S_0=100$ & 13.902 & 13.921 & 13.934 {\scriptsize(0.034)} & 14.524 {\scriptsize(0.017)} & 4.2\\
                                        & $S_0=110$ & 21.345 & 21.364 & 21.372 {\scriptsize(0.039)} & 22.178 {\scriptsize(0.019)} & 3.8\\
\multirow{3}{*}{Max-call, $d=5$, $K=9$} & $S_0=90$  & 16.644 & 16.697 & 16.633 {\scriptsize(0.036)} & 17.357 {\scriptsize(0.020)} & 4.3\\
                                        & $S_0=100$ & 26.159 & 26.237 & 26.143 {\scriptsize(0.044)} & 27.116 {\scriptsize(0.023)} & 3.7\\
                                        & $S_0=110$ & 36.772 & 36.875 & 36.755 {\scriptsize(0.049)} & 37.956 {\scriptsize(0.026)} & 3.3\\
\bottomrule
\end{tabular}
\end{table}

Across the nine benchmark configurations of \cref{tab:certificates}, integrating the single-pass integrand lowers the dual upper bound by $0.17\text{--}3.26$ relative to signature Longstaff--Schwartz, while matching or improving all regression and deep-stopping lower bounds (\cref{app:benchmarks}, \cref{fig:benchmarks}). Scaling the Bermudan basket put from $d=1$ to $d=10$ at $M=2$ keeps the relative primal--dual width flat between $2.0\pct$ and $2.4\pct$ (\cref{fig:dim}).

\subsection{Non-Markovian dynamics}\label{sec:exp-rough}

Whereas the Amerasian payoff introduces memory through the reward functional, the rough Bergomi model \cite{bayer2016,bayer2025rough} places memory in the state dynamics: the put payoff depends only on the current price, while a fractional Volterra kernel propagates past volatility shocks into the spot variance $\nu_t$. We take Hurst parameter $0.07$, volatility of volatility $1.9$, price--volatility correlation $-0.9$, and initial forward variance $0.09$. Letting $\mathcal H_i$ denote the simulation history through $u_i$ (including the local kernel innovations of the hybrid scheme \cite{bennedsen2017}), the two-dimensional Brownian increment satisfies $\E[\Delta W_i\mid\mathcal H_i]=0$ conditional on the training and pilot data. Hence
\[
 \widehat M_{u_n}=\sum_{i<n}e^{-ru_i}(\hZ^{\rm raw}_{u_i})^\top\Delta W_i
\]
is a martingale for $\mathcal H_i$-measurable coefficients satisfying $\sum_i\E|(\hZ^{\rm raw}_{u_i})^\top\Delta W_i|<\infty$, so optional sampling as in \cref{thm:primaldual}(a) still yields valid bounds on the full-information stopping value of the simulated model under both observation schemes.

\begin{figure}[!htbp]
\centering
\resizebox{\textwidth}{!}{
\begin{tikzpicture}
\pgfplotsset{forest/.style={paper, ymin=-0.6, ymax=6.6, y dir=reverse, ytick={0,...,6},
    ymajorgrids=false, xmajorgrids=true, axis lines*=box,
    xticklabel style={/pgf/number format/fixed}, scaled x ticks=false, clip=false},
  ci/.style={only marks, mark=*, mark size=1.7pt, color=cInk!80, mark options={fill=cInk!80},
    error bars/x dir=both, error bars/x explicit,
    error bars/error bar style={line width=0.8pt, color=cInk!80},
    error bars/error mark options={rotate=90, mark size=1.8pt, color=cInk!80}},
}
\begin{groupplot}[group style={group size=4 by 1, horizontal sep=0.3cm, yticklabels at=edge left},
  forest, width=4.1cm, height=5.0cm, yticklabels={{\textbf{\textcolor{cStop!80!black}{LogSig--NRDE (ours)}}},{current state $(t,S_t)$},{LSTM on LogSig},{Longstaff--Schwartz},{signature LS},{current state $(t,S_t,\nu_t)$},{LogSig--NRDE $+\,\nu_t$}}, yticklabel style={font=\scriptsize, text=cInk}]
\nextgroupplot[title={(a) $\Delta L_0$, $K=4$}, xmin=-0.08, xmax=0.08]
\fill[cStop!9] (axis cs:\pgfkeysvalueof{/pgfplots/xmin},\pgfkeysvalueof{/pgfplots/ymin}) rectangle (axis cs:0,\pgfkeysvalueof{/pgfplots/ymax});
\draw[cStop!85!black, line width=1.1pt] (axis cs:0,\pgfkeysvalueof{/pgfplots/ymin}) -- (axis cs:0,\pgfkeysvalueof{/pgfplots/ymax});
\node[font=\tiny, anchor=south west, inner sep=1.5pt, text=cStop!80!black] at (axis cs:\pgfkeysvalueof{/pgfplots/xmin},\pgfkeysvalueof{/pgfplots/ymax}) {ours better};
\addplot[only marks, mark=diamond*, mark size=3pt, color=cStop!85!black] coordinates {(0,0)};
\draw[cInk!40, densely dashed, line width=0.5pt] (axis cs:\pgfkeysvalueof{/pgfplots/xmin},4.5) -- (axis cs:\pgfkeysvalueof{/pgfplots/xmax},4.5);
\addplot[ci] coordinates {(-0.027,1) += (0.0220,0) -= (0.0220,0) (-0.027,2) += (0.0240,0) -= (0.0240,0) (-0.038,3) += (0.0220,0) -= (0.0200,0) (-0.041,4) += (0.0270,0) -= (0.0270,0) (0.001,5) += (0.0270,0) -= (0.0270,0) (0.021,6) += (0.0240,0) -= (0.0240,0)};
\nextgroupplot[title={(b) $\Delta U_0$, $K=4$}, xmin=-0.4, xmax=0.75]
\fill[cStop!9] (axis cs:0,\pgfkeysvalueof{/pgfplots/ymin}) rectangle (axis cs:\pgfkeysvalueof{/pgfplots/xmax},\pgfkeysvalueof{/pgfplots/ymax});
\draw[cStop!85!black, line width=1.1pt] (axis cs:0,\pgfkeysvalueof{/pgfplots/ymin}) -- (axis cs:0,\pgfkeysvalueof{/pgfplots/ymax});
\node[font=\tiny, anchor=south east, inner sep=1.5pt, text=cStop!80!black] at (axis cs:\pgfkeysvalueof{/pgfplots/xmax},\pgfkeysvalueof{/pgfplots/ymax}) {ours better};
\addplot[only marks, mark=diamond*, mark size=3pt, color=cStop!85!black] coordinates {(0,0)};
\draw[cInk!40, densely dashed, line width=0.5pt] (axis cs:\pgfkeysvalueof{/pgfplots/xmin},4.5) -- (axis cs:\pgfkeysvalueof{/pgfplots/xmax},4.5);
\addplot[ci] coordinates {(0.037,1) += (0.0140,0) -= (0.0150,0) (0.073,2) += (0.0710,0) -= (0.0480,0) (0.264,4) += (0.0420,0) -= (0.0400,0) (-0.026,5) += (0.0170,0) -= (0.0180,0) (-0.135,6) += (0.0160,0) -= (0.0160,0)};
\nextgroupplot[title={(c) $\Delta L_0$, $K=12$}, xmin=-0.08, xmax=0.1]
\fill[cStop!9] (axis cs:\pgfkeysvalueof{/pgfplots/xmin},\pgfkeysvalueof{/pgfplots/ymin}) rectangle (axis cs:0,\pgfkeysvalueof{/pgfplots/ymax});
\draw[cStop!85!black, line width=1.1pt] (axis cs:0,\pgfkeysvalueof{/pgfplots/ymin}) -- (axis cs:0,\pgfkeysvalueof{/pgfplots/ymax});
\node[font=\tiny, anchor=south west, inner sep=1.5pt, text=cStop!80!black] at (axis cs:\pgfkeysvalueof{/pgfplots/xmin},\pgfkeysvalueof{/pgfplots/ymax}) {ours better};
\addplot[only marks, mark=diamond*, mark size=3pt, color=cStop!85!black] coordinates {(0,0)};
\draw[cInk!40, densely dashed, line width=0.5pt] (axis cs:\pgfkeysvalueof{/pgfplots/xmin},4.5) -- (axis cs:\pgfkeysvalueof{/pgfplots/xmax},4.5);
\addplot[ci] coordinates {(-0.005,1) += (0.0360,0) -= (0.0360,0) (-0.008,2) += (0.0350,0) -= (0.0360,0) (0.025,3) += (0.0360,0) -= (0.0350,0) (-0.005,4) += (0.0430,0) -= (0.0400,0) (0.042,5) += (0.0420,0) -= (0.0410,0) (0.046,6) += (0.0280,0) -= (0.0290,0)};
\nextgroupplot[title={(d) $\Delta U_0$, $K=12$}, xmin=-0.4, xmax=0.75]
\fill[cStop!9] (axis cs:0,\pgfkeysvalueof{/pgfplots/ymin}) rectangle (axis cs:\pgfkeysvalueof{/pgfplots/xmax},\pgfkeysvalueof{/pgfplots/ymax});
\draw[cStop!85!black, line width=1.1pt] (axis cs:0,\pgfkeysvalueof{/pgfplots/ymin}) -- (axis cs:0,\pgfkeysvalueof{/pgfplots/ymax});
\node[font=\tiny, anchor=south east, inner sep=1.5pt, text=cStop!80!black] at (axis cs:\pgfkeysvalueof{/pgfplots/xmax},\pgfkeysvalueof{/pgfplots/ymax}) {ours better};
\addplot[only marks, mark=diamond*, mark size=3pt, color=cStop!85!black] coordinates {(0,0)};
\draw[cInk!40, densely dashed, line width=0.5pt] (axis cs:\pgfkeysvalueof{/pgfplots/xmin},4.5) -- (axis cs:\pgfkeysvalueof{/pgfplots/xmax},4.5);
\addplot[ci] coordinates {(0.099,1) += (0.0370,0) -= (0.0360,0) (-0.003,2) += (0.0250,0) -= (0.0220,0) (0.64,4) += (0.0500,0) -= (0.0500,0) (-0.13,5) += (0.0350,0) -= (0.0340,0) (-0.303,6) += (0.0340,0) -= (0.0350,0)};
\end{groupplot}
\end{tikzpicture}}
\caption{Rough Bergomi put ($\kappa=100$). Bounds of each method minus those of price-only LogSig--NRDE, with $95\pct$ bootstrap intervals. Shaded sides favor LogSig--NRDE. Signature LS denotes signature Longstaff--Schwartz. For price-only LogSig--NRDE, $[L_0,U_0]=[8.496,10.643]$ ($K=4$) and $[8.507,11.704]$ ($K=12$).}
\label{fig:rough}
\end{figure}
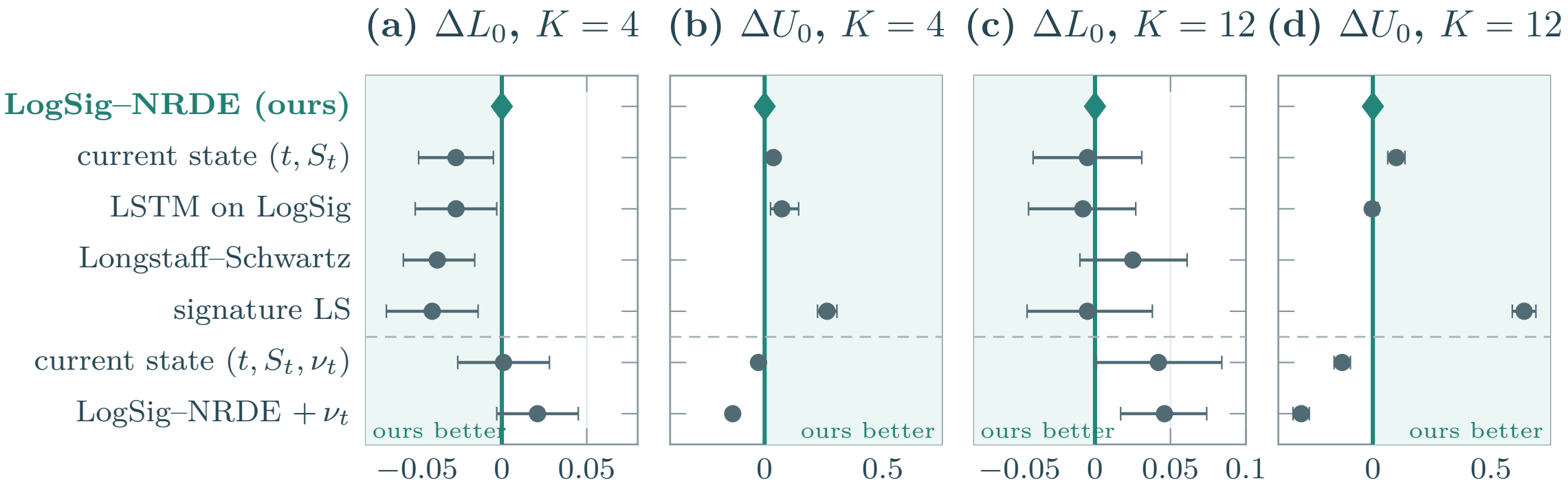

At $\kappa=100$ for both $K=4$ and $K=12$, the price-history encoder achieves strictly smaller dual upper bounds than both the current-state model $(t,S_t)$ and signature Longstaff--Schwartz \cite{bayer2025primal} (with paired $95\pct$ bootstrap intervals excluding zero), while matching or improving their lower bounds (\cref{fig:rough}). Supplying normalized log-variance narrows the interval further, keeping the upper bound below that of the state-augmented current-state model $(t,S_t,\nu_t)$.

\section{Conclusion}\label{sec:conclusion}
Differentiating through continuation targets couples each interval's stationarity equation to the preceding residual, and the exact propagation identity explains how these local terms accumulate into a time-zero bias across multiple interfaces. Detaching the continuation targets via a stop-gradient update eliminates the coupling and restores the conditional recursion at value-stationarity under independent observable variations. Because a step approximation of the martingale integrand generally leaves a strictly positive residual floor even when the starting values are exact, conditional residuals and the full residual loss play distinct roles: the former measure consistency with dynamic programming, whereas the latter controls the joint value--integrand error and the single-pass primal--dual stopping gap. This separation accounts for the opposite rankings of joint and stop-gradient training by residual loss and initial-value accuracy observed on the four-date Bermudan put.

On path space, truncated log-signatures isolate information loss from time discretization and neural excess error, with level-two time-augmented log-signatures already recovering monitored arithmetic running averages without truncation loss. Extending this analysis naturally raises two directions for future work: linking the projected stationarity conditions of \cref{prop:projection} to optimization convergence when encoder parameters are shared across intervals, and generalizing both the propagation identity and the horizon-unrestricted stability bounds to compound BSDEs with nonlinear drivers.

\clearpage\appendix
\crefalias{section}{appendix}
\crefalias{subsection}{appendix}
\section{Two-interval examples of interface bias}
\label{app:bias}
With two intervals and full information, $v_2^*=\E[\Phi_2\mid\cF_{T_1}]$ and \eqref{eq:propagate} reduces to a single secant contribution at stationarity. We now separate the shift of the continuation value from the effect of crossing the stopping boundary. Recall $\delta_2=v_2-v_2^*$ from \cref{sec:propagation}, and write $\lambda=\omega_1/\omega_2$ and $\Delta_1=v_2^*-\Phi_1$.
\begin{proposition}[Two-interval decomposition]\label[proposition]{prop:twolayer}
For the maximum interface at joint value-stationarity with no ties,
\[
 v_2=\begin{cases}
 \bigl(v_2^*+\lambda(y_0+\inc_1)\bigr)/(1+\lambda),&v_2>\Phi_1,\\
 v_2^*,&v_2<\Phi_1,
 \end{cases}
\]
and
\[
 y_0-V_0=\E[\delta_2\1_{\{\Delta_1>0\}}]+R_0,\qquad
 0\le R_0\le\E[|\delta_2|\1_{\{|\Delta_1|<|\delta_2|\}}].
\]
\end{proposition}
\begin{proof}
Since $e_1\in L^2(\cF_{T_1})$, \eqref{eq:interfacebias} reduces to
\[
 \delta_2=\lambda e_1\1_{\{v_2>\Phi_1\}}
 =\lambda(y_0+\inc_1-v_2)\1_{\{v_2>\Phi_1\}}.
\]
Solving on each branch determines $v_2$. Since $\E e_1=0$,
\begin{align*}
 y_0-V_0&=\E[(\Delta_1+\delta_2)^+-\Delta_1^+],\\
 R_0&=\E\!\left[(-\Delta_1-\delta_2)^+\1_{\{\Delta_1>0\}}
 +(\Delta_1+\delta_2)^+\1_{\{\Delta_1\le0\}}\right]\\
 &\in\left[0,\E[|\delta_2|\1_{\{|\Delta_1|<|\delta_2|\}}]\right].\qedhere
\end{align*}
\end{proof}

The first term measures the change of continuation values on the true continuation set, whereas only a crossing of the stopping boundary can contribute a positive remainder $R_0$. The next construction produces biases of either sign even with $R_0=0$.

\begin{example}[Opposite biases with one step per interval]\label[example]{ex:downward}
Take scalar Brownian motion, $T_1=1$, $T_2=2$, equal weights, and $\chi=|W_1|$. Allow increments $\inc_1=z_1W_1$ and $\inc_2=z_2(W_2-W_1)$ with $z_1\in\R$ and $z_2\in L^2(\cF_1)$. In both cases below use full information and $z_1=z_2=0$. Write $p_1=\Q(\chi>1)$ and $c_1=\E(\chi-1)^+$. Both problems have $V_0=1+c_1$.

\emph{Downward bias.} Take $(\Phi_1,\Phi_2)=(1,\chi)$ and set
\[
 y_0=1+\frac{c_1}{2-p_1},\qquad
 v_2=\chi\1_{\{\chi\le1\}}+\tfrac12(\chi+y_0)\1_{\{\chi>1\}} .
\]
The predicted continuation set is $\{\chi>1\}$, and $y_0<V_0$.

\emph{Upward bias.} Interchange the rewards, so $(\Phi_1,\Phi_2)=(\chi,1)$, and set
\[
 y_0=1+\frac{2c_1}{1+p_1},\qquad
 v_2=\tfrac12(1+y_0)\1_{\{\chi<1\}}+\1_{\{\chi\ge1\}} .
\]
Now the continuation set is $\{\chi<1\}$ and $y_0>V_0$.
\end{example}
\begin{proof}
The predicted and true continuation sets coincide almost surely. In both cases $e_2=e_1\1_{\{v_2>\Phi_1\}}$ and
\[
 2\E e_1=\begin{cases}
 (2-p_1)(y_0-1)-c_1=0 &\text{in the first case},\\
 (1+p_1)(y_0-1)-2c_1=0 &\text{in the second}.
 \end{cases}
\]
These are the joint value-stationarity equations, and $0<p_1<1$, $c_1>0$ imply the strict bias signs. Stationarity in the specified one-step class also requires the derivatives in $z_1,z_2$ to vanish. For $w\in L^2(\cF_1)$, evenness in $W_1$ and independence of $W_2-W_1$ from $\cF_1$ imply
\begin{align*}
 \E[e_1W_1]&=0,\\
 \E[e_2w(W_2-W_1)]&=\E[e_2w]\E[W_2-W_1]=0.\qedhere
\end{align*}
\end{proof}

\FloatBarrier
\section{Discounting and technical proofs}\label{app:proofs}

\subsection{Discounting}\label{app:discount}

\begin{lemma}[Discounting]\label[lemma]{lem:discount}
\leavevmode
\begin{enumerate}[label=(\roman*)]
\item $(Y,Z)$ solves \eqref{eq:cbsde} if and only if $(e^{-rt}Y_t,e^{-rt}Z_t)$ solves \eqref{eq:cbsde} with $r=0$ and interfaces $\tilde g_j(x,y)=e^{-rT_j}g_j(x,e^{rT_j}y)$. If $g_j$ satisfies \cref{ass:link}, so does $\tilde g_j$, with constant $e^{-rT_j}L_g\le L_g$.
\item Let $\beta_i=(1+rh)^{-i}$. The undiscounted step $\hY_{j,u_{i+1}}=(1+rh)\hY_{j,u_i}+\hZ_{u_i}^\top\Delta W_i$ is equivalent to
\[
\beta_{i+1}\hY_{j,u_{i+1}}=\beta_i\hY_{j,u_i}+\left(\beta_{i+1}\hZ_{u_i}\right)^\top\Delta W_i ,
\]
an exact martingale transform for $\hZ_{u_i}\in L^2(\cF_{u_i};\R^d)$, with $1\le\beta_ie^{ru_i}\le e^{r^2u_ih/2}$.
\end{enumerate}
\end{lemma}

\begin{proof}
(i) Suppressing the path argument, It\^o's formula and the interface condition imply
\begin{align*}
 \dd(e^{-rt}Y_{j,t})
 &=e^{-rt}(\dd Y_{j,t}-rY_{j,t}\dd t)=e^{-rt}Z_{j,t}^\top\dd W_t,\\
 e^{-rT_j}Y_{j,T_j}
 &=e^{-rT_j}g_j(Y_{j+1,T_j})=\tilde g_j(e^{-rT_j}Y_{j+1,T_j}).
\end{align*}
Multiplication by $e^{rt}$ reverses the transformation. By \cref{ass:link},
\begin{align*}
\abs{\tilde g_j(x,y)-\tilde g_j(x',y')}&\le e^{-rT_j}\max\bigl\{L_g\norm{x-x'}_{\infty,T_j},e^{rT_j}\abs{y-y'}\bigr\}\\
&=\max\bigl\{e^{-rT_j}L_g\norm{x-x'}_{\infty,T_j},\abs{y-y'}\bigr\}.
\end{align*}

(ii) Since $\beta_{i+1}(1+rh)=\beta_i$, the discounted increment is $(\beta_{i+1}\hZ_{u_i})^\top\Delta W_i$ with conditional mean zero given $\cF_{u_i}$. For the comparison bound,
\[
 0\le\log(\beta_ie^{ru_i})=i\int_0^{rh}\frac{x}{1+x}\dd x
 \le i(rh)^2/2=r^2u_ih/2.\qedhere
\]
\end{proof}

\subsection{Proof of Theorem~\ref{thm:wellposed}}\label{app:wellposed}

\begin{proof}

(i) \emph{Existence.} Under \cref{ass:sde}, \eqref{eq:sde} admits a unique strong solution with $\E\norm{S}_{\infty,T}^2<\infty$. Since $\abs{\Phi_K(S_{[0,T]})}\le\abs{\Phi_K(0)}+L_g\norm{S}_{\infty,T}$, the terminal reward is square integrable. Define $Y_{K,t}=\E[\Phi_K(S_{[0,T]})\mid\cF_t]$ on $[T_{K-1},T]$. By the martingale representation theorem, there exists $Z_K$ with $Y_{K,t}=\Phi_K-\int_t^TZ_{K,s}^\top\dd W_s$. Suppose interval $j+1$ has been constructed. According to \cref{ass:link},
\[
\abs{g_j(S_{[0,T_j]},Y_{j+1,T_j})}\le\abs{g_j(0,0)}+L_g\norm{S}_{\infty,T_j}+\abs{Y_{j+1,T_j}},
\]
so the terminal value of interval $j$ is square integrable. Represent $Y_{j,t}=\E[g_j(S_{[0,T_j]},Y_{j+1,T_j})\mid\cF_t]$ with integrand $Z_j$. By Doob's inequality and It\^o's isometry,
\[
\E\sup_{t\in[T_{j-1},T_j]}\abs{Y_{j,t}}^2\le4\E\abs{Y_{j,T_j}}^2,\quad
\E\int_{T_{j-1}}^{T_j}\abs{Z_{j,t}}^2\dd t=\E\abs{Y_{j,T_j}-Y_{j,T_{j-1}}}^2\le\E\abs{Y_{j,T_j}}^2 .
\]
\emph{Uniqueness.} Taking conditional expectations in the last interval forces $Y_{K,t}=\E[\Phi_K\mid\cF_t]$ for every square-integrable solution. Two candidates $Z_K,Z_K'$ satisfy $\int_{T_{K-1}}^T(Z_{K,t}-Z'_{K,t})^\top\dd W_t=0$, so $Z_K=Z'_K$ by It\^o's isometry. Once interval $j+1$ is unique, the terminal value of interval $j$ is fixed, and induction completes the proof.

(ii) To verify measurability, first consider the restarted diffusion as a map into $L^2(\Omega;C([0,T];\R^d))$. Couple two restarts at $t\le t'$ by the same $W$, extending each initial history constantly. Combining the moment estimate for the SDE on $[t,t']$ with the common-start estimate in (iii) on $[t',T]$ yields
\begin{align*}
 \E\norm{S^{t,x}-S^{t',x'}}_{\infty,T}^2
 &\le C\E\norm{S^{t,x}-x'}_{\infty,t'}^2\\
 &\le C\bigl(\norm{x-x'}_{\infty,T}^2+(1+|x_t|^2)(t'-t)\bigr).
\end{align*}
Thus the law of $S^{t,x}$ is a Borel probability kernel. Integration against this kernel preserves Borel measurability in the recursion for $U_j$. Finiteness follows by backward induction from linear growth of the interfaces and $\E\norm{S^{t,x}}_{\infty,T}^2\le C(1+\norm{x}_{\infty,t}^2)$. Pathwise uniqueness and independence of the future Brownian increments identify the conditional law of $S$ given $\cF_t$ with this kernel at $(t,S_{\cdot\wedge t})$. Hence $Y_{j,t}=U_j(t,S_{\cdot\wedge t})$ by backward induction. The estimate in (iii) makes each terminal functional Lipschitz, so the restart estimate also makes $U_j$ continuous on stopped histories. The identity therefore holds simultaneously in $t$ for continuous versions.

(iii) Let $S=S^{t,x}$ and $S'=S^{t,x'}$. For $s\ge t$,
\[
S_s-S'_s=x_t-x'_t+\int_t^s[b(q,S_q)-b(q,S'_q)]\dd q+\int_t^s[\sigma(q,S_q)-\sigma(q,S'_q)]\dd W_q .
\]
By Cauchy--Schwarz, Doob's inequality and Gronwall's lemma, for $t\le v\le T$,
\begin{align*}
 \E\norm{S-S'}_{\infty,v}^2
 &\le 3\norm{x-x'}_{\infty,t}^2+3L^2(T+4)\int_t^v\E\norm{S-S'}_{\infty,q}^2\dd q\\
 &\le 3e^{3L^2(T+4)T}\norm{x-x'}_{\infty,t}^2.
\end{align*}
Fix $t\in[T_{j-1},T_j]$. Write $F_K=\Phi_K$ and $F_k(x)=g_k(x,U_{k+1}(T_k,x))$ for $j\le k<K$, restricting paths to $[0,T_k]$. At $K$, $|F_K(S)-F_K(S')|\le L_g\norm{S-S'}_{\infty,T}$. For $k=K-1,\ldots,j$, the restart property, \cref{ass:link}, and backward induction give
\begin{align*}
 |F_k(S)-F_k(S')|
 &\le\max\left\{L_g\norm{S-S'}_{\infty,T_k},
 \E[|F_{k+1}(S)-F_{k+1}(S')|\mid\cF_{T_k}]\right\}\\
 &\le L_g\E[\norm{S-S'}_{\infty,T}\mid\cF_{T_k}],\\
 |U_j(t,x)-U_j(t,x')|
 &\le \E|F_j(S)-F_j(S')|\le CL_g\norm{x-x'}_{\infty,t}.
\end{align*}

(iv) Only adaptedness and square integrability of the rewards enter this argument. For maximum interfaces, $Y_{k,T_k}=\max\{\Phi_k,\E[Y_{k+1,T_{k+1}}\mid\cF_{T_k}]\}$ with $Y_{K,T_K}=\Phi_K$. This is the Snell recursion, so $(Y_{k,T_k})$ is the smallest supermartingale dominating $(\Phi_k)$. Concatenating the interval martingales, we find
\[
Y_{k,T_k}-\int_0^{T_k}Z_s^\top\dd W_s=Y_{1,0}-\sum_{j=1}^{k-1}(Y_{j,T_j}-Y_{j+1,T_j})=Y_{1,0}-\sum_{j=1}^{k-1}\left(\Phi_j-Y_{j+1,T_j}\right)^+ .
\]
Since $\Phi_k\le Y_{k,T_k}$, it follows that $\Phi_k-\int_0^{T_k}Z_s^\top\dd W_s\le Y_{1,0}$ for all $k$. On $\{\tau^*=T_k\}$, every earlier date satisfies $\Phi_j<Y_{j+1,T_j}$ while $\Phi_k=Y_{k,T_k}$, so equality holds at $k$. This proves \eqref{eq:dual-identity}, and by optional sampling at $\tau^*$, $V_0=\E\Phi_{\tau^*}=Y_{1,0}$.
\end{proof}

\subsection{Proof of Theorem~\ref{thm:discretisation}}\label{app:discretisation}

\begin{proof}

(a) Set $\Delta_S=L_g\norm{S-\Ipl S^{\mathrm f}}_{\infty,T}$. We claim $\abs{Y_{j,t}-Y^{\mathrm f}_{j,t}}\le\E[\Delta_S\mid\cF_t]$ on every interval. At $T$, $\abs{Y_{K,T}-Y^{\mathrm f}_{K,T}}=\abs{\Phi_K(S)-\Phi_K(\Ipl S^{\mathrm f})}\le\Delta_S$, and conditioning on $\cF_t$ proves the claim on interval $K$. Assume the bound at $T_j$ for interval $j+1$. By \cref{ass:link},
\[
\abs{Y_{j,T_j}-Y^{\mathrm f}_{j,T_j}}\le\max\bigl\{L_g\norm{S-\Ipl S^{\mathrm f}}_{\infty,T_j},\abs{Y_{j+1,T_j}-Y^{\mathrm f}_{j+1,T_j}}\bigr\}\le\E[\Delta_S\mid\cF_{T_j}],
\]
since $L_g\norm{S-\Ipl S^{\mathrm f}}_{\infty,T_j}$ is $\cF_{T_j}$-measurable and bounded by $\Delta_S$. Conditioning extends the bound to $[T_{j-1},T_j]$, and by conditional Jensen's inequality $\E\abs{Y_{j,t}-Y^{\mathrm f}_{j,t}}^2\le\E\Delta_S^2=L_g^2\emon$. For the integrand, It\^o's isometry shows
\[
\E\int_{T_{j-1}}^{T_j}\abs{Z_{j,t}-Z^{\mathrm f}_{j,t}}^2\dd t=\E\abs{Y_{j,T_j}-Y^{\mathrm f}_{j,T_j}}^2-\E\abs{Y_{j,T_{j-1}}-Y^{\mathrm f}_{j,T_{j-1}}}^2\le L_g^2\emon ,
\]
and summing over $j$ proves (a).

(b) Let $S^E$ be the continuous Euler process on the fine grid driven by $W$, with coefficients frozen at the left nodes. The standard Euler estimate \cite[Lemma~4.1]{zhang2004} follows by the same maximal inequality as in \cref{app:wellposed}(iii) and Gronwall's lemma, using $\max_n\sup_{t\in[t_n,t_{n+1}]}\E|S_t^E-S_{t_n}^E|^2\le C\hf$. Thus $\E\norm{S-S^E}_{\infty,T}^2\le C\hf$ and $\E\norm{S^E}_{\infty,T}^4\le C$. To control interpolation in any dimension, the reflection principle and a union bound yield
\begin{align*}
 \Q\left(\max_n\sup_{t_n\le t\le t_{n+1}}|W_t-W_{t_n}|>x\right)
 &\le\min\{1,4dN_{\rm f}e^{-x^2/(2d\hf)}\},\\
 \left\|\max_n\sup_{t_n\le t\le t_{n+1}}|W_t-W_{t_n}|\right\|_4^2
 &\le C\hf\log(2N_{\rm f}).
\end{align*}
The moment bound follows by integrating the tail against $4x^3\dd x$. On each cell the Euler drift interpolates exactly, and the Brownian interpolation error is at most twice the maximum Brownian oscillation from a left node. By linear growth and H\"older's inequality,
\begin{align*}
 \E\norm{S^E-\Ipl S^E}_{\infty,T}^2
 &\le 4\left\|\max_n|\sigma(t_n,S^E_{t_n})|\right\|_4^2
 \left\|\max_n\sup_{t_n\le t\le t_{n+1}}|W_t-W_{t_n}|\right\|_4^2\\
 &\le C\hf\log(2N_{\rm f}).
\end{align*}
For either choice of nodes, $\norm{\Ipl S^E-\Ipl S^{\mathrm f}}_{\infty,T}\le\norm{S^E-S}_{\infty,T}$. Hence
\[
 \emon\le 8\E\norm{S-S^E}_{\infty,T}^2+2\E\norm{S^E-\Ipl S^E}_{\infty,T}^2
 \le C\hf\log(2T/\hf).
\]

For the learning grid, extend the terminal functional $F_j$ from \cref{app:wellposed} to $[0,T]$ by ignoring the path after $T_j$. Subtract $F_j(0)$, which leaves its martingale integrand unchanged. By \cref{thm:wellposed}(iii) and \cref{ass:link}, $\operatorname{Lip}(F_j)\le CL_g$ uniformly in $j,K$. We detail the zero-driver version of the regularity argument of \cite[Lemma~2.5 and Thm.~3.1]{zhang2004} for vector Brownian motion.

First suppose $b,\sigma$ are smooth in space with bounded first derivatives and $F_j(S)=f(S_{s_1},\ldots,S_{s_n})$ for smooth $f$ with $\sum_k|\partial_k f|\le CL_g$, where $0\le s_1<\cdots<s_n\le T_j$. Write $\mathcal J_t$ for the Jacobian of $S_t$ in the initial state and $\Sigma_t=\mathcal J_t^{-1}\sigma(t,S_t)$. With $b_x$ and the column derivatives $\sigma_x^a$ evaluated at $(t,S_t)$, the variational equation and the product rule read
\begin{align*}
 \dd \mathcal J_t&=b_x\mathcal J_t\dd t+\sum_a\sigma_x^a\mathcal J_t\dd W_t^a,\qquad \mathcal J_0=I,\\
 \dd \mathcal J_t^{-1}&=\mathcal J_t^{-1}\Big(\sum_a(\sigma_x^a)^2-b_x\Big)\dd t
 -\sum_a\mathcal J_t^{-1}\sigma_x^a\dd W_t^a .
\end{align*}
Indeed the solution of the second equation starting at $I$ multiplied by $\mathcal J_t$ is constant. Bounded derivative coefficients, the Burkholder--Davis--Gundy inequality, and Gronwall's lemma yield, for $p\ge2$ and $R=S,\mathcal J,\mathcal J^{-1}$,
\[
 \|\sup_{t\le T}|R_t|\|_p\le C_p,\qquad
 \|R_t-R_s\|_p\le C_p|t-s|^{1/2}.
\]
Thus $\|\sup_t|\Sigma_t|\|_4\le C$ and $\|\Sigma_t-\Sigma_s\|_4\le C|t-s|^{1/2}$ by H\"older's inequality with $p=8$ and \cref{ass:sde}.

For $t<s_k$ the Brownian Malliavin derivative $D_t S_{s_k}=\mathcal J_{s_k}\Sigma_t$ solves the same linear variational equation from $\sigma(t,S_t)$ at $t$. The Clark--Ocone formula and the chain rule therefore identify the full-interval martingale integrand $\tilde Z$ of $f$ almost everywhere as
\[
 \tilde Z_t^\top=H_t \Sigma_t,\qquad
 H_t=\E\!\left[\sum_{s_k>t}R_k\mid\cF_t\right],\qquad
 R_k=(\partial_k f)(S_{s_1},\ldots,S_{s_n})\mathcal J_{s_k}.
\]
The gradient bound and the moment estimates ensure square integrability of the derivative. Decompose $H=M-A$ with
\[
 A_t=\sum_{s_k\le t}\E[R_k\mid\cF_{s_k}],\qquad M_t=\E[A_T\mid\cF_t],
\]
choosing a right-continuous version for use at grid nodes. For $U\ge0$ with $\|U\|_{4/3}\le1$, Doob's inequality gives
\begin{align*}
 \E[U\operatorname{TV}(A)]
 &\le \E\left[\sup_{t\le T}\E[U\mid\cF_t]\sum_k|R_k|\right]\\
 &\le4\left\|\sum_k|R_k|\right\|_4\le CL_g\|\sup_t|\mathcal J_t|\|_4.
\end{align*}
Here $\operatorname{TV}(A)$ includes any jump at zero. By duality and the martingale maximal and square-function inequalities,
$\|\operatorname{TV}(A)\|_4+\|\sup_t|H_t|\|_4+\|\operatorname{tr}\langle M\rangle_T\|_2\le C$.

Use $H_{u_i}\Sigma_{u_i}$ as a step approximation. Conditional isometry for $M_t-M_{u_i}$ and summation over disjoint cells give
\begin{align*}
 \varepsilon^\pi(\tilde Z)
 &\le 2\sum_i\int_{u_i}^{u_{i+1}}\!\!
 \left(\|H_t\|_4^2\|\Sigma_t-\Sigma_{u_i}\|_4^2+
 \E[|\Sigma_{u_i}|^2|H_t-H_{u_i}|^2]\right)\dd t\\
 &\le Ch+4h\E\left[\sup_t|\Sigma_t|^2
 \left(\operatorname{tr}\langle M\rangle_T+\operatorname{TV}(A)^2\right)\right]\le Ch .
\end{align*}
All constants are independent of $n,j,K$.

For general data, mollify $b,\sigma$ in space at radius $1/n$, preserving the bounds in \cref{ass:sde}. The uniform coefficient error is $O(1/n)$, so the maximal inequality and Gronwall's lemma imply $\E\norm{S^{(n)}-S}_{\infty,T}^2\to0$. Evaluate $F_j$ on linear interpolants over partitions of $[0,T_j]$ of vanishing mesh, mollify the resulting functions of the nodes at radius $1/n$, and recenter at zero. Interpolation is contractive in the maximum norm, so these smooth functions $f_n$ satisfy $\sum_k|\partial_k f_n|\le CL_g$ by duality of the block maximum and sum norms. The resulting functionals $F_j^{(n)}$ converge on every continuous path. Since $|F_j^{(n)}(S)-F_j(S)|\le 2CL_g\norm{S}_{\infty,T}$, dominated convergence and It\^o's isometry yield
\begin{align*}
 \left(\E\int_0^T|\tilde Z_t^{(n)}-\tilde Z_t|^2\dd t\right)^{1/2}
 &\le\|F_j^{(n)}(S^{(n)})-F_j(S)\|_2\\
 &\le CL_g(\E\norm{S^{(n)}-S}_{\infty,T}^2)^{1/2}
 +\|F_j^{(n)}(S)-F_j(S)\|_2\longrightarrow0 .
\end{align*}
The distance $\sqrt{\varepsilon^\pi(\cdot)}$ to the step subspace is $1$-Lipschitz, so $\varepsilon^\pi(\tilde Z)\le Ch$. Uniqueness identifies $\tilde Z=Z_j$ on $[T_{j-1},T_j]$. Since every $T_j$ is a grid point, restricting the projection to that interval and summing over $j$, we conclude
\[
 \varepsilon^\pi(Z)=\sum_{j=1}^K\E\int_{T_{j-1}}^{T_j}|Z_{j,t}-\bZ_t|^2\dd t\le CKh.\qedhere
\]
\end{proof}

\subsection{Proof of Theorem~\ref{thm:primaldual}}\label{app:primaldual}

\begin{proof}

The finite-date Snell recursion provides a square-integrable monitored solution. The maximum interfaces are $1$-Lipschitz in $y$, so \cref{thm:aposteriori} applies.

(a) Since $\{\hat\tau=T_k\}\in\cF_{T_k}$, the fitted policy is admissible. By optional sampling,
\[
 L_0\le V_0^{\mathrm f}
 =\sup_\tau\E[\Phi_\tau^{\mathrm f}-\widehat M_\tau]
 \le\E\max_k(\Phi_k^{\mathrm f}-\widehat M_{T_k})=U_0.
\]

(b) Let $\mathcal N_t=\int_0^t(Z^{\mathrm f}_s-\hZ_s)^\top\dd W_s$ and $\mathcal N^*_t=\sup_{s\le t}\mathcal N_s$. According to the dual identity \eqref{eq:dual-identity} for the monitored problem,
\[
U_0-V^{\mathrm f}_0=\E\max_k\left(\Phi^{\mathrm f}_k-\int_0^{T_k}(Z^{\mathrm f}_s)^\top\dd W_s+\mathcal N_{T_k}\right)-V^{\mathrm f}_0\le\E\mathcal N^*_T .
\]
Let $\rho_n=\inf\{t:|\mathcal N_t|\ge n\}\wedge T$. The measure $\dd\mathcal N^*$ is supported on $\{\mathcal N=\mathcal N^*\}$ by continuity. Integration by parts and boundedness of the stopped integrand imply
\begin{align*}
 \mathcal N_{\rho_n}\mathcal N^*_{\rho_n}
 &=\int_0^{\rho_n}\mathcal N_t^*\dd\mathcal N_t+\tfrac12(\mathcal N_{\rho_n}^*)^2,\\
 \E(\mathcal N_{\rho_n}^*-\mathcal N_{\rho_n})^2&=\E\mathcal N_{\rho_n}^2 .
\end{align*}
Both squares are dominated by $4\sup_{t\le T}|\mathcal N_t|^2\in L^1$ by Doob's inequality. Passing to the limit, using $\E\mathcal N_T=0$ and \cref{thm:aposteriori},
\begin{align*}
 U_0-V_0^{\mathrm f}
 &\le\E(\mathcal N_T^*-\mathcal N_T)
 \le\|\mathcal N_T^*-\mathcal N_T\|_2=\|\mathcal N_T\|_2\\
 &=\left(\E\int_0^T|Z_t^{\mathrm f}-\hZ_t|^2\dd t\right)^{1/2}
 \le\sqrt{K\cL(\theta)} .
\end{align*}

(c) As in \cref{app:wellposed}(iv),
\[
Y^{\mathrm f}_{j,T_j}=V^{\mathrm f}_0+\int_0^{T_j}(Z^{\mathrm f}_s)^\top\dd W_s-\sum_{k=1}^{j-1}\left(\Phi^{\mathrm f}_k-Y^{\mathrm f}_{k+1,T_k}\right)^+ .
\]
For $j<K$, $Y^{\mathrm f}_{j,T_j}-\Phi^{\mathrm f}_j=(Y^{\mathrm f}_{j+1,T_j}-\Phi^{\mathrm f}_j)^+$, while $Y^{\mathrm f}_{K,T}=\Phi^{\mathrm f}_K$. By optional sampling at $\hat\tau$,
\[
V^{\mathrm f}_0-L_0=\sum_{k=1}^{K-1}\E\left[\1_{\{\hat\tau=T_k\}}\left(Y^{\mathrm f}_{k+1,T_k}-\Phi^{\mathrm f}_k\right)^++\1_{\{\hat\tau>T_k\}}\left(\Phi^{\mathrm f}_k-Y^{\mathrm f}_{k+1,T_k}\right)^+\right].
\]
By the stopping rule and $Y^{\mathrm f}_{k+1,T_k}\ge0$,
\begin{align*}
 (Y^{\mathrm f}_{k+1,T_k}-\Phi_k^{\mathrm f})^+
 &\le (Y^{\mathrm f}_{k+1,T_k}-\hY_{k+1,T_k}-\eex)^+
 &&\text{on }\{\hat\tau=T_k\},\\
 (\Phi_k^{\mathrm f}-Y^{\mathrm f}_{k+1,T_k})^+
 &\le (\hY_{k+1,T_k}+\eex-Y^{\mathrm f}_{k+1,T_k})^+
 &&\text{on }\{\hat\tau>T_k\}.
\end{align*}
The latter inequality also holds when $\Phi_k^{\mathrm f}=0$, since its left side then vanishes. The events are disjoint, so the contribution at $k$ is at most $\E|\hY_{k+1,T_k}-Y^{\mathrm f}_{k+1,T_k}|+\eex$.

(d) From the network recursion and the interface identity $\hY_{k,T_k}-\hY_{k+1,T_k}=(\Phi^{\mathrm f}_k-\hY_{k+1,T_k})^++e_k$, for $j<K$,
\begin{align*}
\Phi^{\mathrm f}_j-\int_0^{T_j}\hZ_s^\top\dd W_s
&=y_0-\sum_{k=1}^je_k-\sum_{k=1}^{j-1}\left(\Phi^{\mathrm f}_k-\hY_{k+1,T_k}\right)^+-\left(\hY_{j+1,T_j}-\Phi^{\mathrm f}_j\right)^+\\
&\le y_0+\sum_{k=1}^Ke_k^- ,
\end{align*}
and the same bound holds for $j=K$. Thus $U_0\le y_0+\sum_j\E e_j^-$.

For the lower bound, restart the policy at $T_j$ on every path, including those stopped earlier. Define
\begin{align*}
 \hat\tau^{(j)}
 &=\min\{T_k:j\le k<K,\ \Phi_k^{\mathrm f}>0,\
 \Phi_k^{\mathrm f}\ge\hY_{k+1,T_k}+\eex\}\wedge T_K,\\
 P_{j,t}&=\E[\Phi^{\mathrm f}_{\hat\tau^{(j)}}\mid\cF_t],
 \qquad T_{j-1}\le t\le T_j .
\end{align*}
Each $P_j$ is a nonnegative square-integrable martingale with $P_{1,0}=L_0$, $P_{K,T}=\Phi^{\mathrm f}_K$, and $P_{j,T_j}=\Phi^{\mathrm f}_j$ on the stopping branch and $P_{j+1,T_j}$ otherwise. On the stopping branch, $\max\{\Phi^{\mathrm f}_j,\hY_{j+1,T_j}\}=P_{j,T_j}$. On the continuation branch with $\Phi^{\mathrm f}_j>0$, the maximum is at most $\hY_{j+1,T_j}+\eex$. If $\Phi^{\mathrm f}_j=0$, then $(\max\{0,\hY_{j+1,T_j}\}-P_{j+1,T_j})^+\le(\hY_{j+1,T_j}-P_{j+1,T_j})^+$ by nonnegativity. In all cases,
\[
(\hY_{j,T_j}-P_{j,T_j})^+\le e_j^++(\hY_{j+1,T_j}-P_{j+1,T_j})^++\eex .
\]
By the conditional Jensen inequality, $\E(\hY_{j,T_{j-1}}-P_{j,T_{j-1}})^+\le\E(\hY_{j,T_j}-P_{j,T_j})^+$. Starting from $(\hY_{K,T}-P_{K,T})^+=e_K^+$ and iterating,
\begin{align*}
 y_0-L_0&\le\sum_j\E e_j^++(K-1)\eex,\\
 U_0-L_0&\le\sum_j\E|e_j|+(K-1)\eex
 \le\sqrt{K\cL(\theta)}+(K-1)\eex.\qedhere
\end{align*}
\end{proof}
\subsection{Proof of Lemma~\ref{lem:information}}\label{app:information}

\begin{proof}

(i) Under \cref{ass:obs}, future fine-grid states are Borel functions of the current state and future increments of $W$, which are independent of $\cF_{u_i}$. Backward induction through $Y^{\mathrm f}_{j,T_j}=g^{\mathrm f}_j(Y^{\mathrm f}_{j+1,T_j})$ shows that each interval terminal value is a function of the grid states up to $T_j$. It follows that $Y^{\mathrm f}_{j,u_i}=\E[Y^{\mathrm f}_{j,T_j}\mid\cF_{u_i}]=\E[Y^{\mathrm f}_{j,T_j}\mid\cG^{\pi}_{u_i}]$. For $T_{j-1}\le u_i<T_j$, the segment increment $\Delta W_i$ is a function of the same future innovations. Conditional It\^o isometry in bilinear form and the tower property give
\begin{align}
 h\bZ^{\mathrm f}_{u_i}
 &=\E\left[\int_{u_i}^{u_{i+1}} Z^{\mathrm f}_{j,t}\dd t\mid\cF_{u_i}\right]\notag\\
 &=\E[(Y^{\mathrm f}_{j,T_j}-Y^{\mathrm f}_{j,u_i})\Delta W_i\mid\cF_{u_i}]\notag\\
 &=\E[Y^{\mathrm f}_{j,T_j}\Delta W_i\mid\cG^\pi_{u_i}].\label{eq:information-hedge}
\end{align}

(ii) Because the level-$M$ log-signature is determined by the level-$(M+1)$ log-signature, $\cG^{M}_{u_i}\subseteq\cG^{M+1}_{u_i}$. For square-integrable $U$, by orthogonality of conditional expectations,
\[
\E\abs{U-\E[U\mid\cG^{M}_{u_i}]}^2=\E\abs{U-\E[U\mid\cG^{M+1}_{u_i}]}^2+\E\abs{\E[U\mid\cG^{M+1}_{u_i}]-\E[U\mid\cG^{M}_{u_i}]}^2 ,
\]
so after summation $\etr(M+1)\le\etr(M)$.

(iii) Write $\bar S_t=D^{-1}(\Ipl S^{\mathrm f}_t-\mu)$ for the state part of $X$. The truncated tensor exponential recovers the signature from $\ell_i$. Let $\mathbf S_i^{0^\nu a}$ denote the signature coordinate with $\nu$ time letters followed by state letter $a$. For $\nu=0,\dots,m-1$, we compute on the piecewise-linear path
\begin{align*}
\mathbf S_i^{0^\nu a}&=\frac1{\nu!}\int_{u_i}^{u_{i+1}}\left(\frac{s-u_i}{T}\right)^\nu\dd\bar S^a_s\\
&=\sum_{q=1}^m\frac{(\hf/T)^\nu\left(q^{\nu+1}-(q-1)^{\nu+1}\right)}{(\nu+1)!}\left(\bar S^a_{u_i+q\hf}-\bar S^a_{u_i+(q-1)\hf}\right).
\end{align*}
Row $\nu$ of the coefficient matrix $V$ evaluates a polynomial of degree $\nu$ with leading coefficient $(\hf/T)^\nu/\nu!$ at $q=1,\dots,m$. Row operations reduce $V$ to a scaled Vandermonde matrix, giving
\[
\det V=\left(\prod_{\nu=0}^{m-1}\frac{(\hf/T)^\nu}{\nu!}\right)\prod_{1\le\ell<q\le m}(q-\ell)=\left(\frac{\hf}{T}\right)^{m(m-1)/2}>0 .
\]
If $M\ge m$, all these coordinates are available, and $V^{-1}$ recovers the $m$ fine increments of every state coordinate. Starting from the deterministic $s_0$, we recover every grid state up to $u_i$. This shows $\cG^{\pi}_{u_i}\subseteq\cG^{M}_{u_i}$, and the reverse inclusion follows from measurability of each segment log-signature. According to (i), every projection in $\etr(M)$ then equals its target, so $\etr(M)=0$.

(iv) By additivity of the level-one increments, $\bar S_{u_i}=\bar S_0+\sum_{k<i}\ell_k^{(1),\mathrm{state}}$, so $S^{\mathrm f}_{u_i}$ is $\cG^1_{u_i}$-measurable. For rewards depending on the current state only, the Markov property and \eqref{eq:information-hedge} imply that $Y^{\mathrm f}_{j,u_i}$ and $\bZ^{\mathrm f}_{u_i}$ are functions of $S^{\mathrm f}_{u_i}$, whence $\etr(M)=0$ for $M\ge1$. For average-type rewards, the level-two coordinate with state letter $a$ followed by time satisfies
\[
\mathbf S_i^{a0}=\frac1T\int_{u_i}^{u_{i+1}}(\bar S^a_t-\bar S^a_{u_i})\dd t,\quad
\int_0^{u_i}\bar S^a_t\dd t=\sum_{k<i}\left(h\bar S^a_{u_k}+T\mathbf S_k^{a0}\right),
\]
and $\int_0^{u_i}\Ipl S^{\mathrm f}_t\dd t=u_i\mu+D\int_0^{u_i}\bar S_t\dd t$. Consequently, the pair $(S^{\mathrm f}_{u_i},\int_0^{u_i}\Ipl S^{\mathrm f}_t\dd t)$ is $\cG^2_{u_i}$-measurable and forms a Markov state, since each fine step updates the state and adds $\hf(S^{\mathrm f}_{t_n}+S^{\mathrm f}_{t_{n+1}})/2$ to the integral. Backward induction and \eqref{eq:information-hedge} express both targets as functions of this state, proving $\etr(M)=0$ for $M\ge2$.
\end{proof}

\FloatBarrier
\section{Numerical implementation and additional results}\label{app:implementation}

\subsection{Discrete discounting and experimental residuals}\label{app:coordinates}
The solver takes Euler steps in undiscounted coordinates. As in \cref{sec:exp-setup}, $\Phi_j^{\mathrm f}=e^{-rT_j}\Phi_j^{\rm raw}$. Recall the discrete discount factor $\beta_i=(1+rh)^{-i}$ from \cref{lem:discount}(ii). To compare this convention with the continuous discount used in the analysis, let $\Delta_h=e^{r^2Th/2}-1$. At a grid date, $|(\beta_i-e^{-ru_i})X|\le\Delta_h|X|$. For any $\eta>0$ and $A,X\in L^2$,
\[
 \|A+(\beta_i-e^{-ru_i})X\|_2^2
 \le (1+\eta)\|A\|_2^2+(1+\eta^{-1})\Delta_h^2\|X\|_2^2 .
\]
Thus the squared perturbation is of order $h^2$ for uniformly bounded second moments of $A$ and $X$, whereas the cross term in the change of squared error may be of order $h$. For maximum interfaces, \cref{lem:discount}(ii) transforms the raw Euler recursion into a martingale recursion with rewards $\beta_{i(j)}\Phi_j^{\rm raw}$, step coefficients $\beta_{i+1}\hZ^{\rm raw}_{u_i}$ and residuals $\beta_{i(j)}e_j^{\rm raw}$. The corresponding population loss in \cref{thm:aposteriori,thm:primaldual} is $\sum_j\beta_{i(j)}^2\E|e_j^{\rm raw}|^2$. Let $V^\beta_0$ denote the stopping value for these discrete discounts and $\Phi_{\max}=\max_j|\Phi_j^{\rm raw}|$. Applying \cref{thm:aposteriori} and comparing the rewards at each admissible stopping time,
\[
 |y_0-V^{\mathrm f}_0|
 \le |y_0-V^\beta_0|+|V^\beta_0-V^{\mathrm f}_0|
 \le \sum_j\beta_{i(j)}\|e^{\rm raw}_j\|_2+\Delta_h\E\Phi_{\max} .
\]
The monitored value $V^{\mathrm f}_0$ uses the continuously discounted rewards $\Phi_j^{\mathrm f}$. The reported dual estimates use these same rewards and the predictable coefficients $e^{-ru_i}\hZ^{\rm raw}_{u_i}$. Optional sampling applies whenever the resulting martingale increments are integrable.

\subsection{Network architecture and training}
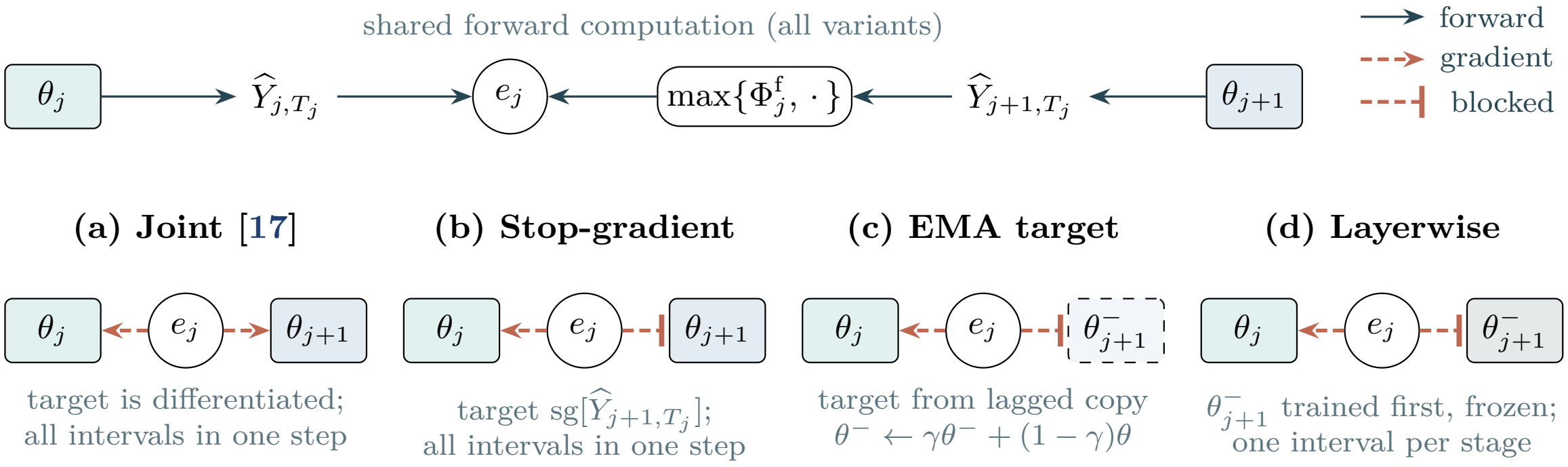
\begin{figure}[!htbp]
\centering
\resizebox{\textwidth}{!}{
\begin{tikzpicture}[
    font=\footnotesize,
    >={Stealth[length=2mm]},
    param/.style={draw, rounded corners=2pt, minimum width=9mm, minimum height=6mm, inner sep=2pt},
    pj/.style={param, fill=cStop!14},
    pn/.style={param, fill=cFull!22},
    pema/.style={param, fill=cFull!10, dashed},
    pfrozen/.style={param, fill=cInk!12},
    res/.style={draw, circle, fill=white, inner sep=1pt, minimum size=7mm},
    tgt/.style={draw, rounded corners=6pt, fill=white, inner sep=2.5pt},
    f/.style={->, cInk, line width=0.6pt},
    g/.style={->, cJoint!85!black, line width=1pt, dash pattern=on 3pt off 1.5pt},
    gstop/.style={cJoint!85!black, line width=1pt, dash pattern=on 3pt off 1.5pt,
                  -{Bar[width=3mm,line width=1.4pt]}},
    ttl/.style={font=\footnotesize\bfseries, anchor=south, inner sep=1pt},
    nt/.style={font=\scriptsize, text=cInk!75, anchor=north, align=center, inner sep=1pt},
  ]

\node[pj]  (thj) at (0,0)    {$\theta_j$};
\node      (yj)  at (2.2,0)  {$\hY_{j,T_j}$};
\node[res] (e)   at (4.3,0)  {$e_j$};
\node[tgt] (mx)  at (6.6,0)  {$\max\{\Phi^{\mathrm f}_j,\,\cdot\,\}$};
\node      (yn)  at (9.1,0)  {$\hY_{j+1,T_j}$};
\node[pn]  (thn) at (11.3,0) {$\theta_{j+1}$};
\draw[f] (thj) -- (yj); \draw[f] (yj) -- (e); \draw[f] (mx) -- (e);
\draw[f] (yn) -- (mx); \draw[f] (thn) -- (yn);
\node[font=\scriptsize, text=cInk!75, anchor=south] at (5.65,0.38)
  {shared forward computation (all variants)};
\draw[f] (12.3,0.75) -- ++(0.6,0) node[right, font=\scriptsize, text=cInk] {forward};
\draw[g] (12.3,0.35) -- ++(0.6,0) node[right, font=\scriptsize, text=cInk] {gradient};
\draw[gstop] (12.3,-0.05) -- ++(0.6,0) node[right, font=\scriptsize, text=cInk, xshift=1mm] {blocked};

\foreach \x/\ttl in {0/{(a) Joint \cite{huang2026}}, 3.75/{(b) Stop-gradient}, 7.5/{(c) EMA target}, 11.25/{(d) Layerwise}}{
  \node[ttl] at (\x+1.25,-1.45) {\ttl};
}
\begin{scope}[shift={(0,-2.2)}]
  \node[pj] (a1) at (0,0) {$\theta_j$}; \node[res] (a2) at (1.25,0) {$e_j$}; \node[pn] (a3) at (2.5,0) {$\theta_{j+1}$};
  \draw[g] (a2) -- (a1); \draw[g] (a2) -- (a3);
  \node[nt] at (1.25,-0.5) {target is differentiated;\\ all intervals in one step};
\end{scope}
\begin{scope}[shift={(3.75,-2.2)}]
  \node[pj] (b1) at (0,0) {$\theta_j$}; \node[res] (b2) at (1.25,0) {$e_j$}; \node[pn] (b3) at (2.5,0) {$\theta_{j+1}$};
  \draw[g] (b2) -- (b1); \draw[gstop] (b2) -- ($(b2)!0.6!(b3)$);
  \node[nt] at (1.25,-0.5) {target $\sg[\hY_{j+1,T_j}]$;\\ all intervals in one step};
\end{scope}
\begin{scope}[shift={(7.5,-2.2)}]
  \node[pj] (c1) at (0,0) {$\theta_j$}; \node[res] (c2) at (1.25,0) {$e_j$}; \node[pema] (c3) at (2.5,0) {$\theta^-_{j+1}$};
  \draw[g] (c2) -- (c1); \draw[gstop] (c2) -- ($(c2)!0.6!(c3)$);
  \node[nt] at (1.25,-0.5) {target from lagged copy\\ $\theta^-\leftarrow\gamma\theta^-+(1-\gamma)\theta$};
\end{scope}
\begin{scope}[shift={(11.25,-2.2)}]
  \node[pj] (d1) at (0,0) {$\theta_j$}; \node[res] (d2) at (1.25,0) {$e_j$}; \node[pfrozen] (d3) at (2.5,0) {$\theta^-_{j+1}$};
  \draw[g] (d2) -- (d1); \draw[gstop] (d2) -- ($(d2)!0.6!(d3)$);
  \node[nt] at (1.25,-0.5) {$\theta^-_{j+1}$ trained first, frozen;\\ one interval per stage};
\end{scope}
\end{tikzpicture}}
\caption{Interface training variants. Top: shared forward computation across adjacent intervals ($\theta_j$ denotes the parameters affecting interval $j$, including the shared encoder and interval-$j$ heads). Bottom: gradient flow of $|e_j|^2$ in each variant.}
\label{fig:interface}
\end{figure}

\Cref{fig:interface} compares the gradient paths of the two simultaneous updates in \cref{sec:training} and the two alternative training procedures evaluated in \cref{sec:exp-setup}.

The default LogSig--NRDE uses a shared hidden state of dimension $p=64$, with two-hidden-layer multilayer perceptrons (MLPs) of width $64$ and $\mathrm{SiLU}$ activations for both the vector field $G_\theta$ and all interval heads $(\psi^Y_j,\psi^Z_j)$; \eqref{eq:logode} is integrated by two fourth-order Runge--Kutta (RK4) steps per learning interval. We use exact sampling for geometric Brownian motion and the hybrid scheme of \cite{bennedsen2017} for rough Bergomi, freezing normalization constants $(\mu,D)$ on $10^4$ pilot paths and initializing $y_0$ and the value-head biases to a Monte Carlo payoff estimate on $2\times10^4$ paths.

Training minimizes the raw-coordinate version of \eqref{eq:abstractloss} with equal weights $\omega_j=1/K$ and stop-gradient targets \eqref{eq:sg-residual} under the Adam settings of \cref{sec:exp-setup}, starting at learning rate $10^{-3}$ ($10^{-2}$ for $y_0$) with cosine annealing to $10^{-5}$ and gradient-norm clipping at $1.0$. For EMA targets we set the decay to $\gamma=0.995$. The nine-date max-calls use $(N,N_{\mathrm f})=(27,999)$, and the $N=96$ grid scan uses $N_{\mathrm f}=960$ fine steps.

\subsection{Reference values and evaluation metrics}
For the test contracts summarized in \cref{tab:problems} (\cref{sec:exp-setup}), reference prices come from binomial trees ($10^4$ steps) on Markovian Bermudan puts, two-dimensional hull-average trees on Amerasian puts, exact closed forms on European, geometric Asian, and geometric basket calls, and the primal--dual simulation benchmarks of \cite{andersen2004} on multi-asset Bermudan max-calls.

Policies, integrands and dual estimators are evaluated on $4\times10^4$ common test paths with exercise margin $\eex=0$. For the endpoint table the lower bound $L_0$ is evaluated on $2\times10^5$ independent paths, using the matched European put payoff as a control variate on $d=1$ geometric Brownian motion puts. The dual estimate uses \eqref{eq:bounds} with the coefficients in \cref{app:coordinates}. For the hedging diagnostic under zero dividends, the holdings $\hat\Delta_{u_i}=(\sigma(u_i,S^{\mathrm f}_{u_i})^\top)^{-1}\hZ^{\rm raw}_{u_i}$ are rebalanced until $\hat\tau$. The discounted hedging error is
\[
 \mathrm{HE}=y_0+\sum_{u_i<\hat\tau}\hat\Delta_{u_i}^\top
 \left(e^{-ru_{i+1}}S^{\mathrm f}_{u_{i+1}}-e^{-ru_i}S^{\mathrm f}_{u_i}\right)
 -\Phi^{\mathrm f}_{\hat\tau}.
\]
Paired differences report $95\pct$ hierarchical bootstrap intervals.

\emph{Hedging diagnostic.}
For each method in \cref{tab:interface}, we compare root-mean-square (RMS) hedging errors using
$\mathrm{RMS}(\mathrm{HE}_{\rm model})-\mathrm{RMS}(\mathrm{HE}_{\rm ref})$,
where $\mathrm{RMS}(A)=(\E_{\rm test}A^2)^{1/2}$.
On the four-date Bermudan put with $\kappa=100$, the excess RMS values are
$0.052$ (joint), $0.007$ (stop-gradient), $0.006$ (EMA), $0.042$ (layerwise)
and $0.008$ (full-budget layerwise). The fitted policy and the tree reference
policy each use their own stopping time, so this difference also reflects changes
in exercise decisions.

\subsection{Baseline methods}
Classical regression uses $8\times10^4$ training paths. Longstaff--Schwartz regression \cite{longstaff2001} uses degree-$3$ polynomials in the asset prices (augmented with the running average on the Amerasian put). Deep optimal stopping \cite{becker2019} trains neural stopping rules for $2000/(K-1)$ updates per date at batch size $512$. Signature Longstaff--Schwartz \cite{bayer2025primal} applies linear regression to cumulative log-price signatures of order $M=3$ for $L_0$ and optimizes a linear signature martingale over $3000$ Adam steps for $U_0$.

\FloatBarrier
\subsection{Benchmark comparisons and dimensional scaling}\label{app:benchmarks}
\begin{figure}[!htbp]
\centering
\resizebox{\textwidth}{!}{
\begin{tikzpicture}
\pgfplotsset{forest/.style={paper, ymin=-0.6, ymax=8.6, y dir=reverse, ytick={0,...,8},
    ymajorgrids=false, xmajorgrids=true, axis lines*=box,
    xticklabel style={/pgf/number format/fixed}, scaled x ticks=false, clip=false},
  ci/.style={only marks, mark=*, mark size=1.7pt, color=cInk!80, mark options={fill=cInk!80},
    error bars/x dir=both, error bars/x explicit,
    error bars/error bar style={line width=0.8pt, color=cInk!80},
    error bars/error mark options={rotate=90, mark size=1.8pt, color=cInk!80}},
}
\begin{groupplot}[group style={group size=2 by 1, horizontal sep=0.35cm, yticklabels at=edge left},
  forest, ymin=-0.6, width=6.2cm, height=6.2cm, yticklabels={{Bermudan put},{Amerasian put},{basket put, $d=5$},{max-call $d=2$, $S_0=90$},{max-call $d=2$, $S_0=100$},{max-call $d=2$, $S_0=110$},{max-call $d=5$, $S_0=90$},{max-call $d=5$, $S_0=100$},{max-call $d=5$, $S_0=110$}}, yticklabel style={font=\scriptsize, text=cInk}]
\nextgroupplot[title={(a) $\Delta L_0$}, xmin=-0.55, xmax=0.06,
  legend style={at={(1.03,-0.09)}, anchor=north, font=\scriptsize, legend columns=3, column sep=6pt}]
\fill[cStop!9] (axis cs:\pgfkeysvalueof{/pgfplots/xmin},\pgfkeysvalueof{/pgfplots/ymin}) rectangle (axis cs:0,\pgfkeysvalueof{/pgfplots/ymax});
\draw[cStop!85!black, line width=1.1pt] (axis cs:0,\pgfkeysvalueof{/pgfplots/ymin}) -- (axis cs:0,\pgfkeysvalueof{/pgfplots/ymax});
\addplot[ci, color=cFull!90!black, mark=*, mark options={fill=cFull!90!black}, error bars/error bar style={color=cFull!90!black}, error bars/error mark options={rotate=90, mark size=1.5pt, color=cFull!90!black}] coordinates {(-0.004,-0.24) += (0.0080,0) -= (0.0080,0) (-0.002,0.76) += (0.0020,0) -= (0.0020,0) (0.0,1.76) += (0.0060,0) -= (0.0060,0) (-0.046,2.76) += (0.0200,0) -= (0.0210,0) (-0.044,3.76) += (0.0270,0) -= (0.0280,0) (-0.064,4.76) += (0.0310,0) -= (0.0280,0) (-0.144,5.76) += (0.0390,0) -= (0.0440,0) (-0.191,6.76) += (0.0520,0) -= (0.0490,0) (-0.212,7.76) += (0.0610,0) -= (0.0570,0)};
\addlegendentry{Longstaff--Schwartz}
\addplot[ci, color=cEma!90!black, mark=square*, mark options={fill=cEma!90!black}, error bars/error bar style={color=cEma!90!black}, error bars/error mark options={rotate=90, mark size=1.5pt, color=cEma!90!black}] coordinates {(-0.065,0.0) += (0.0510,0) -= (0.0730,0) (-0.074,1.0) += (0.0060,0) -= (0.0060,0) (-0.065,2.0) += (0.0110,0) -= (0.0120,0)};
\addlegendentry{deep optimal stopping}
\addplot[ci, color=cLayer!90!black, mark=triangle*, mark options={fill=cLayer!90!black}, error bars/error bar style={color=cLayer!90!black}, error bars/error mark options={rotate=90, mark size=1.5pt, color=cLayer!90!black}] coordinates {(-0.009,0.24) += (0.0120,0) -= (0.0110,0) (-0.001,1.24) += (0.0020,0) -= (0.0010,0) (-0.059,2.24) += (0.0140,0) -= (0.0150,0) (-0.271,3.24) += (0.0350,0) -= (0.0320,0) (-0.197,4.24) += (0.0400,0) -= (0.0420,0) (-0.214,5.24) += (0.0520,0) -= (0.0540,0) (-0.403,6.24) += (0.0570,0) -= (0.0490,0) (-0.385,7.24) += (0.0590,0) -= (0.0510,0) (-0.437,8.24) += (0.0660,0) -= (0.0570,0)};
\addlegendentry{signature LS}
\node[font=\tiny, anchor=north west, inner sep=2pt] at (axis cs:0,-0.55) {\textcolor{cStop!80!black}{ours}};
\node[font=\tiny, anchor=north west, inner sep=2pt, text=cStop!80!black] at (axis cs:\pgfkeysvalueof{/pgfplots/xmin},-0.55) {ours better};
\nextgroupplot[title={(b) $\Delta U_0$, signature LS}, xmin=0, xmax=3.9,
  xbar, bar width=6pt, bar shift=0pt, nodes near coords, point meta=rawx,
  nodes near coords style={font=\tiny, text=cInk, anchor=west, /pgf/number format/.cd, fixed, zerofill, precision=2}]
\fill[cStop!9] (rel axis cs:0,0) rectangle (rel axis cs:1,1);
\node[font=\tiny, anchor=north east, inner sep=2pt, text=cStop!80!black] at (rel axis cs:1,1) {ours better};
\addplot[fill=cLayer!70, draw=cLayer!90!black] coordinates {(0.53,0) (0.22,1) (0.17,2) (1.48,3) (1.8,4) (2.03,5) (2.77,6) (3.01,7) (3.26,8)};
\end{groupplot}
\end{tikzpicture}}
\caption{Benchmarks on common test paths: (a) lower bound $L_0$ of each baseline minus that of LogSig--NRDE, and (b) upper bound $U_0$ of signature Longstaff--Schwartz (signature LS) minus that of LogSig--NRDE, with $95\pct$ bootstrap intervals. Shaded sides favor LogSig--NRDE. Deep optimal stopping is evaluated on the $K=4$ contracts.}
\label{fig:benchmarks}
\end{figure}
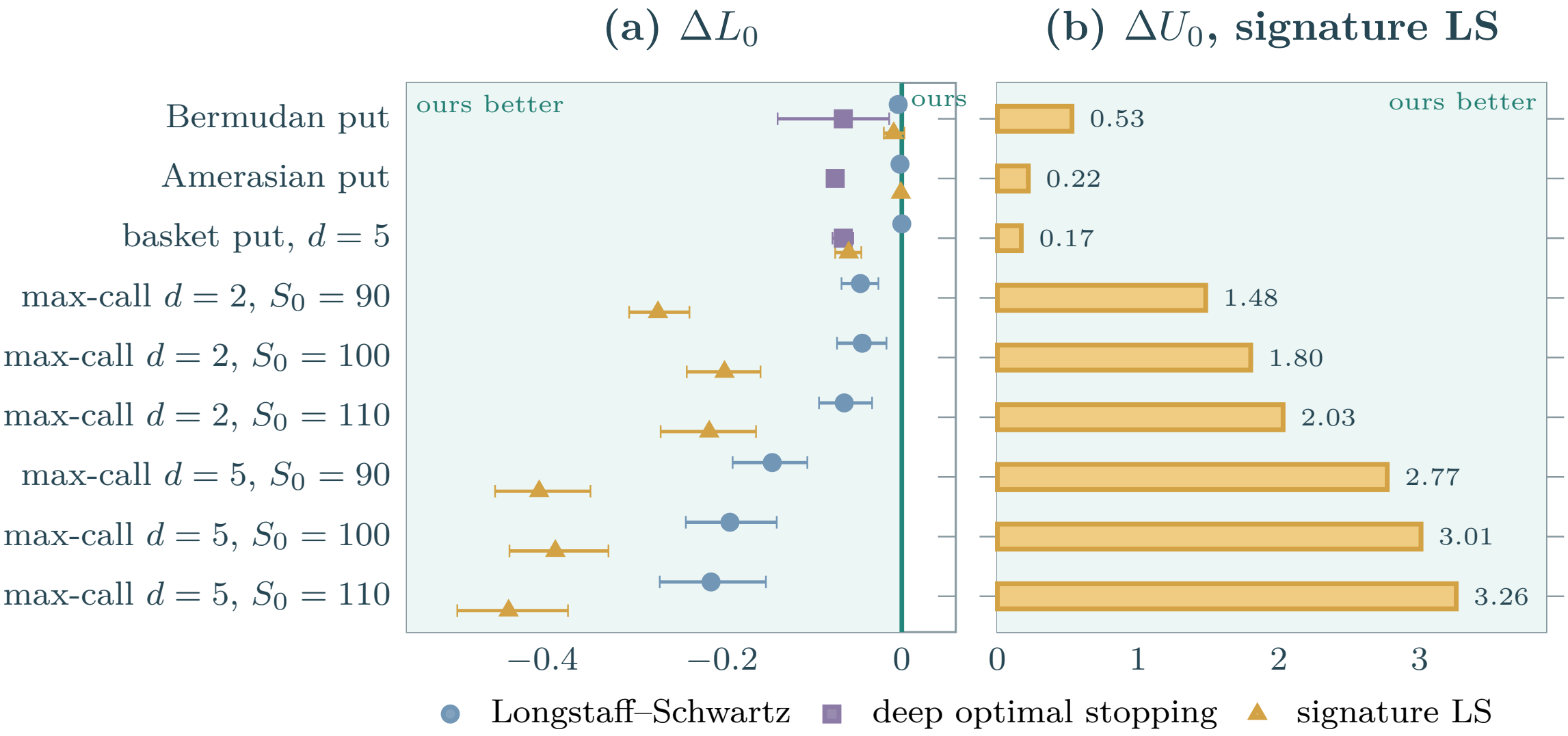

\Cref{fig:benchmarks} compares stopping policies and dual upper bounds on common test paths across the nine benchmark configurations of \cref{tab:certificates}. In panel~(a), the stop-gradient LogSig--NRDE policy attains sample lower bounds $L_0$ matching or exceeding polynomial Longstaff--Schwartz \cite{longstaff2001}, deep optimal stopping \cite{becker2019}, and signature Longstaff--Schwartz \cite{bayer2025primal} across all nine contracts ($\Delta L_0\le0$ throughout). On the five-asset max-calls, its sample $L_0$ exceeds degree-$3$ polynomial regression by $0.14\text{--}0.21$ and linear signature regression by $0.39\text{--}0.44$. Among these baselines, only signature Longstaff--Schwartz also computes a dual upper bound (via a separate $3000$-step linear martingale optimization); in panel~(b), integrating the single-pass compound BSDE integrand $\hZ$ yields sample upper bounds $U_0$ lower by $0.17\text{--}3.26$ across the nine contracts.

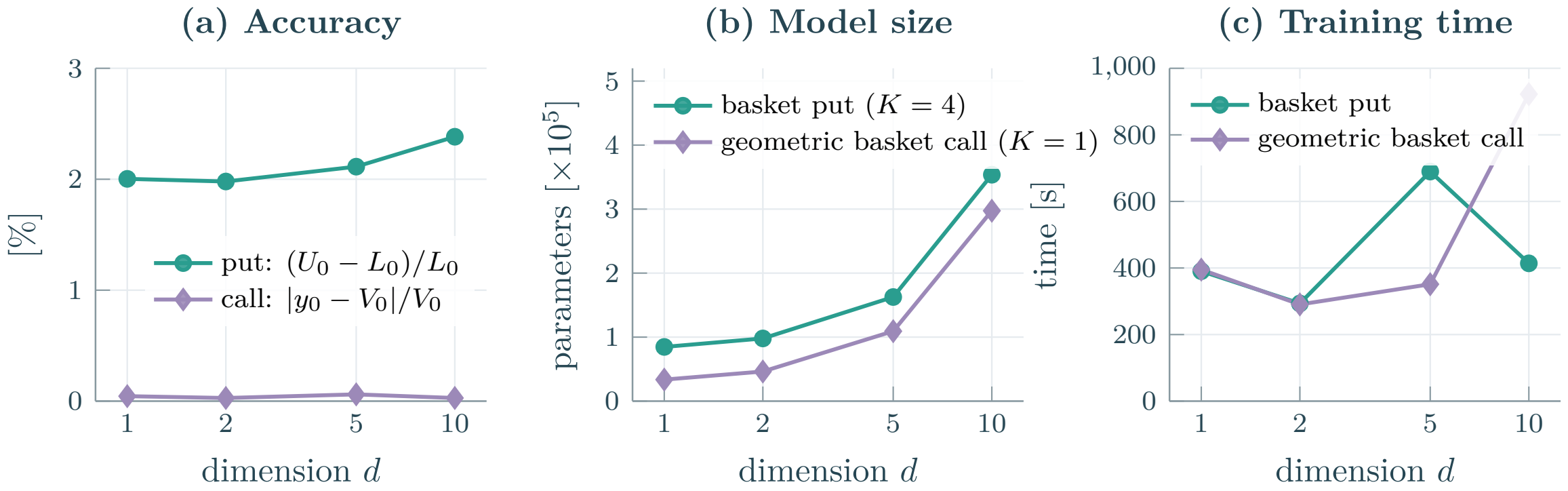
\begin{figure}[!htbp]
\centering
\resizebox{\textwidth}{!}{
\begin{tikzpicture}
\begin{groupplot}[group style={group size=3 by 1, horizontal sep=1.5cm},
                  paper, width=5.6cm, height=5.0cm,
                  xmode=log, xmin=0.8, xmax=12.5, xtick={1,2,5,10},
                  xticklabels={$1$,$2$,$5$,$10$}, xlabel={dimension $d$}]
\nextgroupplot[title={(a) Accuracy}, ylabel={[\%]}, ymin=0, ymax=3,
               legend style={at={(0.97,0.36)}, anchor=east}]
\addplot[sStop] table[x=d, y=berm_relgap] {data/dim.dat};
\addplot[color=cEma, mark=diamond*, mark size=2.6pt] table[x=d, y=geo_err] {data/dim.dat};
\legend{put: $(U_0-L_0)/L_0$, call: $|y_0-V_0|/V_0$}

\nextgroupplot[title={(b) Model size}, ylabel={parameters [$\times10^{5}$]},
               ymin=0, ymax=5.2, ytick={0,1,...,5}, legend style={at={(0.03,0.97)}, anchor=north west}]
\addplot[sStop] table[x=d, y expr=\thisrow{berm_params}/1e5] {data/dim.dat};
\addplot[color=cEma, mark=diamond*, mark size=2.6pt] table[x=d, y expr=\thisrow{geo_params}/1e5] {data/dim.dat};
\legend{basket put ($K=4$), geometric basket call ($K=1$)}

\nextgroupplot[title={(c) Training time}, ylabel={time [s]},
               ymin=0, ymax=1000, legend style={at={(0.03,0.97)}, anchor=north west}]
\addplot[sStop] table[x=d, y=berm_time] {data/dim.dat};
\addplot[color=cEma, mark=diamond*, mark size=2.6pt] table[x=d, y=geo_time] {data/dim.dat};
\legend{basket put, geometric basket call}
\end{groupplot}
\end{tikzpicture}}
\caption{Dimension scaling at $M=2$. (a) Relative width of the primal--dual interval (Bermudan basket put, $K=4$) and relative initial-value error (geometric basket call). (b) Number of parameters. (c) Training time.}
\label{fig:dim}
\end{figure}

\Cref{fig:dim} examines scaling with the asset dimension $d\in\{1,2,5,10\}$ at truncation level $M=2$. On the four-date Bermudan basket put, the relative primal--dual width $(U_0-L_0)/L_0$ remains nearly constant between $2.0\pct$ and $2.4\pct$, while on the geometric basket call control ($K=1$) the relative initial-value error stays below $0.07\pct$ across all dimensions. Network size grows smoothly with the quadratic coordinate count $q_2=\frac12(d+1)(d+2)$ of level-$2$ time-augmented log-signatures, with training completing in $290\text{--}920$\,s.

\FloatBarrier
\small
\bibliographystyle{abbrv}
\bibliography{references}
\end{document}